\documentclass[a4paper,11pt]{article}
\pdfoutput=1 
\usepackage{jheppub} 
\usepackage[T1]{fontenc} 
\usepackage[table,dvipsnames]{xcolor}
\usepackage{slashed}
\usepackage{amsmath,bbm}
\usepackage{mathtools}
\usepackage{adjustbox}
\usepackage{hyperref}
\usepackage{cleveref}
\usepackage{graphicx}
\usepackage[normalem]{ulem}
\subheader{\hfill\rm COMETA-2026-52}

\title{Di-Higgs production from gluon fusion in the SMEFT at dimension-8}

\author[a]{Ilaria Brivio,}
\author[b]{Ramona Gr\"{o}ber,}
\author[c]{Ken Mimasu,}
\author[b]{Konstantin Schmid}

\affiliation[a]{Dipartimento di Fisica e Astronomia, Universit\`a di Bologna, and INFN, Sezione di Bologna, Via Irnerio 46, 40126 Bologna, Italy}
\affiliation[b]{Dipartimento di Fisica e Astronomia “G. Galilei”, Universit\'a di Padova, and Istituto
Nazionale di Fisica Nucleare, Sezione di Padova, I-35131 Padova, Italy}
\affiliation[c]{School of Physics and Astronomy, University of Southampton,
Highfield, Southampton SO17 1BJ, United Kingdom}

\emailAdd{ilaria.brivio@unibo.it}
\emailAdd{ramona.groeber@pd.infn.it}
\emailAdd{ken.mimasu@soton.ac.uk}
\emailAdd{konstantin.schmid@pd.infn.it}

\abstract{We present the one-loop calculation of di-Higgs production from gluon fusion in the Standard Model Effective Field Theory up to dimension-8, assuming a weakly-coupled UV completion. The result of the calculation of the di-Higgs form factors is complemented by a comprehensive discussion of the $m_t, m_h, G_F$ input observables up to dimension-8. We identify the relevant linear combinations of dimension-8 operators entering the $gg\to hh$ process in the limit of massless quarks apart from the top.
We compare our calculation to previous results in the Higgs Effective Field Theory, in particular concerning the different power counting prescriptions between the two descriptions. We then present a phenomenological study for the invariant mass and scattering angle distributions, showing that the latter observable provides a unique handle on the new structures entering at $\mathcal{O}(\Lambda^{-4})$, and discuss the impact of tree-level positivity bounds in restricting the allowed parameter space. Finally, we consider simplified, projected, High-Luminosity LHC bounds from double differential distributions and quantify the global impact of dimension-8 effects on our ability to constrain the dimension-6 coefficient $C_H$, associated with modifications of the Higgs trilinear self-coupling. Despite the many new Lorentz structures in the couplings entering the process, we find that double-differential data, along with positivity bounds and a possible combination with single-Higgs and electroweak precision observables, still allows for a global constraint on $C_H$, with the sensitivity degrading by a factor of 15--20 relative to the dimension-6 only case. Lastly, we perform an analysis of different SMEFT truncation approaches using the 2HDM as a possible UV completion, finding that, in this case, the inclusion of dimension-8 operators significantly improves the agreement with the UV predictions.
}

\begin{document}

\maketitle

\section{Introduction}
Without any compelling evidence for the production of beyond the Standard Model (BSM) resonances at the Large Hadron Collider (LHC), 
precision-based approaches have gained increasing importance as a way
to unveil possible deviations from the Standard Model (SM). This strategy mainly relies on differential measurements, where even small departures from the SM predictions can provide indirect indications for the presence of new physics (NP). A robust theoretical framework to parametrise these effects is the Standard Model Effective Field Theory (SMEFT), whose construction is based on the introduction of higher-dimensional operators that are compatible with the SM symmetries~\cite{Brivio:2017vri, Isidori:2023pyp, Aebischer:2025qhh}. Ultimately, probing the Wilson coefficients of these operators could provide important information about the underlying dynamics at higher energy scales, offering insights into ultraviolet (UV) completions of the SMEFT. \par
The most direct way to test the structure of the Higgs potential, as well as the nature of electroweak symmetry breaking (EWSB), is the study of processes involving the production of multiple Higgs bosons. Specifically, di-Higgs production provides access to the Higgs trilinear self-coupling that only affects single-Higgs production  through electroweak (EW) corrections~\cite{Degrassi:2016wml, Maltoni:2017ims, Gorbahn:2019lwq, Bizon:2016wgr}. Despite the former process being theoretically promising, it remains experimentally demanding as its cross section is approximately three orders of magnitude below that of single-Higgs production. Nevertheless, due to substantial experimental improvements, current projections 
indicate that the SM prediction for the Higgs-pair production rate is likely to be probed at the High-Luminosity LHC (HL-LHC)~\cite{CMS:2022dwd, ATL-PHYS-PUB-2025-001, CMS:2025hfp}. \par
From a theoretical point of view, the best SM predictions \cite{H:2026ksi} are built on the next-to-next-to-leading order (NNLO) QCD corrected cross sections of ref.~\cite{Grazzini:2018bsd} and include the $\text{N}^3\text{LO}$ QCD corrections \cite{Chen:2019lzz, AH:2022elh} and the NLO EW corrections of ref.~\cite{Bi:2023bnq} via $K$-factors, with the NLO QCD corrections including the full top-mass dependence~\cite{Borowka:2016ehy, Borowka:2016ypz, Baglio:2018lrj, Baglio:2020ini, Bagnaschi:2023rbx, Davies:2025qjr}.
The full NLO QCD contributions in the SMEFT at dimension-6 were obtained in refs.~\cite{Heinrich:2022idm}~and~\cite{Heinrich:2023rsd}, with earlier works having studied dimension-6 SMEFT effects at LO~\cite{Goertz:2014qta, Azatov:2015oxa} and at NLO QCD in the infinite top mass limit~\cite{Grober:2015cwa, Grober:2017gut}. The phenomenological impact of Renormalisation Group Equation (RGE) running of the Wilson coefficients in SMEFT in di-Higgs production was also studied in refs.~\cite{Heinrich:2024rtg, Maltoni:2024dpn, DiNoi:2024ajj}.
\par
Although these advances in the SMEFT calculation of di-Higgs production significantly improve the precision of the theoretical predictions, they assume that dimension-6 operators give the numerically leading contribution, which, depending on the UV realisation, might not be the case. Furthermore, the inclusion of the square of the dimension-6 amplitude necessitates the consideration of dimension-6 double insertions as well as genuine dimension-8 contributions, arising at the same order in the EFT expansion. In particular, dimension-6 double insertions have been shown to not form a closed set under evolution with the RGEs, namely that they mix into dimension-8 operators~\cite{Helset:2022pde, Chala:2021pll, Chala:2021wpj, DasBakshi:2022mwk, Wu:2025qto, Heinrich:2022idm, Martin:2021cvs}. A further motivation for studying dimension-8 contributions is their role in estimating the uncertainty associated with truncating the SMEFT expansion at dimension-6~\cite{Brivio:2022pyi}, as explored in approaches that treat higher-dimensional contributions as nuisance parameters subject to explicit assumptions about their size~\cite{Hays:2020scx,Chang:2025ohh,Assi:2026vjx}.
\par
Therefore, this article aims to complement the SMEFT di-Higgs discussions of previous literature by including, for the first time, dimension-8 operators that enter the $gg \to hh$ amplitude up to one-loop level.\footnote{For a discussion of di-Higgs production from vector-boson fusion including dimension-8 operators, see ref.~\cite{Dedes:2025oda}.} Besides presenting the calculation and a detailed study of the 
$m_t,\,m_h,\, G_F$ input observables, 
we explore the role of dimension-8
light-quark two-fermion operators in both $gg \to hh$ and $q\bar{q} \to hh$. We also present a comparison of the $gg\to hh$ calculation in dimension-8 SMEFT with the calculation in the Higgs Effective Field Theory (HEFT) up to $N_{\rm HEFT}^{s,\mathcal{M}}=6$ presented in refs.~\cite{Brivio:2025sib,Schmid:2026phd}, highlighting differences and similarities at the level of relevant effective interactions, numbers of independent parameters and diagrams included.
\par
On the phenomenological side, we compare how well the dimension-6 and dimension-8 Wilson coefficients can be constrained by the single-differential distribution in the di-Higgs invariant mass $m_{hh}$ and by the double-differential distribution in $m_{hh}$ and $|\cos\theta^*|$, where $\theta^*$ is the scattering angle of the outgoing Higgs boson in the centre-of-mass (COM) frame. 
Thereby, we quantify the projected sensitivity of HL-LHC di-Higgs data in the space of dimension-6 and dimension-8 Wilson coefficients, examining correlations between various operators, paying special attention to the $\mathcal{O}_H$ operator, which influences the Higgs trilinear self-coupling at dimension-6. We show how the presence of other operators affects our global sensitivity to the Higgs self-coupling by deriving profiled constraints on the associated Wilson coefficient under various assumptions. Lastly, we investigate the two-Higgs-doublet model (2HDM) as a viable UV completion to study different SMEFT truncation prescriptions. 
\par
This article is structured as follows: \Cref{sec_theo_framework} introduces the SMEFT framework, the input scheme and the relevant dimension-6 and dimension-8 operators that enter our study. In~\cref{sec_di_higgs_calculation}, we detail our di-Higgs calculation and provide a 
comparison to the calculation in
HEFT. \Cref{sec_pheno} is dedicated to our phenomenological analysis from the bottom-up point of view, examining various kinematical distributions, deriving projected HL-LHC bounds, and discussing possible complementary processes. The section concludes with our study of the 2HDM as an explicit UV completion. Finally, in~\cref{sec_conclusions} we summarise and conclude.

\section{Theoretical framework and setup} \label{sec_theo_framework}
The SMEFT provides a mostly model-independent description of heavy NP by supplementing the SM with higher-dimensional operators. The effective Lagrangian is organised as an expansion in the canonical dimension,
\begin{align}
\mathcal{L}_{\rm SMEFT} =\mathcal{L}_{\rm SM}+\sum_{d>4}\sum_i\frac{C_i^{(d)}}{\Lambda^{d-4}} \, \mathcal{O}_i^{(d)} \, ,
\end{align}
where $\mathcal{L}_{\rm SM}$ denotes the renormalisable SM Lagrangian, $\mathcal{O}_i^{(d)}$ are operators of mass dimension $d$, $C_i^{(d)}$ are the corresponding dimensionless Wilson coefficients, and $\Lambda$ represents the characteristic NP scale. Since the EFT is formulated as an expansion in powers of $1/\Lambda$, physical observables also admit a corresponding decomposition. Restricting the discussion to terms up to $\mathcal{O}(\Lambda^{-4})$, a general SMEFT cross section can be expressed as
\begin{equation}
\begin{aligned}
\label{SMEFT_expansion}
\sigma_{\rm SMEFT} = \sigma_{\rm SM} &+ \sum_i \frac{C_i^{(6)}}{\Lambda^2} \sigma_i^{(\rm SM \times 6)} + \sum_{\substack{i,j \\i\le j}} \frac{C_i^{(6)}C_j^{(6)}}{\Lambda^4} \sigma_{ij}^{(6\times6)} \\
&+ \sum_{\substack{i,j \\ i \le j}} \frac{C_i^{(6)} C_j^{(6)}}{\Lambda^4} \, \sigma^{(\rm SM \times 6^2)}_{ij} + \sum_i \frac{C_i^{(8)}}{\Lambda^4} \sigma_i^{(\rm SM \times 8)} + \mathcal{O}(\Lambda^{-6}) \, .
\end{aligned}
\end{equation}
The lowest-order $(\mathcal{O}(\Lambda^{-2}))$ correction with respect to the SM cross section $\sigma_{\rm SM}$ arises from the interference between the SM amplitude and amplitudes with one insertion of a dimension-6 operator. The $\mathcal{O}(\Lambda^{-4})$ terms receive contributions from the squared dimension-6 amplitudes ($\sigma_{ij}^{(6\times6)}$), from the interference of the SM with matrix elements containing two dimension-6 vertices
or one vertex scaling quadratically in the dimension-6 coefficients  ($\sigma^{(\rm SM \times 6^2)}_{ij}$), and from the interference of the SM with diagrams containing
one vertex stemming from a dimension-8 operator ($\sigma_i^{(\rm SM \times 8)}$). \par
While the contributions $\sigma_i^{(\rm SM \times 6)}$, $\sigma_{ij}^{(6\times6)}$, and $\sigma^{(\rm SM \times 6^2)}_{ij}$ (limited to double insertions) to di-Higgs production from gluon fusion are known up to NLO QCD accuracy \cite{Heinrich:2022idm, Heinrich:2022huh, Heinrich:2023rsd, Heinrich:2024rtg, Bar:2026eij}, there is neither a comparative study of $\sigma_{i}^{(\rm SM \times 8)}$ nor of the terms in $\sigma_{ij}^{(\rm SM\times 6^2)}$ stemming from quadratic contributions to single vertices available in previous literature. 

\par
In our calculation 
of $\mathcal{O}(\Lambda^{-4})$
contributions, we concentrate on Feynman diagrams up to one-loop level. 
For the operator definitions we adopt 
the conventions of the Warsaw basis~\cite{Grzadkowski:2010es} at dimension-6 and of the Murphy basis~\cite{Murphy:2020rsh} at dimension-8, with the convention
\begin{align}
    D_{\mu} = \partial_{\mu} - i g_s G_{\mu}^A T^A
\end{align}
for the covariant derivative. 
Throughout this work, we only include CP-preserving structures and we assume a weakly-coupled, renormalisable UV completion, which allows us to 
exclude operators that would enter gluon-fusion amplitudes only at one loop and are themselves generated only radiatively in the UV matching~\cite{Arzt:1994gp, Einhorn:2013kja, Craig:2019wmo, Grojean:2024tcw}, as they effectively give two-loop contributions. 
We also assume an approximate $U(2)_q\times U(2)_u\times U(3)_d$ flavour symmetry in the quark sector~\cite{Barbieri:2011ci, Faroughy:2020ina,Greljo:2022cah}, such that the Wilson coefficients of chirality-preserving fermionic operators are forced to be flavour diagonal, while those of chirality-flipping operators involving any quark other than the top will be proportional to the corresponding SM Yukawa coupling.

We organise our discussion over subsets of operators, according to how they affect the di-Higgs process. First, we discuss the operators that exclusively enter the Higgs Lagrangian and the gluon kinetic term in~\cref{sec_Higgs_sector}. Then in~\cref{sec_input_scheme} we comment on the implementation of the input parameter scheme for the extraction of the top Yukawa coupling, Higgs vacuum expectation value and self-coupling.  Finally, we discuss the direct contributions to the gluon fusion amplitude in~\cref{sec_direct_ops}.
A complete list of phenomenological interactions in unitary gauge, obtained after applying all the redefinitions discussed in this section is provided in~\cref{sec_Lagrangian_after_EWSB}.

\subsection{Higgs potential and kinetic terms} \label{sec_Higgs_sector}
The first set of dimension-6 and dimension-8 operators contributing to the $gg\to hh$ process enters by modifying the Higgs potential and the kinetic term of the physical Higgs boson $h$ after EWSB, see~\cref{tab_Higgs_ops}~\cite{Ellis:2023zim}.
\begin{table}[t!]
\begin{center}
\begin{adjustbox}{width=0.8\textwidth,center}
\begin{minipage}[t]{4cm}
\renewcommand{\arraystretch}{1.5}
\begin{tabular}[t]{|c|c|}
\hline
$\mathcal{O}_{H}$  & $(H^\dag H)^3$ \\ \hline
$\mathcal{O}_{H^8}$  & $(H^\dag H)^4$ \\
\hline
\end{tabular}
\end{minipage}
\hspace{0cm}
\begin{minipage}[t]{7cm}
\renewcommand{\arraystretch}{1.5}
\begin{tabular}[t]{|c|c|}
\hline
$\mathcal{O}_{HD}$  & $(H^\dag D^{\mu} H)^{\dag} (H^\dag D_{\mu} H)$ \\
$\mathcal{O}_{H \Box}$ & $(H^{\dag} H) \Box (H^{\dag} H)$ \\  \hline
$\mathcal{O}_{H^6}^{(1)}$ & $(H^{\dag} H)^2 (D_{\mu}H^{\dag} D^{\mu} H)$ \\
$\mathcal{O}_{H^6}^{(2)}$ & $(H^{\dag} H) (H^{\dag} \tau^{I} H)  (D_{\mu}H^{\dag} \tau^{I} D^{\mu} H)$ \\
\hline
\end{tabular}
\end{minipage}
\end{adjustbox}
\caption{Dimension-6 and dimension-8 operators that modify the Higgs potential (left) and the kinetic term of the physical Higgs boson after EWSB (right). Here, the $\tau^I$ denote the three Pauli matrices.}
\label{tab_Higgs_ops}
\end{center}
\end{table}
\paragraph{Higgs potential.} The operators $\mathcal{O}_{H}$ and $\mathcal{O}_{H^8}$ lead to a modified Higgs potential, which, up to dimension-8, takes the form
\begin{align}
    V_{\mathrm{SMEFT}} = - \mu^2 (H^{\dag} H) + \lambda (H^{\dag} H)^2 - \frac{C_H}{\Lambda^2} (H^\dag H)^3 - \frac{C_{H^8}}{\Lambda^4} (H^\dag H)^4 + \mathcal{O}(\Lambda^{-6}) \, .
\end{align}
Minimisation of $V_{\mathrm{SMEFT}}$ yields the vacuum expectation value
\begin{align}
    \langle H^{\dag} H \rangle = \frac{v_T^2}{2} \equiv \frac{v^2}{2} \left(1 + \frac{3 C_H}{4 \lambda} \frac{v^2}{\Lambda^2} + \frac{9 C_H^2 + 4 \lambda C_{H^8}}{8 \lambda^2} \frac{v^4}{\Lambda^4} + \mathcal{O}(v^6/\Lambda^6) \right) \, ,
\label{eq_new_vev}
\end{align}
where we employ the SM-like definition $v^2 = \mu^2/\lambda$. 
Here, $v_T$ is the true vacuum expectation value, which is determined experimentally from a measurement of Fermi's constant, as will be discussed in~\cref{sec_input_scheme} and~\cref{app_GF}. 
\Cref{eq_new_vev} can also be interpreted as a SMEFT correction to the relation identifying the Higgs mass parameter:
\begin{align}
    \mu^2 = \lambda v_T^2 - \frac{3 C_H}{4} \frac{v_T^4}{\Lambda^2} - \frac{C_{H^8}}{2} \frac{v_T^6}{\Lambda^4} + \mathcal{O}(v_T^8/\Lambda^6) \, ,
    \label{eq_mu2}
\end{align}
which allows us to express $V_{\rm SMEFT}$ solely as a function of $\lambda, \, v_T$, and the Wilson coefficients $C_{H},\, C_{H^8}$.
After EWSB, the Higgs doublet is expanded around the true vacuum expectation value $v_T$ such that, in unitary gauge, we write
\begin{align}
    H = \frac{1}{\sqrt{2}} \begin{pmatrix} 0 \\ h+v_T
    \end{pmatrix} \, ,
\end{align}
with $h$ the physical Higgs excitation around the vacuum configuration.

\paragraph{Higgs kinetic term.} After EWSB the operators $\mathcal{O}_{HD}, \mathcal{O}_{H \Box}, \mathcal{O}_{H^6}^{(1)},$ and $\mathcal{O}_{H^6}^{(2)}$ correct the kinetic term of the physical Higgs field $h$ and induce momentum-dependent structures in the trilinear Higgs self-interaction, which will enter our study. Defining the linear combinations 
\begin{align}
    \Delta_h^{(6)} &= C_{H \Box} - \frac{C_{HD}}{4} \, ,
    &
    C_{H^6}^{(+)} &= C_{H^6}^{(1)} + C_{H^6}^{(2)} \, , 
    \label{eq_cH6plus}
    \\
    \Delta_h &= \frac{v_T^2}{\Lambda^2} \Delta_h^{(6)} -\frac{v_T^4}{\Lambda^4} \frac{C_{H^6}^{(+)}}{8} \, ,
    \label{eq_DeltaH}
\end{align}
where $ \Delta_h^{(6)} $ is also often called $C_{H,\rm kin}$ in the literature, canonical normalisation can be restored by performing a field redefinition of the form
\begin{align}
    h \rightarrow h \left[1 + \frac{v_T^2}{\Lambda^2} \Delta_h^{(6)}  + \frac{3}{2} \frac{v_T^4}{\Lambda^4}\left(\Delta_h^{(6)}\right)^2- \frac{v_T^4}{\Lambda^4} \frac{C_{H^6}^{(+)}}{8} \right] 
    +
    \frac{h^2}{v_T} \left[ \frac{v_T^2}{\Lambda^2} \Delta_h^{(6)} + 4\frac{v_T^4}{\Lambda^4} \left(\Delta_h^{(6)}\right)^2 - \frac{v_T^4}{\Lambda^4} \frac{C_{H^6}^{(+)}}{4} \right] \,,
\label{eq_Higgs_field_redef}
\end{align}
where the term in $h^2$ eliminates the momentum-dependent trilinear Higgs coupling in favour of a modification of the Higgs potential.
This shift in the Higgs field can also be generalised to higher orders in $h$ to also remove momentum dependencies from the quartic and higher-point Higgs self-couplings, see, for example, refs.~\cite{Giudice:2007fh, Alasfar:2023xpc} for the transformation up to dimension-6. However, these interactions are not relevant to the di-Higgs process at the order to which we calculate and hence, it is sufficient to restrict ourselves to~\cref{eq_Higgs_field_redef}.

\paragraph{Higgs mass.} After substituting $\mu^2$ via~\cref{eq_mu2}  and taking all shifts and direct contributions to the Higgs mass into account, we can write the parametric dependence of the Higgs mass as
\begin{align}
    m_h^2 = 2 \lambda v_T^2 \left(1 + \frac{v_T^2}{\Lambda^2} \Delta m_h^2{}^{(6)} + \frac{v_T^4}{\Lambda^4} \Delta m_h^2{}^{(8)} + \mathcal{O}(v_T^6/\Lambda^6)\right) \, ,
\label{eq_Higgs_mass}
\end{align}
with
\begin{equation}
\begin{aligned}
    \Delta m_h^2{}^{(6)} = 2 \Delta_h^{(6)} - \frac{3 C_H}{2 \lambda} \, , \qquad \Delta m_h^2{}^{(8)} = 4 \left(\Delta_h^{(6)}\right)^2 - \frac{3}{\lambda} C_H\Delta_h^{(6)} - \frac{C_{H^6}^{(+)}}{4} - \frac{3 C_{H^8}}{2 \lambda} \, .
\end{aligned}
\end{equation}

\paragraph{Gluon kinetic term.}
Similar to the Higgs case, corrections to the kinetic term of the gluons are induced after EWSB by the operators $\mathcal{O}_{HG}$ and $\mathcal{O}_{G^2H^4}^{(1)}$ defined in the left panel of~\cref{tab_Yukawa_ops}.
The canonical normalisation can be restored through the following redefinition of the gluon field:
\begin{align}
G_\mu^A &\to G_\mu^A \left[1 + \frac{\alpha_s}{4 \pi} \frac{v_T^2}{\Lambda^2} C_{HG} - \frac{1}{2}\left(\frac{\alpha_s}{4 \pi} \frac{v_T^2}{\Lambda^2} C_{HG}\right)^2 + \frac{1}{2}\frac{\alpha_s}{4 \pi} \frac{v_T^4}{\Lambda^4} C_{G^2H^4}^{(1)} \right]  \,,
\label{eq.G_normalization}
\end{align}
which must be accompanied by a simultaneous transformation of the coupling constant $g_s$ in order to leave the product $(g_s G_\mu^A)$, and therefore covariant derivatives, invariant:
\begin{align}
g_s& \to g_s \left[1 - \frac{\alpha_s}{4 \pi} \frac{v_T^2}{\Lambda^2} C_{HG} + \frac{3}{2}\left(\frac{\alpha_s}{4 \pi} \frac{v_T^2}{\Lambda^2} C_{HG}\right)^2 - \frac{1}{2}\frac{\alpha_s}{4 \pi} \frac{v_T^4}{\Lambda^4} C_{G^2H^4}^{(1)} \right] \,.
\label{eq.gs_redef}
\end{align}

\subsection{Input scheme} \label{sec_input_scheme}
When calculating a SMEFT prediction for an observable, one has to choose a set of input observables that determine the values of the SM parameters. 
In our case, the relevant SM parameters are only $v_T,\lambda$, and $y_t$, which can be fully extracted from measurements of the Higgs and top masses and of the Fermi constant $G_F$, as described in this subsection.

For the calculation of an EW process, this set of input quantities  would need to be complemented with two additional observables allowing the extraction of the EW gauge couplings $g$ and $g'$. Common options for this purpose include $m_W,m_Z,\alpha_{\rm em}$, and $\sin^2\theta^\ell_{\rm eff}$~\cite{Brivio:2017bnu,Brivio:2020onw,Brivio:2021yjb,Biekotter:2023xle,Biekotter:2023vbh}. Such a choice is inconsequential for the calculation presented here, so our results apply to any of those options.

\begin{table}[t]
\centering
\begin{minipage}[t]{6cm}
\renewcommand{\arraystretch}{1.5}
\begin{tabular}[t]{|c|c|}
\hline
$\mathcal{O}_{H G}$  & \color{red}$(\alpha_s/4 \pi)(H^\dag H) G^A_{\mu\nu} G^{A\mu\nu}$ \\ \hline
$\mathcal{O}_{G^2H^4}^{(1)}$  & \color{red}$(\alpha_s/4 \pi)(H^\dag H)^2 G^A_{\mu\nu} G^{A\mu\nu}$ \\
\hline
\end{tabular}
\end{minipage}
\hspace{1cm}
\begin{minipage}[t]{6cm}
\renewcommand{\arraystretch}{1.5}
\begin{tabular}[t]{|c|c|}
\hline
${}^{\dagger} [\mathcal{O}_{uH}]^{pr}$ & $(H^\dag H) (\bar Q_p u_r \widetilde H )$ \\ \hline
${}^{\dagger} [\mathcal{O}_{quH^5}]^{pr}$ & $(H^\dag H)^2 (\bar Q_p u_r \widetilde H )$ \\
\hline
\end{tabular}
\end{minipage}
\caption{Left: Operators that modify the kinetic term of the gluons after EWSB. 
They are marked in red to signal that they are expected to arise with a loop suppression from a weakly-coupled and renormalisable UV completion, and therefore they are defined with an explicit factor $g_s^2/(4\pi)^2 = \alpha_s/4\pi$ (the same conventions are adopted in~\cref{tab_remaining_ops}). 
Right: Operators that modify the Yukawa coupling of the top quark. $Q$ denotes a left-handed quark doublet and $u$ a right-handed up-type quark. $p,\,r$ are flavour indices. A dagger indicates that the operator enters the Lagrangian with its Hermitian conjugate. The corresponding Wilson coefficients are assumed to be real.}
\label{tab_Yukawa_ops}
\end{table} 

\paragraph{Vacuum expectation value.}  The vacuum expectation value $v_T$ is extracted from a measurement of Fermi's constant $G_F$ in muon decay. At both dimension-6 and dimension-8, muon decay receives corrections from leptonic operators, which do not give genuine contributions to $gg\to hh$. Therefore, the SMEFT correction to $G_F$ will be proportional to an independent combination of Wilson coefficients that only enter through the definition of $v_T$ and that, for the purpose of this work, does not need to be fully specified. We will simply assume that Fermi's constant is generically corrected as~\cite{Brivio:2020onw, Corbett:2021cil}
\begin{align}
    G_F = \frac{1}{\sqrt{2} v_T^2} \left[1 + \frac{v_T^2}{\Lambda^2} \, \Delta G_F^{(6)} + \frac{v_T^4}{\Lambda^4} \, \Delta G_F^{(8)} + \mathcal{O}(v_T^6/\Lambda^{6}) \right] \, ,
\label{eq_Fermis_constant}
\end{align}
where $\Delta G_F^{(6)}$ and $\Delta G_F^{(8)}$ collect the relevant combinations of $\mathcal{O}(\Lambda^{-2})$ and $\mathcal{O}(\Lambda^{-4})$ corrections, respectively. 
Explicit expressions of $\Delta G_F^{(6)}$ and $\Delta G_F^{(8)}$ as a function of dimension-6 and dimension-8 Wilson coefficients are reported for completeness in~\cref{app_GF}, although they will not be used in the rest of this work.

Solving~\cref{eq_Fermis_constant} for the true vacuum expectation value, we find
\begin{align}
        v_T^2 = \hat v^2 \left[1 + \frac{\hat v^2}{\Lambda^2}\Delta v^{(6)} + \frac{\hat v^4}{\Lambda^4}\Delta v^{(8)}+\mathcal{O}(\hat{v}^6/\Lambda^6)\right] \, ,
\label{eq_vTsqu}
\end{align}
where 
\begin{equation}
    \hat v^2 = \frac{1}{\sqrt{2}G_F}\,,
    \label{eq_vhat}
\end{equation}
and 
\begin{align}
    \Delta v^{(6)} &= \Delta G_F^{(6)} \, , 
    &\Delta v^{(8)} &= \Delta G_F^{(8)}+\left(\Delta G_F^{(6)}\right)^2 \, .
\label{eq_vT_pert}
\end{align}

\paragraph{Higgs self-coupling parameter.} 
The Higgs self-coupling parameter $\lambda$ can be extracted using~\cref{eq_Higgs_mass} and solving it perturbatively after plugging in~\cref{eq_vTsqu,eq_vT_pert} for the true vacuum expectation value. This defines the expansion
\begin{align}
\label{eq_lambda_redef}
    \lambda = \frac{m_h^2 G_F}{\sqrt{2}} \left(1 + \frac{\hat v^2}{\Lambda^2}\Delta \lambda^{(6)} +\frac{\hat v^4}{\Lambda^4} \Delta \lambda^{(8)} +\mathcal{O}(\hat{v}^6/\Lambda^6)\right)
\end{align}
with the parameters 
\begin{equation}
\begin{aligned}
    \Delta \lambda^{(6)} &= 3C_H\frac{\hat v^2}{m_h^2} - \Delta G_F^{(6)} - 2  \Delta_h^{(6)} \,  , \\
    \Delta \lambda^{(8)} &= 3 C_H \Delta G_F^{(6)}\frac{\hat v^2}{ m_h^2} + \frac{C_{H^6}^{(+)}}{4} + 3 C_{H^8}\frac{\hat v^2}{ m_h^2} - \Delta G_F^{(8)} \, ,
\end{aligned}
\end{equation}
allowing us to express $\lambda$ in terms of the Wilson coefficients $C_H, C_{H^6}^{(+)}$, and $C_{H^8}$, as well as the shifts of Fermi's constant introduced in the previous paragraph.

\paragraph{Top Yukawa coupling.} 
\label{sec_yukawa}
In the SM, the fermion Yukawa couplings are directly proportional to the respective fermion mass. For the top quark, this is modified by the two effective operators shown in the right panel of~\cref{tab_Yukawa_ops} and by the correction to $v_T$.

Denoting the flavour combinations entering the top-quark Lagrangian as
\begin{align}
    C_{tH} = [C_{uH}]^{33} \, , \qquad C_{t^2 H^5} = [C_{quH^5}]^{33} \, ,
\end{align}
we cast the mass term of the top quark after EWSB and after inserting the relations~\eqref{eq_vTsqu} and~\eqref{eq_vT_pert}, in the form
\begin{align}
\label{eq.L_yt}
\mathcal{L}_{\mathrm{SMEFT}} \supset -\frac{1}{\sqrt2} \left(y_t\hat v+\frac{\hat v^2}{\Lambda^2}\Delta m_t^{(6)}+\frac{\hat v^4}{\Lambda^4}\Delta m_t ^{(8)} \right) (\bar{t}_L t_R + \mathrm{h.c.}) \, , 
\end{align}
with
\begin{align}
\Delta m_t^{(6)} &= \frac{\hat v}{2}\left( y_t\Delta G_F^{(6)} -C_{tH}\right)\,,
\\
\Delta m_t^{(8)} &= 
\frac{y_t \hat v}{8}  \left(3(\Delta G_F^{(6)})^2 +4 \Delta G_F^{(8)} \right) - \frac{3}{4} \hat v C_{tH}\Delta G_F^{(6)}
-\hat v\frac{C_{t^2H^5}}{4} \,.
\end{align}
 Equating the right-hand side of~\cref{eq.L_yt} to $(-m_t\,\bar tt)$ and solving for $y_t$ order by order in $1/\Lambda$ we have
 \begin{align}
\label{eq_yt_redef}
    y_t &= \frac{\sqrt{2}m_t}{\hat v}+\frac{\hat v^2}{\Lambda^2}\Delta y_t^{(6)}+\frac{\hat v^4}{\Lambda^4}\Delta y_t^{(8)} + \mathcal{O}(\hat v^6/\Lambda^6)
\end{align}
with
\begin{align}
    \Delta y_t^{(6)} &= \frac{C_{tH}}{2} - \frac{m_t}{\sqrt{2} \hat v}\Delta G_F^{(6)}\,,
    \\
    \Delta y_t^{(8)} &=  - \frac{m_t}{4\sqrt2\hat v}\left((\Delta G_F^{(6)})^2 + 4 \Delta G_F^{(8)}\right) + \frac{1}{2}C_{tH}\Delta G_F^{(6)}+ \frac{C_{t^2H^5}}{4}\,.
\end{align}
We assume the mass terms of the remaining quarks $q = u, d, s, c$, and $b$ to remain unaffected by SMEFT corrections as, under the flavour symmetry assumptions made here, the corresponding dimension-6 and dimension-8 operators are necessarily suppressed by the corresponding light-quark Yukawa couplings, $y_q \ll 1$.\footnote{For discussions of the scenario of significantly enhanced light-quark Yukawa couplings in di-Higgs production, see e.g. refs.~\cite{Alasfar:2019pmn, Egana-Ugrinovic:2021uew, Alasfar:2022vqw}.} Note that~\cref{eq_yt_redef} represents the definition of the $y_t$ parameter as a function of observable quantities: it should not be interpreted as a modification of the $\bar tth$ interaction. The expression for the latter is provided in~\cref{eq:kappa_t}. Compared to~\cref{eq_yt_redef}, it receives additional direct contributions proportional to $C_{tH},\,C_{t^2H^5}$ and corrections proportional to $\Delta_h^{(6)},\, C_{H^6}^{(+)}$ from~\cref{eq_Higgs_field_redef}.

\subsection{Completing the list of operators}\label{sec_direct_ops}
\begin{table}[t]
\begin{center}
\begin{adjustbox}{width=0.9\textwidth,center}
\begin{minipage}[t]{7cm}
\renewcommand{\arraystretch}{1.5}
\begin{tabular}[t]{|c|c|}
\hline
$\mathcal{O}_{G^2H^2D^2}^{(1)}$  &  \color{red} $(\alpha_s/4 \pi)(D^{\mu} H^{\dag} D^{\nu} H) G_{\mu\rho}^A G_{\nu}^{A \rho}$ \\
$\mathcal{O}_{G^2H^2D^2}^{(2)}$  &  \color{red}$(\alpha_s/4 \pi)(D^{\mu} H^{\dag} D_{\mu} H) G_{\nu\rho}^A G^{A \nu\rho}$ \\
${}^\dagger [\mathcal{O}_{q^2H^2D^3}^{(1)}]^{pr}$  &  $i (\bar{Q}_p \gamma^{\mu} D^{\nu} Q_r) (D_{(\mu}D_{\nu)}H^{\dag} H)$ \\
${}^\dagger [\mathcal{O}_{q^2H^2D^3}^{(2)}]^{pr}$  &  $i (\bar{Q}_p \gamma^{\mu} D^{\nu} Q_r) (H^{\dag} D_{(\mu}D_{\nu)} H)$ \\
${}^\dagger [\mathcal{O}_{q^2H^2D^3}^{(3)}]^{pr}$  &  $i (\bar{Q}_p \gamma^{\mu} \tau^I D^{\nu} Q_r) (D_{(\mu}D_{\nu)}H^{\dag} \tau^I H)$ \\
${}^\dagger [\mathcal{O}_{q^2H^2D^3}^{(4)}]^{pr}$  &  $i (\bar{Q}_p \gamma^{\mu} \tau^I D^{\nu} Q_r) (H^{\dag} \tau^I D_{(\mu}D_{\nu)} H)$ \\
${}^\dagger [\mathcal{O}_{u^2H^2D^3}^{(1)}]^{pr}$  &  $i (\bar{u}_p \gamma^{\mu} D^{\nu} u_r) (D_{(\mu}D_{\nu)}H^{\dag} H)$ \\
${}^\dagger [\mathcal{O}_{u^2H^2D^3}^{(2)}]^{pr}$  &  $i (\bar{u}_p \gamma^{\mu} D^{\nu} u_r) (H^{\dag} D_{(\mu}D_{\nu)} H)$ \\
${}^\dagger [\mathcal{O}_{d^2H^2D^3}^{(1)}]^{pr}$  &  \color{blue} $i (\bar{d}_p \gamma^{\mu} D^{\nu} d_r) (D_{(\mu}D_{\nu)}H^{\dag} H)$ \\
${}^\dagger [\mathcal{O}_{d^2H^2D^3}^{(2)}]^{pr}$  &  \color{blue} $i (\bar{d}_p \gamma^{\mu} D^{\nu} d_r) (H^{\dag} D_{(\mu}D_{\nu)} H)$ \\
\hline
\end{tabular}
\end{minipage}
\hspace{2cm}
\begin{minipage}[t]{7cm}
\renewcommand{\arraystretch}{1.5}
\begin{tabular}[t]{|c|c|}
\hline
$[\mathcal{O}_{u^2GH^2D}^{(1)}]^{pr}$  &  $(\bar{u}_p \gamma^\nu T^A u_r) D^{\mu} (H^\dag H) G_{\mu\nu}^A$ \\
$[\mathcal{O}_{q^2GH^2D}^{(1)}]^{pr}$  &  $(\bar{Q}_p \gamma^\nu T^A \tau^I Q_r) D^{\mu} (H^\dag \tau^I H) G_{\mu\nu}^A$ \\
$[\mathcal{O}^{(5)}_{q^2 G H^2 D}]^{pr}$ & $(\bar{Q}_p \gamma^{\nu} T^A Q_r) D^{\mu} (H^{\dagger} H) G^A_{\mu \nu}$ \\
${}^\dagger [\mathcal{O}_{quH^3D^2}^{(1)}]^{pr}$  & $(D_\mu H^\dag D^\mu H) (\bar Q_p u_r \widetilde H)$ \\
${}^\dagger [\mathcal{O}_{quH^3D^2}^{(2)}]^{pr}$  & $(D_\mu H^\dag \tau^I D^\mu H) (\bar Q_p u_r \tau^I \widetilde H)$ \\
${}^\dagger [\mathcal{O}_{quH^3D^2}^{(5)}]^{pr}$  & $(D_\mu H^\dag H) (\bar Q_p u_r D^\mu \widetilde H)$ \\
\hline
\end{tabular}
\end{minipage}
\end{adjustbox}
\end{center}
\caption{Dimension-8 operators that do not modify the SM Lagrangian but contribute to di-Higgs production from gluon fusion at tree-level or via one-loop topologies. The symmetrised derivatives are defined as $D_{(\mu} D_{\nu)} = \frac{1}{2} \left(D_{\mu} D_{\nu} + D_{\nu} D_{\mu}\right)$, $Q$ is a left-handed quark doublet, $d$ a right-handed down-type quark, and $u$ a right-handed up-type quark. $p,r$ are flavour indices. The operators marked in red are expected to arise with a loop-suppression from a weakly-coupled and renormalisable UV completion \cite{Arzt:1994gp, Einhorn:2013kja, Craig:2019wmo, Grojean:2024tcw}. We multiply them by an explicit factor $g_s^2/(4\pi)^2 = \alpha_s/4\pi$  to reflect this assumption. Operators marked in blue are pure light-quark contributions, see~\cref{sec_light_quarks} for further details. A dagger indicates that the operator enters the Lagrangian with its Hermitian conjugate. All Wilson coefficients are assumed to be real.}
\label{tab_remaining_ops}
\end{table}

For the remaining set of operators that give a direct contribution to di-Higgs production, we only include CP-preserving structures and neglect light-quark operators that drop out under our flavour-symmetry assumptions in the limit of vanishing light-quark Yukawa couplings. Furthermore, we assume a weakly-coupled and renormalisable UV completion, such that we only consider loop-generated operators which enter the process at tree-level, effectively singling out operators giving rise to Higgs-gluon contact interactions, namely $\mathcal{O}_{H G}$, $\mathcal{O}_{G^2H^4}^{(1)}$, $\mathcal{O}_{G^2H^2D^2}^{(1)}$, and $\mathcal{O}_{G^2H^2D^2}^{(2)}$.\footnote{Operators omitted here include $\mathcal{O}_{quGH^3},\, \mathcal{O}_{quGHD^2}^{(1)},\, \mathcal{O}^{(1)}_{quG^2H}$, and $\mathcal{O}_{q^2G^2D}^{(1)}$ defined in ref.~\cite{Murphy:2020rsh}, as well as other operators in the Murphy basis with analogous Lorentz structures. All of them contribute to $gg\to hh$ via one-loop diagrams, but can only be generated at one-loop in weakly-coupled UV completions~\cite{Craig:2019wmo}.} 
We also introduce a factor of $g_s^2/(4\pi)^2 = \alpha_s/4\pi$ multiplying these four operators, consistently with their assumed one-loop origin. 

The full list of additional operators considered can be found in~\cref{tab_remaining_ops}, while a representation of the relevant interactions after EWSB is relegated to~\cref{sec_Lagrangian_after_EWSB}. 

Consistently with our flavour symmetry assumptions, we only consider flavour-diagonal entries of the fermionic operators.\footnote{
For the sake of generality, here we actually use a notation that distinguishes $[C]^{11}\neq [C]^{22}\neq [C]^{33}$ for all fermionic operators. The expressions given are those one would obtain in the absence of flavour symmetries, as all dimension-8 flavour-violating interactions are removed in the calculation by the interference with QCD vertices. Nevertheless, they effectively respect a $U(2)_q\times U(2)_u\times U(3)_d$ flavour symmetry, that can be explicitly restored by replacing $\sum_{p=1,2}[C_i]^{pp}\to 2C_i^{\rm light}$ for operators with $q, u$ currents and $\sum_{p=1,2,3}[C_i]^{pp}\to 3 C_i$ for operators with $d$ currents.} 
As many of the corresponding Wilson coefficients only appear in fixed linear combinations in the final expressions, we additionally define the quantities
\begin{equation}
\begin{aligned}
    \hat{C}_{t^2 H^3 D^2} &= [C_{quH^3D^2}^{(1)}]^{33} - [C_{quH^3D^2}^{(2)}]^{33} + [C_{quH^3D^2}^{(5)}]^{33} \, , \\[4pt]
    \hat{C}_{t^2 H^2 D^3} &=  [C^{(1)}_{u^2 H^2 D^3}]^{33} + [C^{(2)}_{u^2 H^2 D^3}]^{33} + [C^{(1)}_{q^2 H^2 D^3}]^{33} \\
    &\hspace{0.1em}+ [C^{(2)}_{q^2 H^2 D^3}]^{33} -  [C^{(3)}_{q^2 H^2 D^3}]^{33} - [C^{(4)}_{q^2 H^2 D^3}]^{33} \, , \\[4pt]
    \hat{C}_{t^2 GH^2 D} &= [C_{q^2 GH^2 D}^{(5)}]^{33} - [C_{q^2 GH^2 D}^{(1)}]^{33} + [C_{u^2 GH^2 D}^{(1)}]^{33}  \, ,
\end{aligned}
\end{equation}
and
\begin{equation}
\begin{aligned}
 \hat{C}_{q^2 H^2 D^3} &= 
 \sum_{p = 1, 2} \left[[C^{(1)}_{u^2 H^2 D^3}]^{pp} + [C^{(2)}_{u^2 H^2 D^3}]^{pp} + 2 [C^{(1)}_{q^2 H^2 D^3}]^{pp} + 2[C^{(2)}_{q^2 H^2 D^3}]^{pp}\right] 
 \\
 &
 +  \sum_{p=1, 2, 3} \left[[C^{(1)}_{d^2 H^2 D^3}]^{pp} + [C^{(2)}_{d^2 H^2 D^3}]^{pp} \right] \\
&+ [C^{(1)}_{q^2 H^2 D^3}]^{33} + [C^{(2)}_{q^2 H^2 D^3}]^{33} + [C^{(3)}_{q^2 H^2 D^3}]^{33} + [C^{(4)}_{q^2 H^2 D^3}]^{33} \, ,
\end{aligned}
\label{eq.q2H2D3}
\end{equation}
such that 
\begin{equation}
\begin{aligned}
    \hat{C}_{q^2 H^2 D^3} + \hat{C}_{t^2 H^2 D^3} = \sum_{p = 1, 2, 3} \Bigg\{[C_{u^2 H^2 D^3}^{(1)}]^{pp} + [C_{u^2 H^2 D^3}^{(2)}]^{pp} + [C_{d^2 H^2 D^3}^{(1)}]^{pp} \\ 
    & \hspace{-16.8em} + [C_{d^2 H^2 D^3}^{(2)}]^{pp} + 2 [C_{q^2 H^2 D^3}^{(1)}]^{pp} + 2 [C_{q^2 H^2 D^3}^{(2)}]^{pp} \Bigg\} \, .
\label{equ_sum_2_fermion}
\end{aligned}
\end{equation}
This allows us to shorten the notation, expressing our results in terms of the following degrees of freedom:
\begin{equation}
\begin{aligned}
    \mathrm{dimension\text{-}6}&: \Big\{\,C_H\,,\,\Delta_h^{(6)}\,,\,C_{tH}\,,\,C_{HG}\,,\,\Delta G_F^{(6)}\,\Big\} \, , \\
    \mathrm{dimension\text{-}8}&: \Big\{C_{H^8}\,,\,C_{H^6}^{(+)}\,,\,C_{t^2 H^5}\,,\,C_{G^2 H^4}^{(1)}\,,\,C_{G^2 H^2 D^2}^{(1)}\,, \\ 
    &\hspace{1.5em}C_{G^2 H^2 D^2}^{(2)}\,, \hat{C}_{t^2 H^3D^2}\,,\,\hat{C}_{t^2 H^2 D^3}\,,\,\hat{C}_{t^2 GH^2 D}\,,\,\Delta G_F^{(8)}\,\Big\} \, ,
\end{aligned}
\label{eq:dof}
\end{equation}
where we omit $\hat{C}_{q^2 H^2 D^3}$ for reasons that will be presented in~\cref{sec_light_quarks}.

\begin{figure}[t] \centering
{\includegraphics[width=0.9\textwidth]{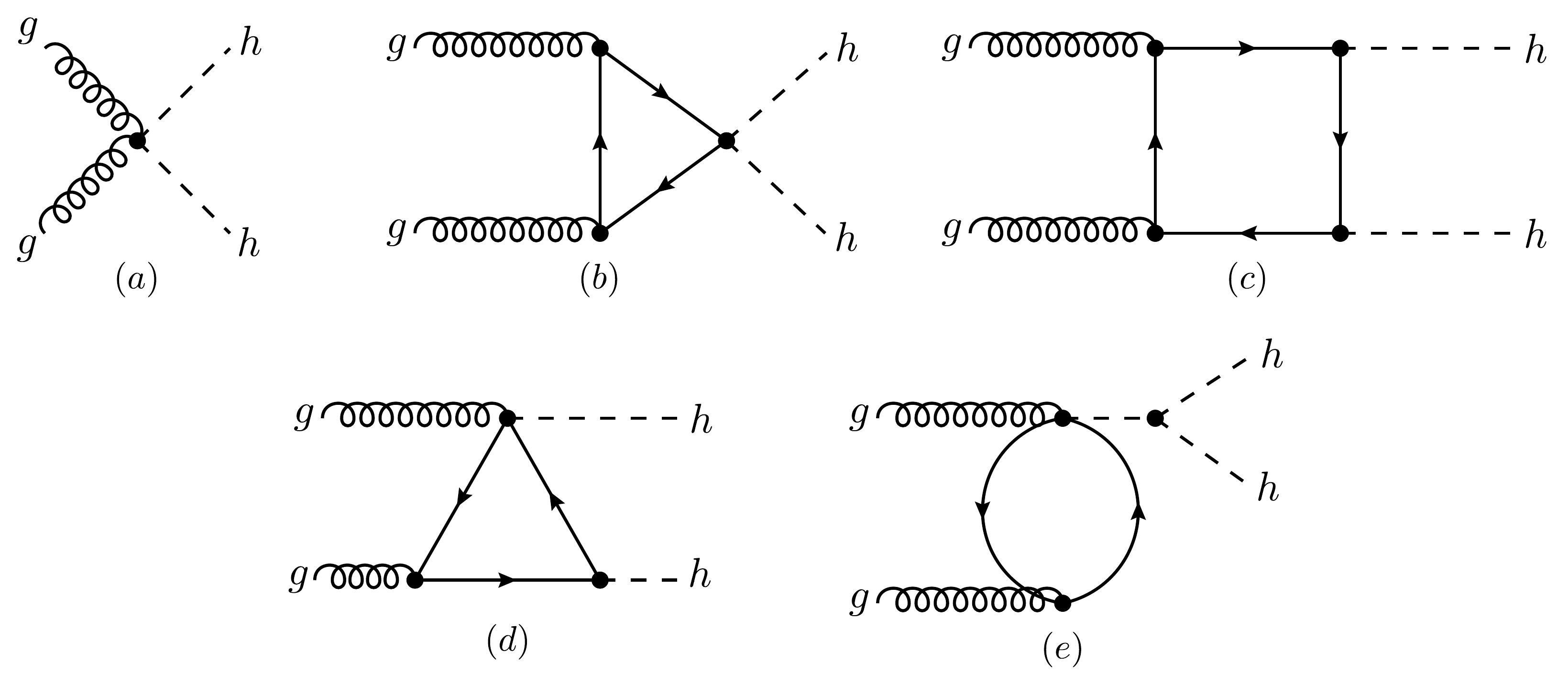}}
\caption{Representative diagrammatic topologies that enter the $gg\to hh$ amplitude up to one-loop level in the dimension-8 SMEFT. Diagrams similar to $(e)$ vanish, see the main text.}
\label{ggHH_diags}
\end{figure}

\section{Di-Higgs calculation} \label{sec_di_higgs_calculation}
In general, the $gg \rightarrow hh$ amplitude can be written in terms of two projection operators forming a basis for the most general allowed Lorentz structure~\cite{Glover:1987nx, Plehn:1996wb}:
\begin{align}
\label{amplitude_form_factors}
    \mathcal{M}(g_A\, g_B \rightarrow hh) = \delta^{AB} \left(\mathcal{M}_1 \, A_1^{\mu \nu} + \mathcal{M}_2 \, A_2^{\mu \nu}\right) \, \epsilon_{\mu}(p_1) \epsilon_{\nu}(p_2) \, .
\end{align}
Defining $p_1, p_2$ ($p_3, p_4$) as the momenta of the incoming gluons (outgoing Higgs bosons), the explicit formulae for the four-dimensional orthonormal projection operators expressed in terms of 
the square of the transverse momentum 
\begin{align}
    p_T^2 = \frac{2 (p_1 \cdot p_3)(p_2 \cdot p_3)}{(p_1 \cdot p_2)} - p_3^2
\end{align}
are given by
\begin{equation}
\begin{aligned}
    A_1^{\mu \nu} &= \frac{1}{\sqrt{2}} \left( g^{\mu \nu} - \frac{p_1^{\nu} p_2^{\mu}}{p_1 \cdot p_2}\right), \\
    A_2^{\mu \nu} &= \frac{1}{\sqrt{2}} \left( 
    g^{\mu \nu} + \frac{p_3^2 p_1^{\nu} p_2^{\mu}}{p_T^2 (p_1 \cdot p_2)} - 
    \frac{2 (p_2 \cdot p_3) p_1^{\nu} p_3^{\mu}}{p_T^2(p_1 \cdot p_2)} - \frac{2 (p_1 \cdot p_3) p_3^{\nu} p_2^{\mu}}{p_T^2(p_1 \cdot p_2)} + \frac{2 p_3^{\mu} p_3^{\nu}}{p_T^2}
    \right).
\end{aligned}
\end{equation}
The partonic cross section for the gluon fusion process is then expressed as
\begin{align} 
\hat{\sigma}(gg \rightarrow hh) = \int_{\hat{t}_{-}}^{\hat{t}_+} d\hat{t} \ \frac{1}{1024 \pi \hat{s}^2} \left[|\mathcal{M}_1|^2 + |\mathcal{M}_2|^2 \right] \, , 
\end{align}
where $\hat{t}$ is the Mandelstam variable associated with the momentum transfer and the integration limits are given by
\begin{align} 
\hat{t}_{\pm} = - \frac{\hat{s}}{2} \left(1 \mp \sqrt{1- \frac{4 m_h^2}{\hat{s}}} \right) + m_h^2 \, . 
\end{align}
The corresponding hadronic cross section for proton-proton collisions at the COM energy $\sqrt{s}$ is obtained by folding the partonic cross section with the gluon-gluon parton luminosity:
\begin{align} 
\sigma (pp \rightarrow hh) = \int_{4 m_h^2/s}^{1} d \tau \ \frac{d \mathcal{L}_{gg}}{d \tau} \ \hat{\sigma}(gg \rightarrow hh) \, .
\end{align}
Here, the partonic COM energy is given by
\begin{align} 
\hat{s}=x_1 x_2 s \,, \qquad \tau = x_1 x_2 \,, 
\end{align}
while the gluon luminosity function is defined as
\begin{align} 
\frac{d \mathcal{L}_{gg}}{d \tau} & = \int_{\tau}^{1} \frac{dx}{x} \, f_g(x, \mu_F) \, f_g(\tau/x, \mu_F) \, ,
\end{align}
where $f_g(x,\mu_F)$ denotes the gluon parton distribution function (PDF) evaluated at the factorisation scale $\mu_F$. \par
In our calculation of the form factors $\mathcal{M}_1$ and $\mathcal{M}_2$, we assume that all Wilson coefficients are real and for the continuation of the $\gamma_5$ matrix from four to $d$ dimensions, we employ the Breitenlohner--Maison--'t Hooft--Veltman (BMHV) scheme~\cite{tHooft:1972tcz, Breitenlohner:1977hr}. In this prescription, the $\gamma_{\mu}$ matrix is split into a four-dimensional and $(d-4)$-dimensional part as
\begin{align}
    \gamma_{\mu}^{(d)} = \gamma_{\mu}^{(4)} + \gamma_{\mu}^{(d-4)} \, ,
\end{align}
satisfying the (anti-)commutation relations
\begin{align}
    \{\gamma_{\mu}^{(4)}, \gamma_5\} = 0 \, , \qquad [\gamma_{\mu}^{(d-4)}, \gamma_5] = 0 \, ,
\end{align}
and the rule
\begin{equation}
  \gamma_\mu ^{(4)}  \left(1\mp \gamma_5\right) =   \frac{1}{2}\left(1\pm\gamma_5\right) \,\gamma_\mu^{(d)}\,\left(1\mp \gamma_5\right)\,,
\end{equation}
for chirality projectors.

The analytical expressions for the SMEFT form factors are provided in a \texttt{Mathematica} notebook, available as supplementary material.

\subsection{Relevant Feynman diagrams} \label{sec_diagrams}
The calculation of $gg\to hh$ up to one-loop order in the SMEFT at dimension-8 comprises a large number of Feynman diagrams. Some representative topologies are displayed in figure~\ref{ggHH_diags}.
Among the diagrams shown, only $(a)$--$(d)$ give non-zero contributions, while diagrams with topology $(e)$ vanish. 

Topologies $(a)$--$(d)$ are relevant for the dimension-6 calculation as well, with topology $(d)$ appearing when the loop-generated chromomagnetic operator is considered~\cite{Heinrich:2023rsd}. Note, however, that the interactions entering these diagrams in a dimension-8 calculation generally have a different Lorentz structure compared to those appearing at dimension-6. A full list of the relevant interactions can be found in~\cref{sec_Lagrangian_after_EWSB}.

\begin{figure}[t] \centering
\includegraphics[width=0.5\textwidth]{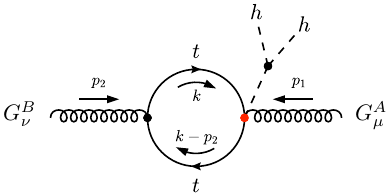}
\caption{Representation of diagram~($e$) of figure~\ref{ggHH_diags}, illustrating the analogy with the gluon self-energy. The red dot denotes the insertion of an operator of the $\psi^2 X H^2 D$ or $\psi^2 H^2 D^3$ class, such as $\mathcal{O}_{u^2GH^2D}^{(1)}$.}
\label{diagram_e_self_energy}
\end{figure}

The vanishing of the bubble-like topology $(e)$ of figure~\ref{ggHH_diags} can be explained as follows. For concreteness, we will consider the case of the contribution involving
\begin{align}
    [\mathcal{O}_{u^2GH^2D}^{(1)}]^{pr} = (\bar{u}_p \gamma^\nu T^A u_r) D^{\mu} (H^\dag H) G_{\mu\nu}^A \, ,
\end{align}
although the argument applies to the other operators of the $\psi^2 X H^2 D$ and $\psi^2 H^2 D^3$ classes as well. The fermionic current appearing in the operator is the same structure contained in the QCD covariant derivative
\begin{align}
    \bar{u}_p i \slashed{D} u_p = \bar{u}_p (i \partial_{\mu}\gamma^{\mu} - g_s G_{\mu}^A T^A \gamma^{\mu}) u_p \,\supset\, -g_s (\bar{u}_p \gamma^\mu T^A u_p) G_{\mu}^A \, .
\end{align} 
Hence, the corresponding amplitude $\mathcal{M}_{(e)} $ is expected to reproduce the same structure that appears in the gluon self-energy amplitude $\mathcal{M}_{GG}$ (shown in figure~\ref{diagram_e_self_energy}), times an additional kinematic factor $\mathcal{K}$ due to the $D^\mu(H^\dag H)G^A_{\mu\nu}$ structure. With the appropriate index contractions:
\begin{align}
\mathcal{M}_{(e)} &= \frac{1}{g_s}\frac{ C_{u^2GH^2D}^{(1)}}{\Lambda^4}
\mathcal{M}_{GG,AB}^{\nu\rho} \,\mathcal{K}_{\mu\rho}(p_1,p_{hh}) \epsilon_{\nu}(p_2) \epsilon^{\mu}(p_1)\,,
\\[2mm]
\mathcal{M}_{GG,AB}^{\nu\rho} &= \delta_{AB}\, \frac{\alpha_s}{\pi}\, \Pi(p_2^2)\left(p_2^{\nu} p_2^{\rho} - p_2^2 g^{\nu \rho} \right) \,,
\\
\mathcal{K}_{\mu\rho}(p_1,p_{hh}) &= g_{\mu\rho} \,p_1\cdot p_{hh} - p_{1\rho}\, p_{hh,\mu}\,, 
\end{align}
where $p_{hh} = - (p_1+p_2)$ is the incoming momentum of the Higgs pair and $\Pi(p_2^2)$ the function resulting from the loop integral.
The product $\mathcal{M}_{GG,AB}^{\nu\rho} \epsilon_\nu(p_2)$ vanishes exactly when $G_\nu^B$ is on shell ($p_2^2=0,\; \epsilon(p_2)\cdot p_2 =0$), independently of the $\mathcal{K}(p_1,p_{hh})$ factor.  
This argument applies to any effective operator with a chirality-preserving quark current and leading to the same bubble topology.

\subsection{UV renormalisation}
\begin{figure}[t] \centering
{\includegraphics[width=0.35\textwidth]{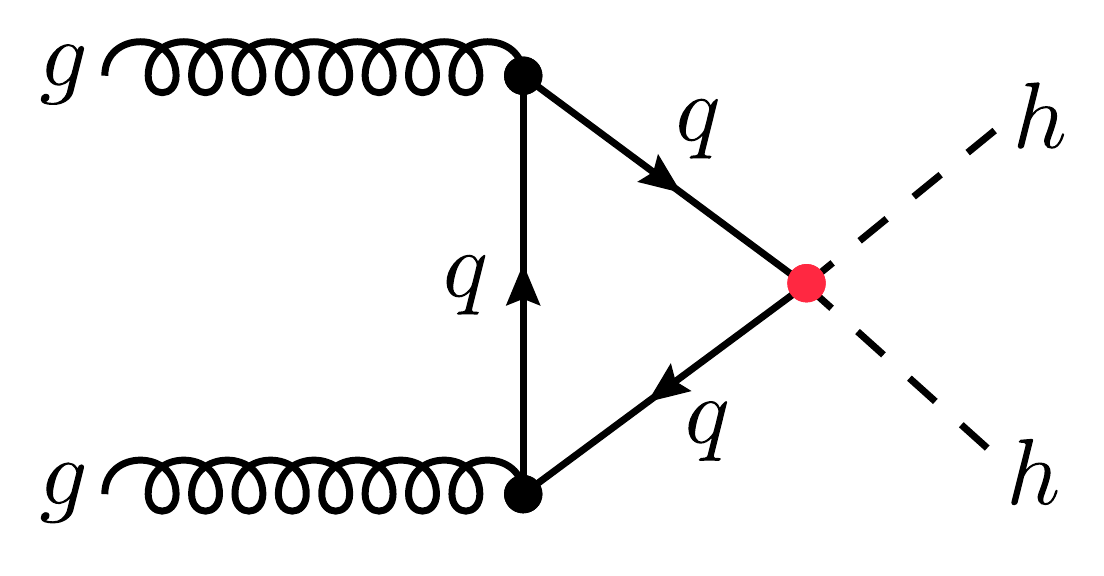}}
\caption{Divergent one-loop topology. The red dot denotes an insertion of any of the dimension-8 Wilson coefficients listed in~\cref{equ_sum_2_fermion,equ_divergence}.}
\label{ggHH_divergence}
\end{figure}

In the calculation of the one-loop dimension-8 form factors, one encounters UV-divergent contributions, which originate from $\psi^2 H^2 D^3$ operator insertions in the triangle topology as shown in figure~\ref{ggHH_divergence}.
Using dimensional regularisation in $d = 4 - 2 \epsilon$ dimensions, the divergent parts of the form factors amount to
\begin{equation}
\begin{aligned}
    \mathcal{M}_1 |_{\mathrm{div}} = 0 \, , \qquad
    \mathcal{M}_2 |_{\mathrm{div}} = -\frac{\alpha_s \hat{s} p_T^2}{6 \sqrt{2} \pi \Lambda^4 \epsilon} \left(\hat{C}_{q^2 H^2 D^3} + \hat{C}_{t^2 H^2 D^3} \right) \, .
\label{equ_divergence}
\end{aligned}
\end{equation}
Since the divergence does not depend on the quark flavour, all flavours give the same contribution and the doublet operators enter with a factor of two. Due to the Pauli matrix structure of $\mathcal{O}_{q^2 H^2 D^3}^{(3)}$ and $\mathcal{O}_{q^2 H^2 D^3}^{(4)}$ the divergences of the up-type and down-type diagrams cancel out such that they do not enter in~\cref{equ_divergence}. 
The counterterms needed to absorb these divergences are given by the operators $\mathcal{O}_{G^2 H^2 D^2}^{(1)}$ and $\mathcal{O}_{G^2 H^2 D^2}^{(2)}$, which generate the form factors
\begin{equation}
\begin{aligned}
    \mathcal{M}_1 |_{\mathrm{c.t.}} &= \frac{\alpha_s \hat{s}(\hat{s}-2m_h^2)}{8 \sqrt{2} \pi} \left[\frac{\delta C^{(1)}_{G^2 H^2 D^2}}{\Lambda^4} + 4 \frac{\delta C^{(2)}_{G^2 H^2 D^2}}{\Lambda^4} \right]\, , \\
    \mathcal{M}_2 |_{\mathrm{c.t.}} &= -\frac{\alpha_s \hat{s} p_T^2}{4\sqrt{2} \pi} \frac{\delta C^{(1)}_{G^2 H^2 D^2}}{\Lambda^4}\, ,
\end{aligned}
\end{equation}
such that $\overline{\mathrm{MS}}$ renormalisation yields
\begin{equation}
\begin{aligned}
    \delta C^{(1)}_{G^2 H^2 D^2} = - \frac{2\Delta}{3} \left(\hat{C}_{q^2 H^2 D^3} + \hat{C}_{t^2 H^2 D^3} \right) \, , \qquad 
    \delta C^{(2)}_{G^2 H^2 D^2} = \frac{\Delta}{6} \left(\hat{C}_{q^2 H^2 D^3} + \hat{C}_{t^2 H^2 D^3} \right) \, ,
\end{aligned}
\end{equation}
with
\begin{align}
    \Delta = \frac{1}{\epsilon} - \gamma_E + \log(4 \pi)
\end{align}
and $\gamma_E \approx 0.577$ the Euler--Mascheroni constant. We performed an independent check of our counterterms using \texttt{Matchete}~\cite{Fuentes-Martin:2022jrf} and compared with the results obtained in ref.~\cite{DasBakshi:2022mwk}.

\subsection{Light-quark operators} \label{sec_light_quarks}
The light-quark two-fermion operators of~\cref{tab_remaining_ops} (namely the families $\mathcal{O}_{q^2H^2D^3}^{(n)}, \mathcal{O}_{d^2H^2D^3}^{(n)},$ and $\mathcal{O}_{u^2H^2D^3}^{(n)}$) deserve special attention, as, besides contributing to $gg\to hh$ at one-loop, they also induce the competing $q\bar q\to hh$ process at tree-level.

\paragraph{Gluon fusion.}
\begin{figure}[t] \centering
{\includegraphics[width=0.35\textwidth]{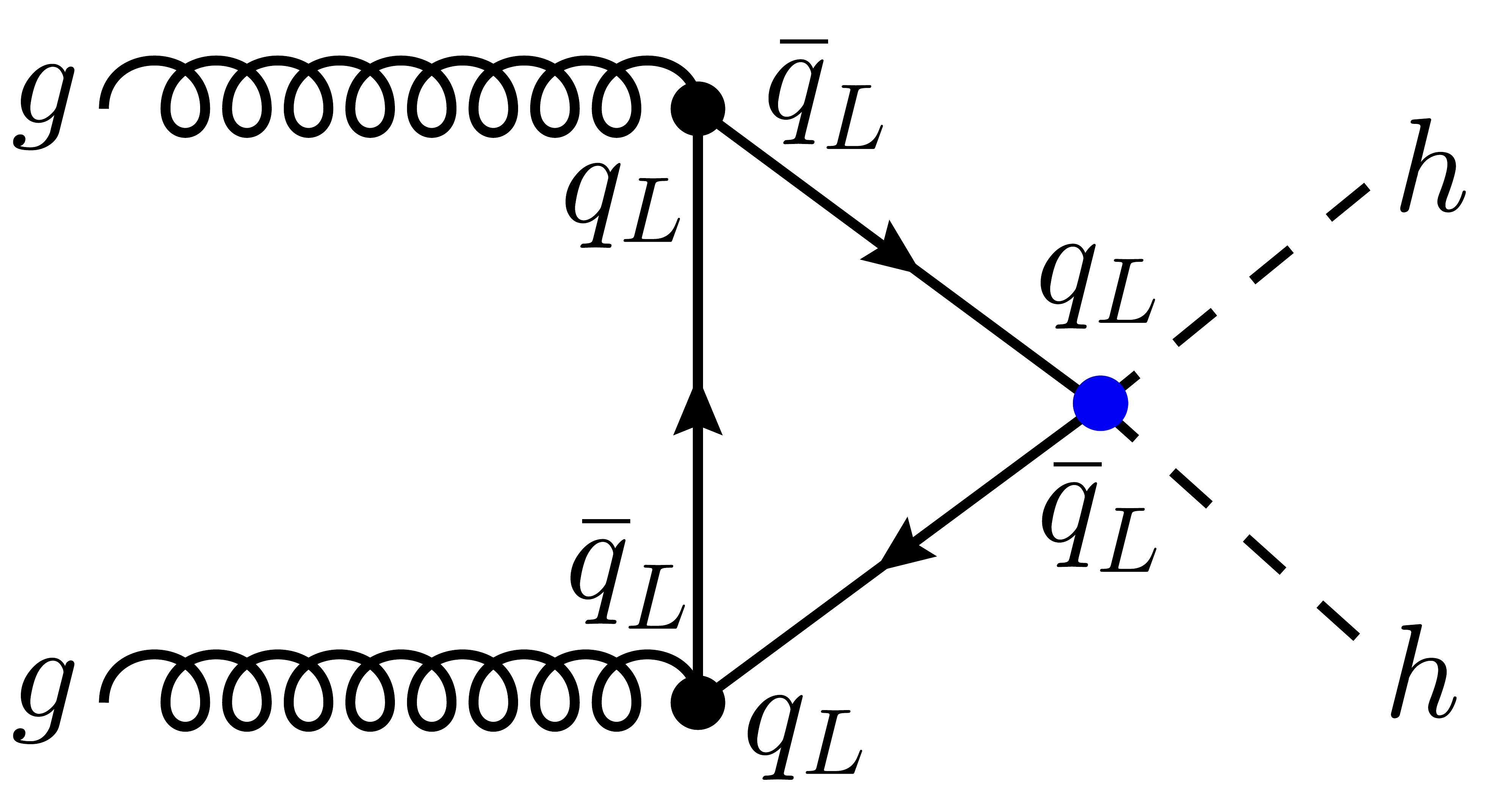}}
\caption{Representative light-quark contribution to di-Higgs production from gluon fusion in the dimension-8 SMEFT. We explicitly show the chirality structure as it arises from an insertion of one of the $\mathcal{O}_{q^2H^2D^3}^{(n)}$ operators (blue dot). The same holds for right-handed operators $\mathcal{O}_{d^2H^2D^3}^{(n)}$ and $\mathcal{O}_{u^2H^2D^3}^{(n)}$ with trivial adjustments of the chiralities.}
\label{ggHH_chirality}
\end{figure}
The light-quark operators introduce, schematically, interactions with chirality structures $\bar{q}_L q_L h^2$ or $\bar{q}_R q_R h^2$ (see~\cref{sec_Lagrangian_after_EWSB} for the full expressions) 
which induce \emph{unsuppressed} contributions to $gg\to hh$ via triangle diagrams as shown in figure~\ref{ggHH_chirality}.\footnote{Couplings $\bar q_L q_L h,\, \bar q_R q_R h$ with \emph{one} Higgs are also induced, and they contribute via diagrams with an $s$-channel Higgs exchange. As the latter are suppressed by the off-shell Higgs propagator, the discussion in this section will focus on the contact vertex. }

Being chirality-preserving, the corresponding Wilson coefficients do not carry Yukawa suppressions when a flavour symmetry is assumed. 
Furthermore, as the two QCD vertices also preserve chirality, the triangle loop with this operator insertion remains non-vanishing in the $m_q\to 0$ limit. This implies that, unlike in the SM and dimension-6 SMEFT cases, \emph{all} quarks give identical, non-zero contributions via these operators, regardless of their mass. 
The result is proportional to the combination $\hat{C}_{q^2 H^2 D^3}$ defined in~\cref{eq.q2H2D3}.

\paragraph{Light-quark fusion.} The light-quark operators also contribute to
\begin{align}
    q \bar{q} \to hh \, 
\end{align}
via the same contact interactions.

This process occurs at tree-level, with both particles in the initial state having the same chirality. 
Both the SM and dimension-6 SMEFT contributions to this process are negligible, because up to that order we only have interactions with the chirality structure $(\bar q_L q_R)h^2$, which, under a flavour symmetry assumption, are proportional to the light Yukawa couplings. 
The leading contribution is then the squared dimension-8 one, that carries an EFT suppression of $\mathcal{O}(\Lambda^{-8})$, but no further loop or light Yukawa suppressions. 
The combination of Wilson coefficients entering the total $q\bar q\to hh$ cross section will be different from $\hat C_{q^2H^2D^3}$, because the proton PDFs distinguish the quark flavours. In this sense, accounting for this process would help to break one of the flat directions encountered in the gluon-initiated channel.

Performing a complete calculation of the $q\bar q$ contribution to $pp\to hh$ in the dimension-8 SMEFT is beyond the scope of this work. On the other hand, neglecting it could bias the results obtained for the Wilson coefficient $\hat C_{q^2H^2D^3}$. For this reason, we choose to neglect this parameter in the studies presented in~\cref{sec_pheno}, and to provide a brief phenomenological study of those operators, accounting for both production modes, in~\cref{app_LQ}. 
A complete study of $q\bar q\to hh$ in the SMEFT at dimension-8 is left to future work.

\subsection{Comparison to Higgs Effective Field Theory}\label{sec_heft_comparison}
While the SMEFT assumes the physical Higgs to be part of an $SU(2)_L$ doublet, the HEFT relaxes this assumption by treating the three Goldstone boson degrees of freedom $\pi^i$ and the physical Higgs $h$ independently and packing them into the building blocks
\begin{align}
    \mathbf{U} = \exp\left(\frac{i}{v} \, \pi^i \sigma^i \right) \, , \qquad \mathcal{F}_i(h) = 1+ a_i \frac{h}{v} + b_i \frac{h^2}{v^2} + \dots ,
\end{align}
where $\mathbf{U}$ is a bi-doublet of the partially gauged $SU(2)_L\times SU(2)_R$ symmetry, while $h$, and therefore $\mathcal{F}_i(h)$, are singlets.
This difference in the construction of the HEFT scalar sector has important consequences for the organisation of the HEFT expansion and its power counting~\cite{Buchalla:2013eza, Gavela:2016bzc, Brivio:2025yrr}. In particular, as pertinent in the presence of non-linear field representations, the HEFT operators are not sorted by their mass-dimension but according to their chiral dimension 
\begin{align}
    N_{\chi}= -2 +q +\frac{f}{2}+N_{\chi}^{\kappa} \, ,
\end{align}
with $q$ the number of derivatives, $f$ the number of fermion fields, and $N_{\chi}^{\kappa}$ the chiral dimension of the coupling constants, which, when all effective operators are normalised according to the Naive Dimensional Analysis (NDA) prescription~\cite{Manohar:1983md,Gavela:2016bzc}, are given by $N_{\chi}[g_s, y_t] = 1$ and $N_{\chi}[\lambda] = 2$.
Correspondingly, amplitudes with $L$ loops and $n$ external legs can be sorted according to the order
\begin{align}
N_{\rm HEFT}^{s, \mathcal{M}} = n-2+2 L +\sum_{i \in \text{vert}} N_{\chi, i} \, ,
\label{eq_nheft}
\end{align}
assuming a treatment of $g_s$ similar to the other SM gauge couplings, where the sum runs over the diagram's vertices \cite{Brivio:2025yrr}. 
Complete bases of HEFT operators were proposed in refs.~\cite{Buchalla:2013rka,Brivio:2016fzo,Sun:2022ssa,Sun:2022snw}. 
Here we will only consider those entering the calculation of $gg\to hh$ presented in refs.~\cite{Brivio:2025sib,Schmid:2026phd}, which neglects EW gauge bosons and EW loop corrections, and 
retains diagrams with $N_{\rm HEFT}^{s,\mathcal{M}}\leq 6$. Implicitly, this choice is designed to allow the consistent calculation of the $gg\to hh$ cross section up to $N_{\rm HEFT}^s = 10$. At the level of squared matrix elements, one will retain: the square of $N_{\rm HEFT}^{s,\mathcal{M}}=4$ amplitudes,  giving $N_{\rm HEFT}^s=8$ contributions to the cross section, the interference between $N_{\rm HEFT}^{s,\mathcal{M}}=4$ and $N_{\rm HEFT}^{s,\mathcal{M}}=6$ diagrams, giving $N_{\rm HEFT}^s=10$, and the square of real-emission diagrams ($N_{\rm HEFT}^{s,\mathcal{M}}=5$), which also gives $N_{\rm HEFT}^s=10$.

The calculation of refs.~\cite{Brivio:2025sib,Schmid:2026phd} applies for the first time the power counting of ref.~\cite{Brivio:2025yrr} and it extends previous results in the literature.
Higgs pair production in gluon fusion has been computed in HEFT at NLO QCD in refs.~\cite{Buchalla:2018yce, Heinrich:2020ckp} and with anomalous couplings at NNLO QCD employing the infinite top mass limit for the NNLO amplitudes in ref.~\cite{deFlorian:2021azd}. In particular, 
ref.~\cite{Buchalla:2018yce} computed the NLO QCD corrections with full top quark mass dependence using the LO HEFT Lagrangian.  
Compared to this result,
refs.~\cite{Brivio:2025sib,Schmid:2026phd} introduce fermionic $N_\chi=2$ operators and gluon-Higgs $N_\chi=4$ operators (see~\cref{operators_di_higgs_heft}) and complete the relevant set of scattering amplitudes.
More recently, ref.~\cite{Ding:2026psg} computed a set of EW corrections.

\begin{table}[t]\centering
\renewcommand{\arraystretch}{1.3}
\begin{tabular}{c|c|c|c}
\hline
\textbf{HEFT Operator} & $N_{\chi}$ & \parbox[c][1.3cm]{2.7cm}{\centering Relevant HEFT parameters}&
\parbox[c][1.3cm]{4cm}{\centering Mass-dimension of SMEFT equivalent} \\\hline
$G_{\mu \nu}^A G^{A \mu \nu}$ & $0$ & & $4$ \\
$\lambda v^4\mathcal{V}(h)$ & $0$ & $\kappa_\lambda$&  $4-\infty$ \\
$\bar{Q}_L i\slashed{D} Q_L$  & $0$ & & $4$ \\
$^\dag\;$  $\bar{Q}_L \mathbf{U} \mathcal{Y}_Q(h) Q_R$ & $0$ & $\kappa_t,\, \kappa_{tt}$& $4-\infty$ \\\hline
\color{red}
$g_s^2 G_{\mu \nu}^A G^{A \mu \nu} \mathcal{F}_G(h)$ & $2$ & $\kappa_g,\,\kappa_{gg}$ & $6-\infty$ \\
\color{red}
$^\dag\;$ $g_s y_t \bar{Q}_L \sigma^{\mu \nu} G_{\mu \nu}^A T^A \mathbf{U} Q_R \mathcal{F}_{C}(h)$ & $2$ & $d_c,\,a_c,\,b_c$& $6-\infty$ \\
$^\dag\;$  $y_t (\partial_{\mu} h  \partial^{\mu} h) \bar{Q}_L \mathbf{U} Q_R \mathcal{F}_{D}(h)$ & $2$ & $b_D$& $8-\infty$ \\
$^\dag\;$ $ih (\partial_{\mu} \partial_{\nu} h) ( \bar{Q}_L \gamma^{\nu} D^{\mu}Q_L) \mathcal{F}_{L}(h)$ & $2$ & $b_L$& $8-\infty$ \\
$^\dag\;$ $ih (\partial_{\mu} \partial_{\nu} h) ( \bar{Q}_R \gamma^{\nu} D^{\mu} Q_R )\mathcal{F}_{R}(h)$ & $2$ & $b_R$ &$8-\infty$ \\
$^\dag\;$ $g_s h (D_{\mu}\bar{Q}_L \gamma^{\nu} T^A   Q_L) G^{A \mu}_{\nu} \mathcal{F}_{L}'(h)$ & $2$ & $a_L'$&$8-\infty$ \\
$^\dag\;$ $g_s h (D_{\mu}\bar{Q}_R \gamma^{\nu} T^A Q_R) G^{A \mu}_{\nu} \mathcal{F}_{R}'(h)$ & $2$ & $a_R'$&$8-\infty$ \\\hline
\color{red}
$g_s^2 h^2 (D^{\mu} G^{A \nu \lambda}) (D_{\mu} G_{\nu \lambda}^A) \mathcal{F}_{G1}(h)$ & $4$ & $b_g^{(1)}$&$8-\infty$ \\
\color{red}
$g_s^2 h G^{A \lambda \nu} G_{\lambda}^{A \mu} (\partial_{\mu} \partial_{\nu} h) \mathcal{F}_{G2}(h)$ & $4$ & $b_g^{(2)}$&$8-\infty$ \\\hline
\end{tabular}
\caption{Classification of HEFT operators contributing to the $gg\to hh$ calculation in~\cite{Brivio:2025sib,Schmid:2026phd}.
The second column reports the chiral dimension. The third column lists the corresponding parameters entering the calculation, see~\cref{eq.LHEFT}. The last column reports the minimal mass-dimension at which the same phenomenological coupling appears in SMEFT. The ranges are unbounded as the correspondence involves SMEFT operators with arbitrarily many powers of $(H^\dag H)$.
Only top quark interactions are retained in the calculation:
$Q_L,\,Q_R$ represent third-generation left-handed and right-handed quark doublets, respectively. The remaining notation and colour-coding is the same as in~\crefrange{tab_Higgs_ops}{tab_remaining_ops}.
 }
\label{operators_di_higgs_heft}
\end{table}

The HEFT operators relevant to the calculation in refs.~\cite{Brivio:2025sib,Schmid:2026phd}, built starting from the bases of refs.~\cite{Sun:2022ssa, Sun:2022snw}, are listed in~\cref{operators_di_higgs_heft} together with their $N_\chi$, the corresponding HEFT parameters, and the mass dimension at which the same interactions arise in the SMEFT. 
For reference: all SM interactions belong to the order $N_\chi=0$, even when they are generalised to allow for arbitrary couplings of the Higgs boson. This includes, in particular, the parameters $\kappa_\lambda, \kappa_t, \kappa_{tt}$ of the so-called $\kappa$-framework~\cite{LHCHiggsCrossSectionWorkingGroup:2013rie}, namely modifications of the SM-like $h^3$ and $\bar tt h$ vertices, and the additional $\bar tt h^2$ interaction.
Within the assumption of a weakly-coupled UV completion, effective couplings of the Higgs boson to gluons (corresponding to $\kappa_g$, $\kappa_{gg}$) first arise at order $N_\chi=2$, as they are accompanied by a factor $g_s^2$.  At the same order, one finds the chromomagnetic dipole moment of the top quark (which is also loop-generated), as well as momentum-dependent $\bar tth^2, \bar tt G^{(2)}h^{(2)}$ interactions.\footnote{Similarly to the dimension-8 SMEFT case, analogous interactions involving light quarks also contribute to $gg\to hh$, but will be neglected in this discussion, consistently with the arguments in~\cref{sec_light_quarks}.} At order $N_\chi=4$, the only relevant operators are those inducing momentum-dependent $GGh^2$ vertices. 
The precise definitions of the HEFT parameters and their mapping to dimension-6 and dimension-8 SMEFT Wilson coefficients can be found in~\cref{app.L_HEFT_comparison}. Here we are mainly interested in an overall comparison between the two EFTs in terms of free parameters and organisation of the calculation.

To this end, it is useful to consider which parameters enter at each order in the calculation in SMEFT vs HEFT. This information is summarised in~\cref{tab_SMEFT_HEFT_orders}: in the SMEFT case, the calculation is organised in a dual expansion in loops (more precisely in $\alpha_s$) and in $N^{\mathcal{M}}_{\rm SMEFT} = \sum_{i\in {\rm vert}} (d_i-4)$, where $d_i$ is the mass-dimension of the operator generating the $i$-th vertex. The two expansions are independent of each other, so the calculation can be truncated at any loop and SMEFT order. 
On the other hand, $N_{\rm HEFT}^{s,\mathcal{M}}$, defined in~\cref{eq_nheft}, clearly ties the loop and EFT expansions together, such that one-loop (two-loop) diagrams containing $N_\chi=0$ operators lie at the same order as tree-level diagrams with one $N_{\chi} = 2$ ($N_{\chi} = 4$) operator insertion~\cite{Brivio:2025sib}.

\begin{table}[t]
\renewcommand{\arraystretch}{1.3}
\begin{tabular}{c|cc|c|c}
\hline
& \multicolumn{2}{c|}{\parbox[5mm]{2cm}{\centering\vskip-3mm insertions}}&&\\[-4mm]
 $L$& $d=6$& $d=8$& $N^{\mathcal{M}}_{\rm SMEFT}$& SMEFT parameters\\\hline
 1& --& --& 0& SM\\\hline
 tree& 1& -- & 2& $C_{HG}$\\
 1& 1& -- & 2& $C_{tH},\, C_H,\, \Delta_h^{(6)},\, \Delta G_F^{(6)}$\\
 \hline
 tree& --& 1 & 4& $C_{G^2H^4}^{(1)},\,C_{G^2H^2D^2}^{(1),(2)}$\\
 tree& 2& -- & 4& $C_{HG},\,C_H,\, \Delta_h^{(6)},\,\Delta G_F^{(6)}$\\
 1& --& 1 & 4& $C_{t^2H^5},\,\, C_{H^8},  C_{H^6}^{(+)}, \, \hat C_{t^2 H^3D^2},\,\hat C_{t^2H^2D^3},\, \hat C_{t^2GH^2D},\, \Delta G_F^{(8)} $\\
  1& 2& -- & 4& $C_{tH},\,C_H,\, \Delta_h^{(6)},\,\Delta G_F^{(6)}$ \\
 \hline
\end{tabular}
\\[4mm]
\begin{tabular}{c|c|ccc|c|c}
\hline
& &\multicolumn{3}{c|}{\parbox[5mm]{2cm}{\centering\vskip-3mm insertions}}&&\\[-4mm]
$n$& $L$& $N_\chi=0$& $N_\chi=2$& $N_\chi=4$& $N_{\rm HEFT}^{s,\mathcal{M}}$& HEFT parameters\
\\\hline
4& tree & any& 1& -- & 4 & $\kappa_g, \, \kappa_{gg}, \, \kappa_\lambda$ \\
4& 1 & any& --& -- & 4& SM + $\kappa_t\,,\kappa_{tt},\,\kappa_\lambda$\\
\hline
5& tree & any& 1& -- & 5&$\kappa_g, \, \kappa_{gg}, \, \kappa_\lambda$ \\
5& 1 & any& --& -- & 5& SM + $\kappa_t\,,\kappa_{tt},\,\kappa_\lambda$\\
\hline
4& tree & any& --& 1 & 6& $b_g^{(1)}, b_g^{(2)}$\\
4& tree & any& 2& -- & 6& $\kappa_g$ \\[2mm]
4& 1 & any& 1& -- & 6& \parbox{6.32cm}{\centering$\kappa_g,\, \kappa_{gg}, \,\kappa_t,\,\kappa_{tt},\,\kappa_\lambda ,\, b_D,\, d_c,\, a_c,\, b_c,$ $ (b_L+b_R), \, (a_L'+a'_R)$}\\[2mm]
4& 2 & any& --& -- & 6& SM + $\kappa_t\,,\kappa_{tt},\,\kappa_\lambda$\\
\hline
\end{tabular}
\caption{Comparison of the $gg\to hh$ calculation presented in this work (top) with the calculation in HEFT from refs.~\cite{Brivio:2025sib,Schmid:2026phd} (bottom). Each row corresponds to a class of amplitudes, defined by the number of loops $L$ and the number of insertions of EFT operators of a certain mass-dimension $d$ or chiral dimension $N_\chi$. The columns $N_{\rm SMEFT}^{\mathcal{M}}, \, N_{\rm HEFT}^{s,\mathcal{M}}$ report the overall EFT order of the diagram. The last column reports the EFT parameters contributing to the class. The entry ``SM'' indicates that the amplitude class contains pure-SM diagrams. The brackets, e.g. ($b_L+b_R$), signal that the parameters enter only in that specific combination. In both EFTs, Higgs-gluon operators and the chromomagnetic dipole moment of the top quark are assumed loop-generated in the UV matching, and only top quark contributions are included. $n$ is the number of external legs: $n=5$ amplitudes are real-emission diagrams. 
}\label{tab_SMEFT_HEFT_orders}
\end{table}

With~\cref{operators_di_higgs_heft,tab_SMEFT_HEFT_orders} at hand, one can observe the following:
\begin{enumerate}
\item There is no one-to-one correspondence between the HEFT and SMEFT orders at the level of operators. For instance, the $N_{\chi} = 2$ terms can correspond to either dimension-$6$ or dimension-$8$ SMEFT operators. Similarly, dimension-8 SMEFT operators can correspond to $N_\chi=2$ or $N_\chi=4$ HEFT operators. 

The origin of this ``misalignment'' can be traced back to SMEFT and HEFT being organised as expansions in different physical quantities: SMEFT expands in powers of $(v/\Lambda)$ treating them as of the same order as powers of $(p/\Lambda)$, where $p$ denotes a generic momentum or SM mass. HEFT, on the other hand, expands in $(p/\Lambda)$ treating it as of the same order as $(g_s/4\pi), \, (y_t/4\pi),\, (\sqrt{\lambda}/4\pi)$, but it does  \emph{not} expand in $(v/\Lambda)$. As a consequence, in SMEFT, the operator
\begin{equation}
\frac{1}{\Lambda^4}\mathcal{O}_{G^2H^4}^{(1)} = \frac32 \frac{\alpha_s}{4\pi} G_{\mu\nu}^A G^{A\mu\nu} \frac{v^2}{\Lambda^2} \frac{h^2}{\Lambda^2}+\dots\,,
\end{equation}
giving a coupling with a $(v/\Lambda)^2$ suppression,
is of the same order as 
\begin{equation}
\frac{1}{\Lambda^4}\mathcal{O}_{G^2H^2D^2}^{(1)} = \frac12\frac{\alpha_s}{4\pi}G_{\mu\rho}^AG^{A\rho}_{\nu} \frac{\partial^\mu h\partial^\nu h}{\Lambda^4} + \dots\,,
\end{equation}\
which gives an analogous coupling with a $(p/\Lambda)^2$ suppression.
In HEFT, on the other hand, the corresponding terms $\kappa_{gg}$ and $b_g^{(1)}$ belong to two different orders, with the former being less suppressed than the latter.

Conversely, in HEFT, the dipole operator
\begin{equation}
g_s y_t \bar Q_L \sigma^{\mu\nu} T^A \mathbf{U}Q_R G_{\mu\nu}^A \mathcal{F}_C(h)\,,
\end{equation}
carrying a $(g_s/4\pi)(y_t/4\pi)$ suppression,
is of the same order as the operators
\begin{equation}
\begin{aligned}
&i h (\partial_\mu \partial_\nu h) \bar Q_L \gamma^\nu D^\mu Q_L \mathcal{F}_L(h)\,,
&
&g_s h (D_\mu \bar Q_L \gamma^\nu T^A Q_L) G^{A\mu}_\nu \mathcal{F}_L'(h)\,,
\end{aligned}
\end{equation}
which carry respectively $(p/\Lambda)^2$ and $(g_s/4\pi)(p/\Lambda)$ suppressions. In SMEFT, only $(p/\Lambda)$ factors count towards the EFT suppression, so the corresponding operators lie at different orders.

\item There is no one-to-one correspondence between the HEFT and SMEFT orders at the level of amplitudes, either. 

For instance, a tree-level diagram with the $s$-channel Higgs exchange, scaling with $\kappa_g \kappa_\lambda$, is a LO diagram in HEFT (i.e. $N_{\rm HEFT}^{s,\mathcal{M}}=4$, the same order as SM diagrams), while in SMEFT it is  NLO in the EFT ($N_{\rm SMEFT}^{\mathcal{M}}=2$) when the $h^3$ interaction is fixed to its SM value, and NNLO ($N_{\rm SMEFT}^{\mathcal{M}}=4$) when two dimension-6 interactions are inserted simultaneously. This effect is due to the possibility of including arbitrarily many insertions of $N_\chi=0$ operators without increasing the HEFT order of a diagram, which, in general, leads to diagrams with several EFT insertions being retained in HEFT calculations but dropped in SMEFT ones.

As a further example, due to the HEFT expansion depending on $L$, one-loop and two-loop SM diagrams belong to the same HEFT orders as diagrams with $N_\chi>0$ operator insertions, while in SMEFT they all have $N_{\rm SMEFT}^{\mathcal{M}}=0$.

\item Considering SMEFT operators up to dimension-8 and HEFT operators up to $N_\chi=4$, the set of phenomenological interactions relevant to the corresponding $gg\to hh$ calculations is nearly the same, see~\cref{sec_Lagrangian_after_EWSB}. All the vertices relevant to the HEFT calculation arise in the SMEFT one as well, and vice versa. The only exception is the top chromomagnetic dipole operator, which is retained in the HEFT calculation but not in the SMEFT one: it only enters at one-loop and it is loop-generated in the UV, therefore it only produces $\alpha_s^2$ contributions that are dropped in our SMEFT calculation but belong to $N_{\rm HEFT}^{s,\mathcal{M}}=6$ in HEFT.

The same conclusion remains true if we compare the SMEFT calculation up to order $N_{\rm SMEFT}^{\mathcal{M}}=2$ with the HEFT calculation up to $N_{\rm HEFT}^{s,\mathcal{M}}=4$: in both cases one only has operators affecting $GGh(h), \bar tth(h)$, and $h^3$ interactions. Notably, for this conclusion to hold it is crucial to compare the EFT orders at the amplitude level rather than just the two Lagrangians: a priori, the HEFT up to $N_\chi=2$ contains many more interactions than SMEFT at $d=6$ (see~\cref{operators_di_higgs_heft}). However, most of those only enter $N_{\rm HEFT}^{s,\mathcal{M}}=6$ amplitudes (see~\cref{tab_SMEFT_HEFT_orders}).

\item In general, it is not possible to establish a one-to-one relation between the HEFT and SMEFT operators. One of the main reasons is the fact that HEFT is written in terms of the physical $h$ field while SMEFT uses the $H$ doublet, which takes a non-zero vacuum expectation value. Additional complications arise due to differences in the conventions chosen for the definitions of the respective bases, discussed in~\cref{app.L_HEFT_comparison}. 

A well-known example of this feature is the correlation/decorrelation of vertices involving different numbers of Higgs legs~\cite{Brivio:2013pma}: for instance, in the SMEFT at $d=6$, the $G^2h$ and $G^2h^2$ interactions are fully correlated, i.e. one has $\kappa_g=2\kappa_{gg}$. When including $d=8$ operators, the additional dependence on $C_{G^2H^4}^{(1)}$ breaks this degeneracy.
In general, couplings with different numbers of Higgs bosons are always independent by construction in HEFT. To achieve the same condition in SMEFT, one needs to re-sum the (in principle infinite) series in powers of $(H^\dag H)$ that multiplies the core operator structure. In the example at hand, the inclusion of the dimension-10 operator $G^A_{\mu\nu} G^{A\mu\nu} (H^{\dagger} H)^3$ would further disentangle the $G^2h^3$ coupling from the first two, the inclusion of the dimension-12 operator $G^A_{\mu\nu} G^{A\mu\nu} (H^{\dagger} H)^4$ would disentangle the $G^2h^4$ vertex, and so on.\footnote{A systematic discussion of the Higgs-gluon operators in the SMEFT and HEFT using amplitude methods can be found in ref.~\cite{Grober:2025vse} and corrections due to terms of the form $\sqrt{2\langle H^{\dagger}H \rangle}/\Lambda$ can be systematically captured within the geoSMEFT framework~\cite{Helset:2020yio, Hays:2020scx}.} Notably, all these operators contribute to $\kappa_g,\,\kappa_{gg}$ as well: this is the reason why the ranges in the last column of~\cref{operators_di_higgs_heft} extend up to infinity.

It is also worth noting that no equivalent of the input parameter shifts $\Delta G_F^{(6)}$, $\Delta G_F^{(8)}$ appears in the HEFT parametrisation. This is the case because, for the HEFT operators entering $gg\to hh$, any EFT correction to $v$ can be reabsorbed into the arbitrary coupling constants without loss of generality.  In fact, it is convenient to define those operators directly in terms of $\hat v = (\sqrt{2}\,G_F)^{-1/2}$, see~\cref{eq.LHEFT}.

\item  When truncating at $N_{\rm SMEFT}^{\mathcal{M}}=2$,  the SMEFT calculation only depends on 
4 linear combinations of $d=6$ Wilson coefficients, corresponding to the expressions of the $\kappa$ coupling modifiers in~\cref{sec_Lagrangian_after_EWSB} truncated at $\mathcal{O}(\Lambda^{-2})$, that we will denote $\kappa_\lambda^{(6)}, \, \kappa_t^{(6)},\, \kappa_{tt}^{(6)}$, and $\kappa_g^{(6)} = 2\kappa_{gg}^{(6)}$.\footnote{In this notation, $\kappa_i^{(d)}$ represents the pure dimension-$d$ correction. In particular, $\kappa_t^{(6)}$ does not include the SM term.} They are linear combinations of $C_{HG}$, $C_{tH}$, $C_{H}$, $\Delta_h^{(6)}$, and $\Delta G_F^{(6)}$, so we expect an exact flat direction to be present in a global fit to SMEFT parameters at this order.
When truncating at $N^{\mathcal{M}}_{\rm SMEFT}=4$, the SMEFT calculation depends on 9 additional combinations of $d=6$ and $d=8$ Wilson coefficients, bringing the total to 13.
Five of them correspond to interactions that only appear at dimension-8, namely $\hat C_{t^2H^2D^3}$, $\hat C_{t^2H^3D^2}$, $\hat C_{t^2GH^2D}$, $C_{G^2H^2D^2}^{(1)}$, and $C_{G^2H^2D^2}^{(2)}$. 
The remaining 4 combinations correspond to dimension-8 components of the five $\kappa$ coupling modifiers, which are not all independent, as the following relation holds:
\begin{equation}
\label{eq_kgg8_relation}
\begin{aligned}
    \left(2\kappa_{gg}^{(8)}-3\kappa_g^{(8)}\right)
     &=
    -\kappa_g^{(6)}\left(2\kappa_{tt}^{(6)} -3\kappa_t^{(6)}\right) 
    =\kappa_g^{(6)}\frac{\hat v^2}{\Lambda^2}\left(\Delta_h^{(6)}-\frac{3}{2}\Delta G_F^{(6)}\right)\,.
\end{aligned}
\end{equation}
This relation is peculiar in that, despite involving only dimension-6 operators, it only becomes relevant when computing at dimension-8.
The 4 independent quantities can then be associated with $\kappa_g^{(8)}$, $\kappa_{t}^{(8)}$, $\kappa_{tt}^{(8)}$, and $\kappa_\lambda^{(8)}$. In terms of Wilson coefficients, their expressions are linear in the dimension-8 parameters $C_{G^2H^4}^{(1)}$, $C_{t^2H^5}$, $C_{H^8}$, $C_{H^6}^{(+)}$, $\Delta G_F^{(8)}$ but quadratic in the dimension-6 ones. As a consequence, in this case, the fact of having only 4 physical combinations of several parameters does not necessarily translate into the presence of unconstrained directions in a global analysis such as those presented in~\cref{sec_pheno}.

It is worth noting that the fact that $\kappa_i^{(6)}$ and $\kappa_i^{(8)}$ can be treated as independent quantities is a consequence of the SMEFT power counting, as $(\kappa_i^{(6)})^2$ contributions to the cross section are retained while $(\kappa_i^{(8)})^2$  and mixed $\kappa_i^{(6)}\kappa_j^{(8)}$ terms are dropped. If no truncation were applied at amplitude and amplitude-squared levels, the result would depend on $(\kappa_i^{(6)} + \kappa_i^{(8)})^{2n}$ and the 13 independent combinations would reduce to~9 ($\kappa_{gg}$ is not independent, as both $\kappa_g^{(6)}$ and $\kappa_{gg}^{(8)}$ can be written in terms of the others). The difference between truncating or not is of $\mathcal{O}(\Lambda^{-6})$, so each $(\kappa_i^{(6)}, \kappa_i^{(8)})$ pair forms a set of quasi-degenerate combinations of parameters, that are only disentangled by SMEFT truncation artefacts. This fact does not necessarily translate into the presence of nearly-flat directions in global fits though, due to the $\kappa_i^{(8)}$ combinations being quadratic in the dimension-6 coefficients.
We will come back to this point in~\cref{sec_pheno}.

When truncating at $N_{\rm HEFT}^{s,\mathcal{M}}=4$, the HEFT calculation depends on 5 independent parameters: 3 $N_\chi=0$ ($\kappa_\lambda,\,\kappa_t,\,\kappa_{tt}$) and 2 $N_\chi=2$ ($\kappa_g,\,\kappa_{gg}$) parameters. 8 additional parameters (6 $N_\chi=2$ and 2 $N_\chi=4$) enter when computing up to $N_{\rm HEFT}^{s,\mathcal{M}}=6$, bringing the total to 13. All $\kappa$ coupling modifiers are independent by definition and no equivalent of the SMEFT truncation effects described above occurs here, as each effective interaction is assigned an unambiguous $N_\chi$ and no truncation applies to $N_\chi=0$ interactions.

We conclude that, when comparing the lowest orders, the SMEFT is slightly more restrictive than the HEFT: the effective interactions at play are the same, but $d=6$ SMEFT enforces $\kappa_g = 2\kappa_{gg}$.
When comparing the respective subleading orders, the predictions in both EFTs depend on 13 independent parameters. However, they cover different effective interactions: in HEFT, 3 of these parameters are associated with genuine physics effects from the top chromomagnetic operator, that is dropped in SMEFT due to the assumption of a weakly-coupled UV completion. In SMEFT, $\kappa_{gg}$ is not independent of the other coupling modifiers even at dimension-8 (although with a non-linear relation). Moreover, 
4 of the 13 parameters are ``quasi-redundant'': they enter the same phenomenological couplings already described by the other 9, and they are only disentangled due to an artefact of the truncation at $\mathcal{O}(\Lambda^{-4})$, plus the fact that the physical combinations are non-linear in the dimension-6 coefficients.

A further difference between the two results is that the diagrams retained in the two calculations are different in general, as a consequence of the different $N_{\rm HEFT}^{s,\mathcal{M}}$ vs $N_{\rm SMEFT}^{\mathcal{M}}$ power counting.

\end{enumerate}

As a final remark, we note that the tree-level process $q\bar q \to hh$ mediated by the equivalent of the HEFT parameters $b_{L,R}$ for light quarks, occurs at order $N_{\rm HEFT}^{s,\mathcal{M}}=4$, i.e. at the same HEFT order as $gg\to hh$ in the SM.
For comparison, the same process occurs in SMEFT at order $N_{\rm SMEFT}^{\mathcal{M}}=4$, i.e. it is suppressed by four powers of the expansion parameter compared to a SM process. 
In both cases, the $q\bar q\to hh$ amplitude carries a $(p/\Lambda)^4$ EFT suppression: in the HEFT case, this is considered of the same order as the $gg\to hh$ SM amplitudes, which scale e.g. with $(g_s/4\pi)^2(y_t/4\pi)^2$.

\section{Phenomenology} \label{sec_pheno}
Before we discuss the di-Higgs phenomenology, we will briefly discuss theoretical consistency bounds on a subset of the dimension-8 Wilson coefficients. For the subsequent phenomenological analysis, we then choose our input values according to~\cref{tab_inputs}.
\begin{table}[t]
\centering
\begin{tabular}{c|c|c}
\hline
Input & Value & Description \\ \hline
$m_t$ & $173.0 \, \mathrm{GeV}$ & mass of the top quark \\
$m_h$ & $125.0 \, \mathrm{GeV}$ & mass of the Higgs boson \\
$G_F$ & $1.16638 \times 10^{-5} \, \mathrm{GeV}^{-2}$~\cite{Carey:2021rof} & Fermi's constant \\
PDF & \texttt{PDF4LHC21\_40}~\cite{PDF4LHCWorkingGroup:2022cjn} & parton distribution functions \\
$\alpha_s(m_Z)$ & 0.118 & strong coupling at the $Z$-pole \\
$\sqrt{s}$ & $13.6 \, \mathrm{TeV}$ & COM energy \\
$\Lambda$ & $1 \, \mathrm{TeV}$ & SMEFT NP scale \\
\hline
\end{tabular}
\caption{Inputs for our numerical study of $pp \to hh$.}
\label{tab_inputs}
\end{table} 
Furthermore, the renormalisation and factorisation scales are set to $\mu \equiv \mu_F = \mu_R = m_{hh}/2$~\cite{deFlorian:2015moa}.

\subsection{Positivity bounds} \label{sec_positvity_bounds}
Consistency of the dimension-8 SMEFT Lagrangian with causality and unitarity of the $S$-matrix imposes non-trivial restrictions on a subset of the Wilson coefficients. These bounds can be obtained by means of the procedure formulated in refs.~\cite{Bellazzini:2015cra, Cheung:2016yqr, deRham:2018qqo, Zhang:2021eeo, Chala:2023xjy} by considering the elastic $2 \to 2$ scattering amplitudes and demanding that the second derivative of the elastic amplitude with respect to the Mandelstam variable $s$ is positive in the forward limit:
\begin{align}
    \frac{d^2}{ds^2} \mathcal{M}(u v \rightarrow uv) \geq 0 \, .
\end{align}
In particular, the derivatives of the relevant amplitudes in the limit $t \to 0$ read
\begin{equation}
\begin{aligned}
    \frac{d^2}{ds^2} \mathcal{M}(g_{A \lambda} H_i \rightarrow g_{A' \lambda'} H_j) &= - \frac{1}{\Lambda^4} \, C^{(1)}_{G^2 H^2 D^2} \, \delta^{AA'} \delta^{\lambda \lambda'} \delta^{ij} \, , 
    \\
    \frac{d^2}{ds^2} \mathcal{M}(u_{cp} H_i\rightarrow u_{c'p} H_j) &= -\frac{2}{\Lambda^4} \left([C_{u^2 H^2 D^3}^{(1)}]^{pp}+[C_{u^2 H^2 D^3}^{(2)}]^{pp} \right) \delta^{cc'}\delta^{ij} \, , 
    \\ 
    \frac{d^2}{ds^2} \mathcal{M}(d_{cp} H_i\rightarrow d_{c'p} H_j) &= -\frac{2}{\Lambda^4} \left([C_{d^2 H^2 D^3}^{(1)}]^{pp}+[C_{d^2 H^2 D^3}^{(2)}]^{pp}\right) \delta^{cc'}\delta^{ij} \, , 
    \\
     \frac{d^2}{ds^2} \mathcal{M}(q_{cip}  H_k \rightarrow q_{c' jp} H_l) &= \frac{\delta^{c c'}}{\Lambda^4} \bigg\{\delta^{ij} 
     \delta^{kl} \Big(-2 [C^{(1)}_{q^2 H^2 D^3}]^{pp}
     -2 [C^{(2)}_{q^2 H^2 D^3}]^{pp}
     \\
     &\hspace{4em}+2 [C^{(3)}_{q^2 H^2 D^3}]^{pp}+2 [C^{(4)}_{q^2 H^2 D^3}]^{pp} \Big) 
     \\
     &\hspace{4em}- 4\delta^{il} \delta^{jk} \left([C^{(3)}_{q^2 H^2 D^3}]^{pp} + [C^{(4)}_{q^2 H^2 D^3}]^{pp} \right)\bigg\}\, ,
\end{aligned}
\end{equation}
where $\{c,c^\prime\}$ and $\{A,A^\prime\}$ are $SU(3)_C$ indices for quarks and gluons, respectively, $\{i,j,k,l\}$ are $SU(2)_L$ indices, and $\{\lambda,\lambda^\prime\}$ are the polarisations of the gluons. These lead to the tree-level constraints
\begin{equation}
\label{eq:positivity_fermion_1}
\begin{aligned}
    -C^{(1)}_{G^2 H^2 D^2} \geq 0 \, , \quad -[C_{u^2 H^2 D^3}^{(1)}]^{pp}-[C_{u^2 H^2 D^3}^{(2)}]^{pp} \geq 0\, , \quad -[C_{d^2 H^2 D^3}^{(1)}]^{pp}-[C_{d^2 H^2 D^3}^{(2)}]^{pp} &\geq 0\, , \\
\end{aligned}
\end{equation}
and
\begin{equation}
\label{eq:positivity_fermion_2}
\begin{aligned}
    -[C^{(1)}_{q^2 H^2 D^3}]^{pp}-[C^{(2)}_{q^2 H^2 D^3}]^{pp}+[C^{(3)}_{q^2 H^2 D^3}]^{pp}+[C^{(4)}_{q^2 H^2 D^3}]^{pp} &\geq 0 \, , \\
    -[C^{(1)}_{q^2 H^2 D^3}]^{pp}-[C^{(2)}_{q^2 H^2 D^3}]^{pp}-[C^{(3)}_{q^2 H^2 D^3}]^{pp}-[C^{(4)}_{q^2 H^2 D^3}]^{pp} &\geq 0 \, .
\end{aligned}
\end{equation}
This approach can also be generalised by considering the states $u$ and $v$ as arbitrary superpositions of the individual particle states. As reported in ref.~\cite{Chala:2023xjy}, this leads to the additional constraints
\begin{align}
    C^{(2)}_{G^2 H^2 D^2}\geq 0 \, , \qquad -C^{(1)}_{G^2 H^2 D^2} -2C^{(2)}_{G^2 H^2 D^2}\geq 0 \, .
\end{align}
This fixes the sign of both Higgs-gluon Wilson coefficients and forbids $C^{(2)}_{G^2 H^2 D^2} \neq 0$ for $C^{(1)}_{G^2 H^2 D^2}=0$. In terms of the parameters relevant for di-Higgs production identified in~\cref{eq:dof}, \cref{eq:positivity_fermion_1,eq:positivity_fermion_2} imply $\hat{C}_{t^2 H^2 D^3} \leq 0$.
In the following phenomenological analysis, we will apply these tree-level positivity bounds to the SMEFT parameter space to showcase their impact on the results of one- and multi-dimensional fits.

\subsection{Invariant mass distributions}
For our study of the invariant mass distributions, we adopt the binning proposed in ref.~\cite{Cadamuro:2025car}, merging some bins at the threshold and in the high-energy tail to achieve better statistics in these kinematic regions. Specifically, we consider the binning given in~\cref{tab_binning_mhh} with $m_{hh}^{\rm max}$ being the cutoff. While in this section we show distributions up to $m_{hh}^{\rm max} = 1400 \, \mathrm{GeV}$, which may be beyond the region of EFT validity for $\Lambda = 1 \, \mathrm{TeV}$ for certain models, we discuss the effect of different choices of the cutoff and its impact on the constraints on the Wilson coefficients in~\cref{sec_fits}.
\begin{table}[h!]
\centering
\begin{tabular}{c|l}
Observable & \multicolumn{1}{c}{Bin edges} \\ \hline
$m_{hh} \ [\mathrm{GeV}]$ & $250, \, 300, \, 330, \, 350, \, 370, \, 390, \, 410, \, 430, \, 450, \, 490, \, 530, \, 570, \, 610,$ \\ 
& $650, \, 700, \, 750, \, 800, \, 850, \, 950, \, 1200, \, m_{hh}^{\rm max}$
\end{tabular}
\caption{Binning for our study of the invariant mass distributions.}
\label{tab_binning_mhh}
\end{table} 

\begin{figure}[t!] \centering
{\includegraphics[width=0.8\textwidth]{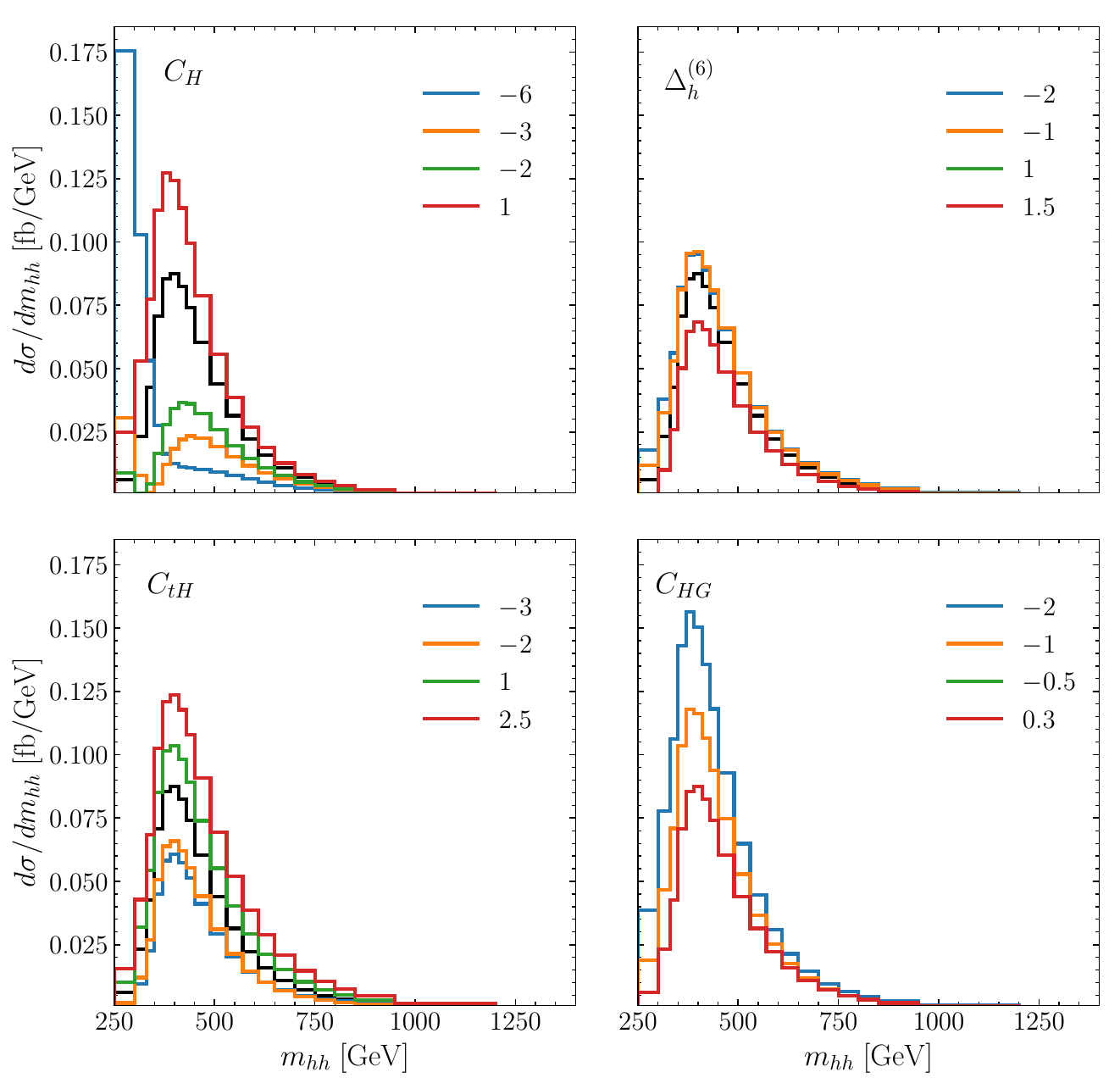}}
\caption{Impact of the dimension-6 coefficients on the di-Higgs invariant mass distribution. Coloured lines show the distribution obtained turning on one coefficient at a time, with the numerical value indicated and $\Lambda = 1$~TeV. The full quadratic contributions are included. The SM prediction is shown as a black line.
} 
\label{fig_dists_invmass_D6}
\end{figure}

\paragraph{Dimension-6 coefficients.} We begin our study with a brief discussion of the impact of dimension-6 coefficients on the invariant mass spectra. In figure~\ref{fig_dists_invmass_D6}, we show the modifications of the invariant mass distributions for four dimension-6 degrees of freedom, noting that we omit $\Delta G_F^{(6)}$ as it only leads to an overall constant rescaling of the SM. In particular, the chosen values are consistent with the bounds obtained
in a recent global analysis~\cite{terHoeve:2025gey}, both truncating at $\mathcal{O}(\Lambda^{-2})$ and retaining quadratic contributions.

Among the coefficients entering the one-loop amplitude, the coefficient $C_H$ is expected to generate the largest kinematic deviations from the SM prediction: since it is primarily probed through di-Higgs production, the current experimental constraints on this coefficient are comparatively weak. In addition, $C_H$ modifies the interference structure of the scattering amplitude, leading to potentially sizeable effects in the invariant mass distributions. For a more comprehensive discussion of the dimension-6 shape and truncation effects also including NLO QCD corrections, we refer to ref.~\cite{Bar:2026eij}. Finally, we emphasise that although ref.~\cite{Bar:2026eij} does not discuss effects from shifts in the input parameters, a non-zero value for $\Delta G_F^{(6)}$ does not alter the corresponding conclusions. This is the case as both SM form factor contributions to the partonic cross section are proportional to $G_F^2$~\cite{Plehn:1996wb, Grober:2015cwa, Grober:2017gut}.

\begin{figure}[t!] \centering
{\includegraphics[width=\textwidth]{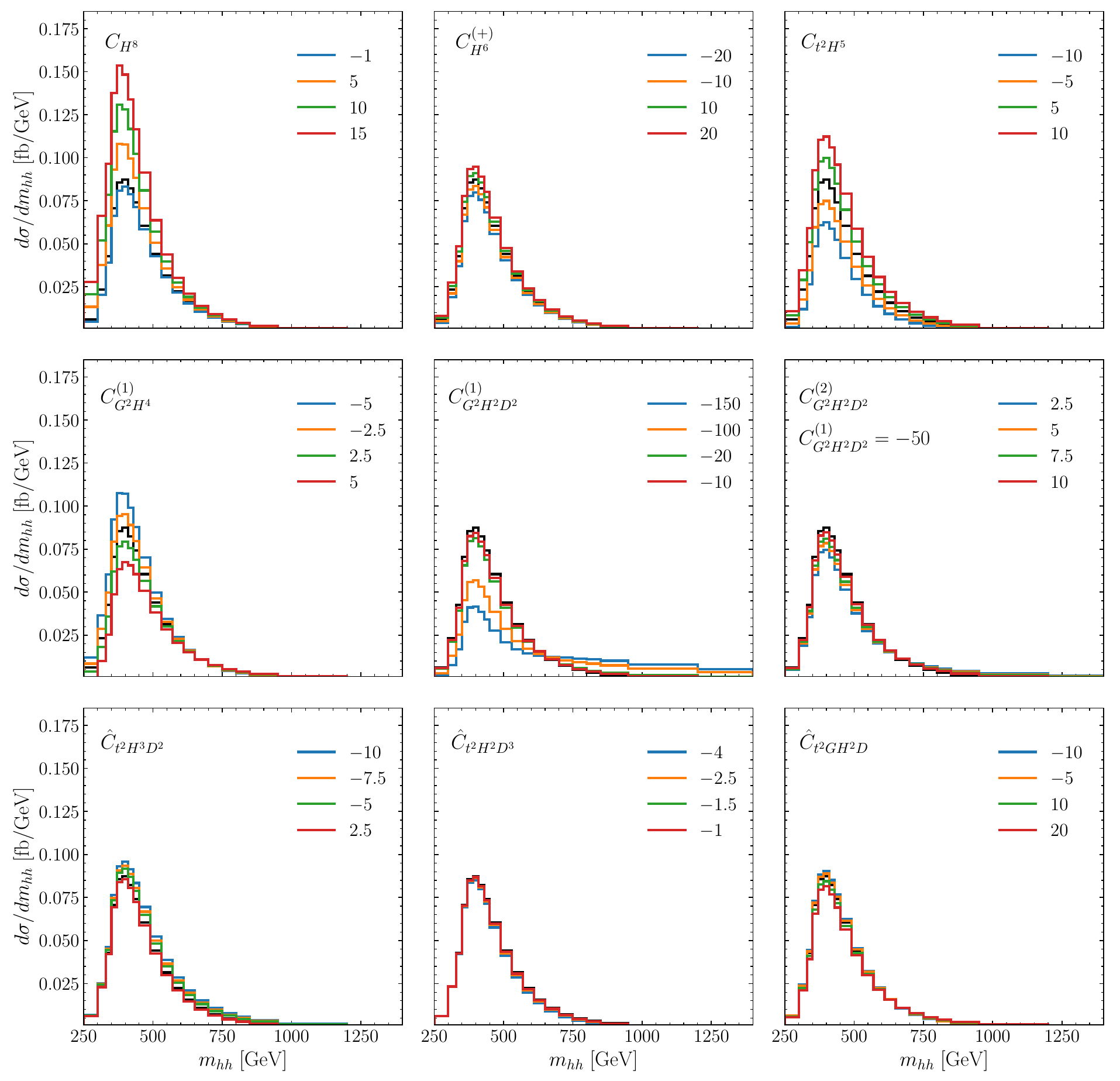}}
\caption{Same as figure~\ref{fig_dists_invmass_D6}, for dimension-8  coefficients.
The chosen values of the Wilson coefficients respect the tree-level positivity bounds. In particular, the middle-right panel assumes two non-zero coefficients at the same time, as the condition $C_{G^2H^2D^2}^{(2)}\neq 0,\, C_{G^2H^2D^2}^{(1)}=0$ is forbidden by positivity. 
The large values for $C_{G^2 H^2 D^2}^{(1)}$ are 
compatible with unitarity bounds, which give, up to $\mathcal{O}(1)$ factors, $|C_{G^2 H^2 D^2}^{(1)} \, s^2/\Lambda^4| \lesssim 32 \pi^2/\alpha_s \sim \mathcal{O}(10^4)$.}
\label{fig_dists_invmass_D8}
\end{figure}

\paragraph{Dimension-8 coefficients.} In the absence of experimental bounds or global fit results to guide our choice of the values for the dimension-8 Wilson coefficients, we adopt relatively large benchmark values to illustrate their impact on the invariant-mass distributions as shown in figure~\ref{fig_dists_invmass_D8} together with the positivity bounds from~\cref{sec_positvity_bounds}. 
\par
For the dimension-8 operators with additional derivatives, we expect an enhancement in the high-energy tail. Setting aside those coefficients that have a dimension-6 counterpart, this is the case for $C_{G^2 H^2 D^2}^{(1)}$, $C_{G^2 H^2 D^2}^{(2)}$, $\hat{C}_{t^2 H^3 D^2}$, $\hat{C}_{t^2 G H^2 D}$, and $\hat{C}_{t^2 H^2 D^3}$. Whether this behaviour is observable in figure~\ref{fig_dists_invmass_D8}, however, strongly depends on the concrete values of the Wilson coefficients, which we chose according to the tree-level positivity bounds and the requirement of positive bins in the invariant mass distributions. 
\par
\vskip 1em

Clearly, di-Higgs production in gluon fusion alone cannot disentangle all
dimension-6 and dimension-8 degrees of freedom. It is nevertheless instructive
to ask what a di-Higgs measurement can teach us, beyond the information already
provided by single-Higgs data. First of all, di-Higgs production is of course the lowest-order
process sensitive to $C_H$, as well as to the five dimension-8 directions
$C^{(1),(2)}_{G^2H^2D^2}$, $\hat C_{t^2H^3D^2}$,
$\hat C_{t^2H^2D^3}$, and $\hat C_{t^2GH^2D}$. The sensitivity to $C_H$ is arguably the primary motivation for SMEFT searches in di-Higgs. We will focus on the impact of dimension-8 corrections on $C_H$ measurements in~\cref{sec_CH}.
In addition, di-Higgs can distinguish pairs of dimension-6 and dimension-8 operators
that affect the same single-Higgs coupling
modifier, since they appear in different linear combinations when considering the associated coupling involving two Higgs bosons: this is the case of $C_{HG}$ {\it vs.} $C^{(1)}_{G^2H^4}$  and
$C_{tH}$ {\it vs.} $C_{t^2H^5}$. 
We
will make use of this fact in the statistical analysis of~\cref{sec_fits} by considering the constraining power provided by di-Higgs
data, given a presumed scenario where single-Higgs observables are measured with
a much better relative precision.

At the same time, there are directions in parameter space that a di-Higgs
measurement cannot resolve. The fermionic dimension-8 coefficients with additional
derivatives enter only in the linear combinations $\hat C_{t^2H^3D^2}$,
$\hat C_{q^2H^2D^3}$, $\hat C_{t^2H^2D^3}$, and $\hat C_{t^2GH^2D}$, and opening up
these combinations into the individual operators requires processes that are
sensitive to the chirality of the quarks. Some options will be discussed in~\cref{subsec:other_processes}. Similarly, the combinations $\Delta G_F^{(6)}$ and $\Delta G_F^{(8)}$
involve operators with leptons and neutrinos, so they can only be resolved through
EW processes. 

As discussed in~\cref{sec_heft_comparison}, there are also directions in parameter space that can be disentangled only weakly by di-Higgs production. In particular, the coefficients $\Delta_h^{(6)}$, $ \Delta G_F^{(6)}$, $C_{H^8}$, $C^{(+)}_{H^6}$, and $\Delta G_F^{(8)}$ only enter via the 5 $\kappa$ coupling modifiers, together with other dimension-6 and dimension-8 Wilson coefficients. As a consequence, they can only be constrained in di-Higgs production thanks to the truncation at $\mathcal{O}(\Lambda^{-4})$, which disentangles dimension-6 and dimension-8 components of the $\kappa$'s, and to the fact that the physical combinations of SMEFT parameters are quadratic in the dimension-6 coefficients. The former effect \emph{per se} would imply that bounds on these coefficients are controlled by $\mathcal{O}(\Lambda^{-6})$ contributions, and therefore weak. However, large departures from this expectation can be introduced by the latter effect, which depends on the parametric dependence of the $\kappa$'s on the Wilson coefficients.
\\
A proper separation of these
directions again requires measurements of additional electroweak processes, see~\cref{subsec:other_processes}. In particular, properly separating $C_{H^8}$ from $C_{H}$ requires access to the Higgs quartic self-interaction. Direct access could only be provided by triple-Higgs production, which is however extremely challenging to observe at the LHC: current experimental searches
have been able to set upper bounds of $\mathcal{O}(750) \times \sigma_{\rm SM}$
(ATLAS)~\cite{ATLAS:2024xcs} and $\mathcal{O}(580) \times \sigma_{\rm SM}$
(CMS)~\cite{CMS:2026xkc} on the total triple-Higgs production cross section.
Alternatively, indirect access could be obtained through the
loop-level impact of anomalous quartic Higgs self-interactions on precision observables~\cite{Haisch:2025pql}.  This approach
also poses challenges, mainly because of possible degeneracies with other
anomalous couplings.

Finally, the constraints on some Wilson coefficients can be weakened by the challenging features of their di-Higgs signal. For instance, both $\Delta G_F^{(6)}$ and $\Delta G_F^{(8)}$ only lead to an
overall rescaling of the SM expectation. 
The other dimension-8 operators  modify the size of the top-threshold
peak in combination with the high-energy tail, making their discrimination
highly non-trivial as long as we only rely on the invariant mass spectra.
In
order to resolve this issue, and in any case to maximise the information
extracted from a di-Higgs measurement, it is crucial to also study the effect on
a double-differential level, as we will demonstrate in the following.

\subsection{Double-differential distributions}
\begin{figure}[t!] \centering
{\includegraphics[width=0.8\textwidth]{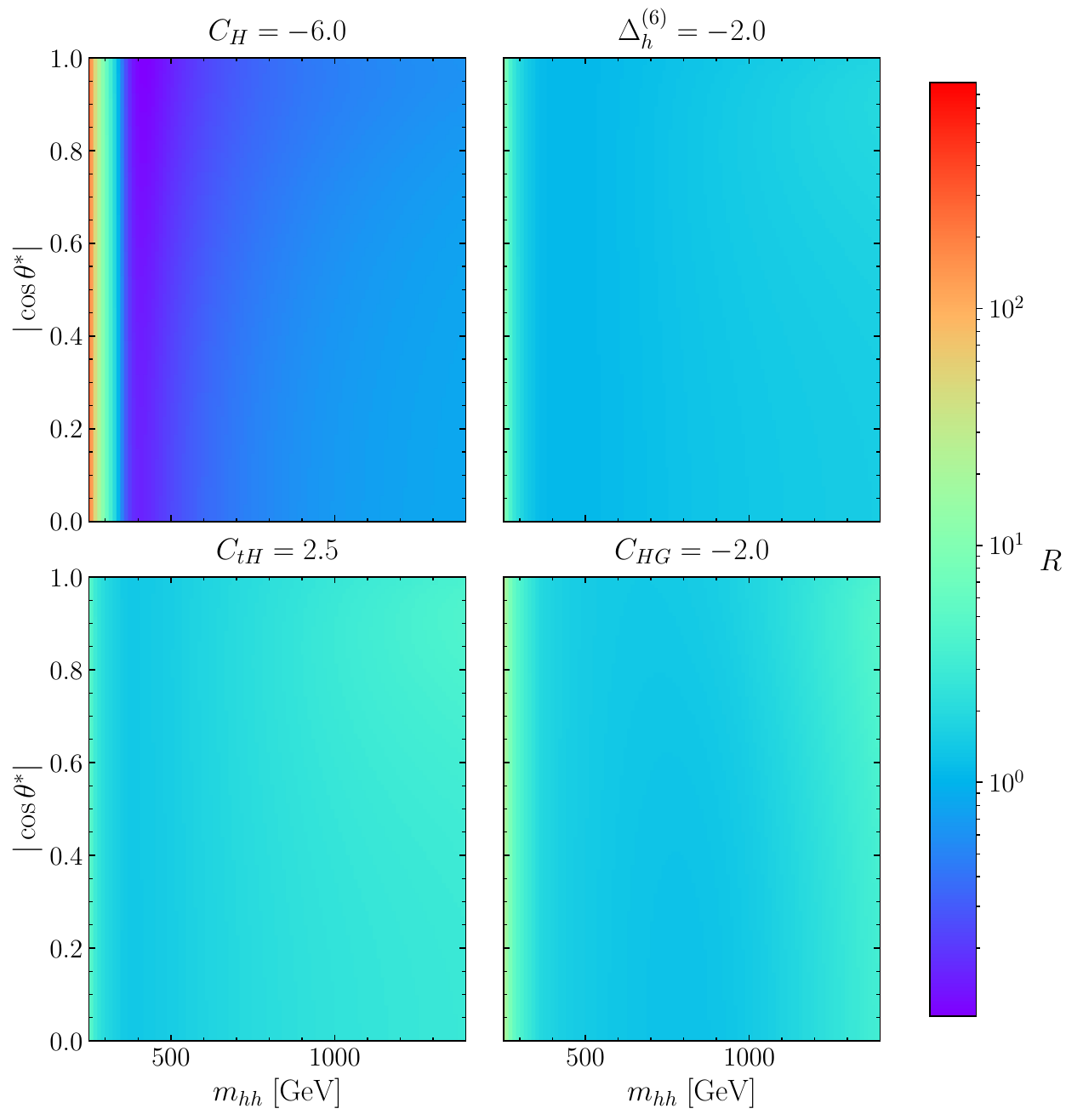}}
\caption{Representative double-differential distributions  $d^2\sigma/d|\cos\theta^*|dm_{hh}$ normalised to the SM for the dimension-6 SMEFT coefficients.}
\label{fig_dists_ddiff_D6}
\end{figure}
At the level of the partonic $gg \to hh$ scattering, the amplitude is fully determined in terms of two kinematic variables. These can either be the Mandelstam variables $\hat{s}$ and $\hat{t}$ or any other set of two independent observables. Since the invariant mass $m_{hh}$ is the typical focus of most di-Higgs studies, the second variable should comprise angular information: convenient choices are the Higgs transverse momentum $p_{T, h}$ \cite{Carvalho:2015ttv, Buchalla:2018yce, Heinrich:2019bkc, Bagnaschi:2023rbx, Cadamuro:2025car, Bar:2026eij} or the cosine of the scattering angle in the COM frame, $|\cos \theta^{\ast}|$ \cite{Carvalho:2015ttv, Cadamuro:2025car, Brivio:2025sib, Englert:2025xrc}.\footnote{This study relies on the assumption of no extra radiation in the final state. It can be generalised to higher-order calculations replacing $\theta^*$ with the Collins--Soper angle~\cite{Collins:1977iv}.} 
Since the latter remains essentially flat in the SM case, it can provide a cleaner test of the NP coefficients, so we select it for the studies in the next sections. In particular, we will show plots in terms of the ratio to the SM:
\begin{align}
    R = \frac{d^2 \sigma_{\rm SMEFT}}{d |\cos \theta^{\ast}| \, dm_{hh}} \bigg/ \frac{d^2 \sigma_{\rm SM}}{d |\cos \theta^{\ast}| \, dm_{hh}} \, .
\end{align}

\paragraph{Dimension-6 coefficients.} In figure~\ref{fig_dists_ddiff_D6}, we display the double-differential distributions for selected values of the dimension-6 coefficients and with a very fine binning. While the shape distortions in the invariant mass are clearly reflected, the distributions do not change in the $|\cos \theta^{\ast}|$ direction. This indicates that the dimension-6 coefficients do not lead to significant changes in the scattering angle, and therefore we do not expect the inclusion of this observable to have any significant impact in the corresponding fits~\cite{Carvalho:2015ttv, Alasfar:2023xpc}. \\

\begin{figure}[t!] \centering
{\includegraphics[width=\textwidth]{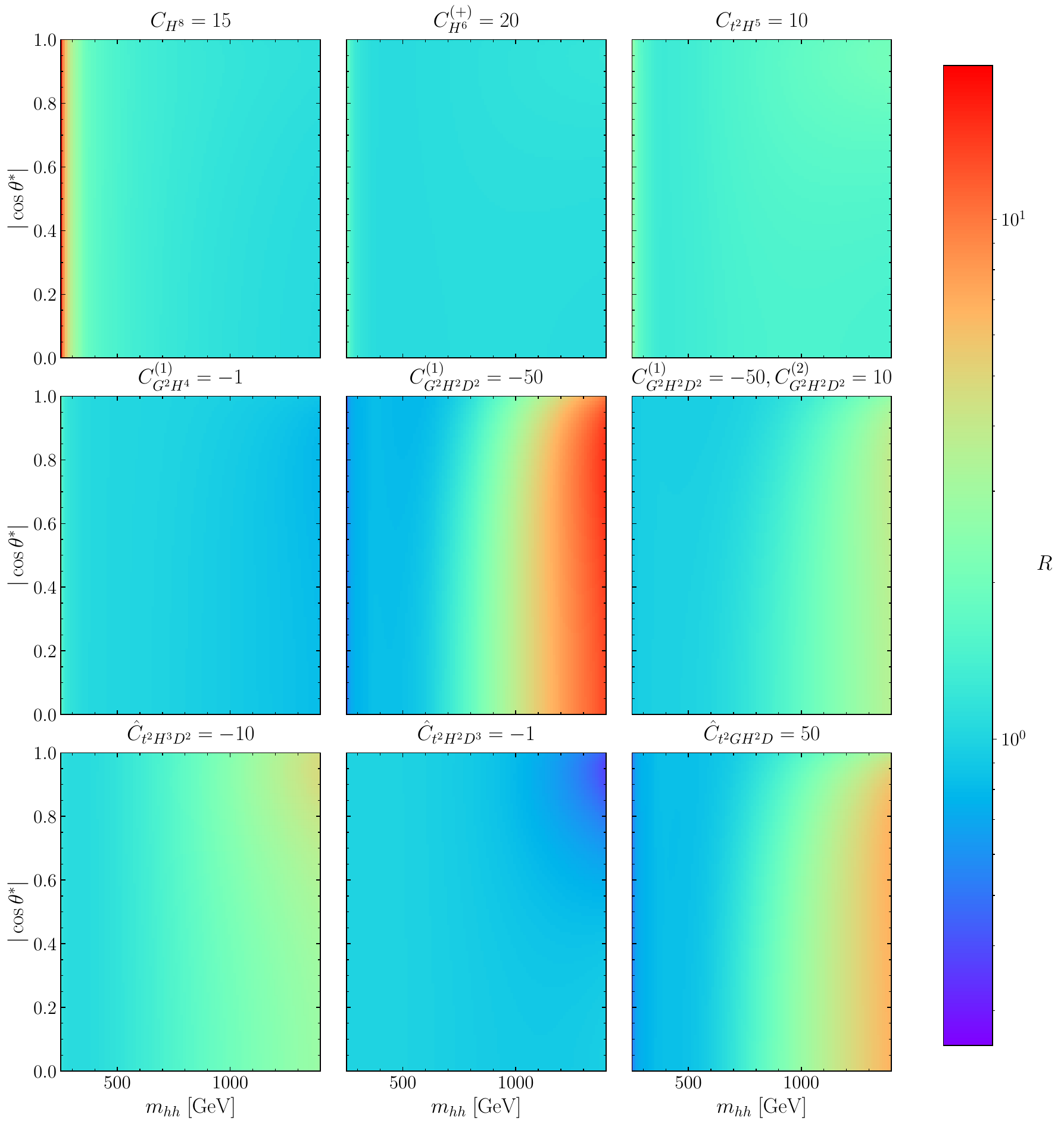}}
\caption{Same as figure~\ref{fig_dists_ddiff_D6} for the dimension-8 SMEFT coefficients.}
\label{fig_dists_ddiff_D8}
\end{figure}

\paragraph{Dimension-8 coefficients.}~Figure~\ref{fig_dists_ddiff_D8} shows similar plots, for the dimension-8 Wilson coefficients. Here we see that the coefficients $C_{H^8}$, $C_{H^6}^{(+)}$, $C_{t^2 H^5}$, and $C_{G^2 H^4}^{(1)}$, which are expected to behave as their dimension-6 counterparts, indeed show a behaviour that is similar to the ones observed in figure~\ref{fig_dists_ddiff_D6}. Instead, the remaining parameters can lead to large $|\cos \theta^{\ast}|$ modifications, having an energy-dependent asymmetry. We hence expect a significant improvement in the di-Higgs bounds on these coefficients when combining both observables in our numerical fits.

\subsection{Fits and constraints} \label{sec_fits}
In order to constrain the Wilson coefficients, we derive projected bounds from the normalised $m_{hh}$ distributions as well as the normalised double-differential distributions in $m_{hh}$ and $|\cos \theta^{\ast}|$.  Typically, one considers normalised distributions such that flat systematic uncertainties cancel out.\footnote{The coefficients $\Delta G_F^{(6)}$ and $\Delta G_F^{(8)}$, leading to an overall rescaling, cannot be probed by normalised distributions and are thus omitted here.} To perform the fits, we choose the invariant mass binning from~\cref{tab_binning_mhh} and for the scattering angle we adopt the bin edges from ref.~\cite{Cadamuro:2025car} that are also listed in~\cref{tab_binning_costheta}.
\begin{table}[h!]
\centering
\begin{tabular}{c|c}
Observable & Bin edges \\ \hline
$|\cos \theta^{\ast}|$ & $0, \, 0.25, \, 0.5, \, 0.75, \, 1$ 
\end{tabular}
\caption{Bin edges in the scattering angle.}
\label{tab_binning_costheta}
\end{table} \\
In our analysis, we consider the concrete case of the HL-LHC with an integrated luminosity of $\mathcal{L} = 3000 \, \mathrm{fb}^{-1}$ and we fix the EFT cutoff to $\Lambda=1$ TeV.
In order to model the decays of the Higgs boson, we use the narrow width approximation with the following measured values for the branching ratios~\cite{ParticleDataGroup:2026mpi}:
\begin{align}
    \mathrm{BR}(h \to b\bar{b}) = 53 \, \% \, , \qquad \mathrm{BR}(h \to \gamma \gamma) = 0.25 \, \% \, , \qquad \mathrm{BR}(h \to \tau^{+} \tau^{-}) = 6 \, \% \, .
\end{align}
In particular, we consider the $b\bar{b}b\bar{b}$, $b\bar{b} \gamma \gamma$ and $b\bar{b} \tau^{+} \tau^{-}$ final states, which are also the focus of the experimental analyses, see e.g. refs.~\cite{CMS:2026nuu, ATLAS:2023qzf, ATLAS:2024lsk, ATLAS:2024pov, ATLAS:2023gzn, CMS:2022cpr, CMS:2022gjd, CMS:2022hgz, CMS:2020tkr}. Furthermore, we take into account the identification efficiencies of bottom-quarks, photons, and $\tau$-leptons as
\begin{align}
    \epsilon_{b} = 70 \, \%~\text{\cite{ATLAS:2015thz, ATLAS:2019bwq, CMS:2017wtu}} \, , \qquad \epsilon_{\gamma} = 85 \, \%~\text{\cite{ATLAS:2016ecu, CMS:2015myp}} \, , \qquad \epsilon_{\tau} = 60 \, \%~\text{\cite{ATLAS:2019uhp, CMS:2018jrd}} \, .
\end{align}
Clearly, these approximations do not account for detector acceptances, kinematic selection requirements, or more precise event-level efficiencies. Moreover, we neglect SMEFT effects in Higgs decays (particularly $h\to gg$), which may not be a good approximation in general, except for the cases where we enforce the single-Higgs couplings to be SM-like. Consequently, the following fits should be interpreted as an idealised scenario, which, however, reflects the qualitative features. We also include a contribution from the signal strength for the total rate, which the latest projections suggest can be measured to an accuracy of about 28\%~\cite{ATLAS:2025wdq}, although we note that it does not have a significant impact on our bounds, which are largely driven by the differential shapes.  The constraints are then obtained by calculating the $\chi^2$ based on
\begin{align}
    \chi^2 = \frac{(1-\mu_\mathrm{tot})^2}{(0.28)^2}+\sum_{i, j}^{N_{\rm bins}-1} (\bar{N}_i - \bar{N}_i^{\rm SM}) \, C_{ij}^{-1} \, (\bar{N}_j - \bar{N}_j^{\rm SM})
    \, ,
\end{align}
where $\bar{N}_i^{\rm SM}$ and $\bar{N}_i$ are the normalised SM and SMEFT distributions, respectively, 
\begin{align}
    C_{ij} = \frac{\bar{N}_i^{\rm SM}}{\raisebox{1.5pt}{$\scriptstyle\sum$}_k N^\mathrm{SM}_k} \left(\delta_{ij} - \bar{N}_j^{\rm SM} \right),
\end{align}
is the statistical covariance matrix for normalised distributions and $\mu_\mathrm{tot}=\raisebox{1.5pt}{$\scriptstyle\sum$}_i N_i/\raisebox{1.5pt}{$\scriptstyle\sum$}_i N^\mathrm{SM}_i$ is the inclusive signal strength. Note that we always restrict ourselves to $N_\mathrm{bins}-1$ bins in the differential data, trading the last bin for the total rate measurement. The allowed regions in the parameter space are then determined by $\chi^2 < \chi^2_{\mathrm{thresh}}$ with the threshold value depending on the desired confidence level (C.L.) and number of degrees of freedom, i.e. the number of considered Wilson coefficients. For example, we typically present 95\%~C.L. bounds which we estimate using isocontours of $\Delta\chi^2=3.84$ and $5.99$ for one and two degrees of freedom, respectively. 

From the statistics point of view, the main limitation of our analysis is that we neglect possible backgrounds, and their associated systematic uncertainties. As mentioned above, we expect most systematic uncertainties on the di-Higgs signal to cancel out in normalised distributions. In this sense, adopting the latter makes our estimates more reliable compared to those we would have obtained with absolute differential distributions. Nevertheless, some systematics associated with background processes might not benefit from the same cancellation.
Once again, our analysis should be taken as an idealised approximation, mainly aimed at examining the relative impact of dimension-8 parameters within a global fit, rather than at extracting accurate sensitivity estimates.

\begin{figure}[t]
\centering
\includegraphics[width=\textwidth]{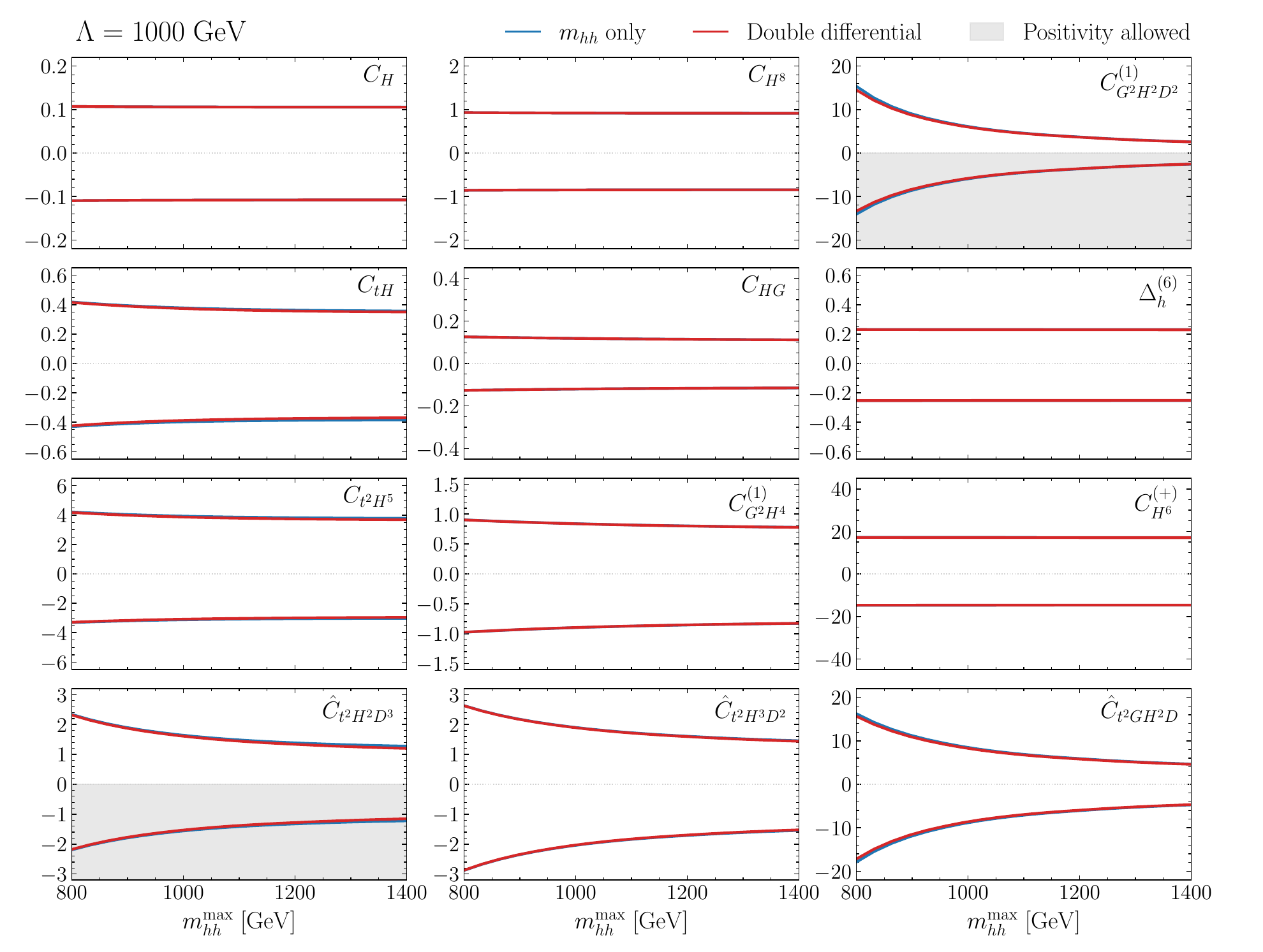}
\caption{
Sensitivity projections for individual dimension-6 and dimension-8 SMEFT coefficients as a function of the maximum invariant mass included in the analysis ($m_{hh}^\mathrm{max}$). Bounds are shown at 95\% C.L. assuming 3000 fb$^{-1}$ of HL-LHC data, using only the invariant mass distributions (blue) as well as double-differential distributions in $(m_{hh},\,|\cos\theta^\ast|)$ (red). The cutoff scale is set to $\Lambda=1\,\mathrm{TeV}$.}
\label{fig_bounds_individual}
\end{figure}

\paragraph{Individual bounds.} 
In figure~\ref{fig_bounds_individual}, we show the individual bounds on dimension-6 and dimension-8 operators as a function of an upper invariant mass cutoff $m_{hh}^{\mathrm{max}}$ with the inclusion of single ($m_{hh}$) or double ($m_{hh},|\cos\theta^\ast|$) differential data in blue and red, respectively. All other coefficients are set to zero in the respective panels. Regions allowed by positivity constraints are shaded in grey, and we omit $C_{G^2H^2D^2}^{(2)}$, since the positivity bounds prevent it from being non-zero by itself.

On the level of individual bounds, the results for the dimension-6 coefficients are largely independent of the chosen cutoff $m_{hh}^{\mathrm{max}}$. The only exception is $C_{tH}$, whose contributions to the form factor scale logarithmically in the high-energy limit~\cite{Contino:2012xk}. For the dimension-8 operators, we find funnel-like structures, indicating a moderate to strong cutoff dependence, highlighting the four combinations of Wilson coefficients with the strongest energy growth, $C_{G^2H^2D^2}^{(1)},\,\hat{C}_{t^2H^2D^3},\,\hat{C}_{t^2GH^2D}$, and $\hat{C}_{t^2H^3D^2}$. Finally, the improvements due to the addition of double-differential information also in the scattering angle are small, namely below $6 \, \%$. The importance of this additional kinematic information will grow as we increase the dimensionality of the explored parameter space.

\begin{figure}[h!]
\centering
\includegraphics[width=0.345\textwidth]{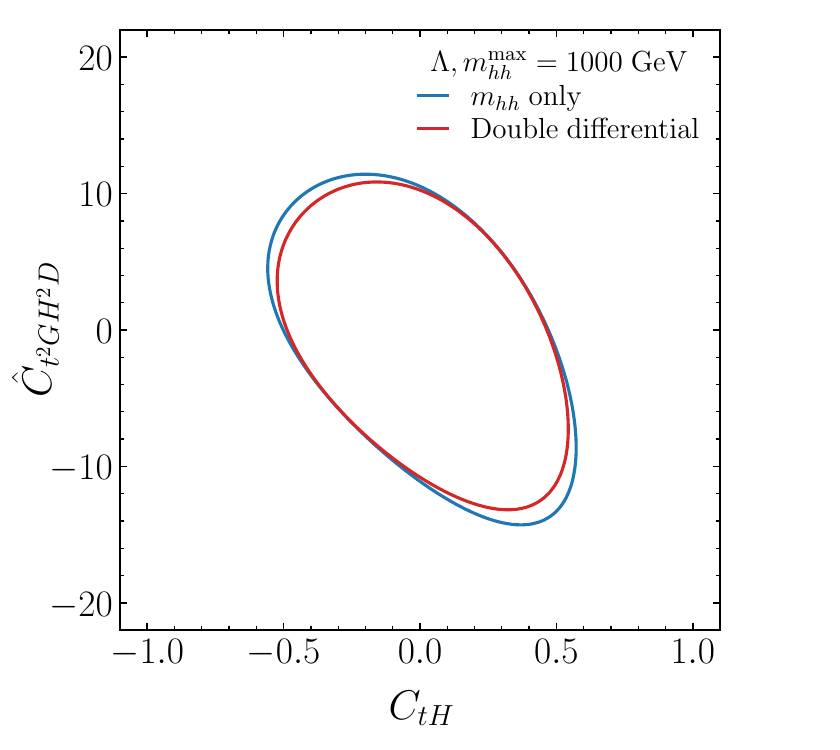}
\hspace{-0.55cm}
\includegraphics[width=0.345\textwidth]{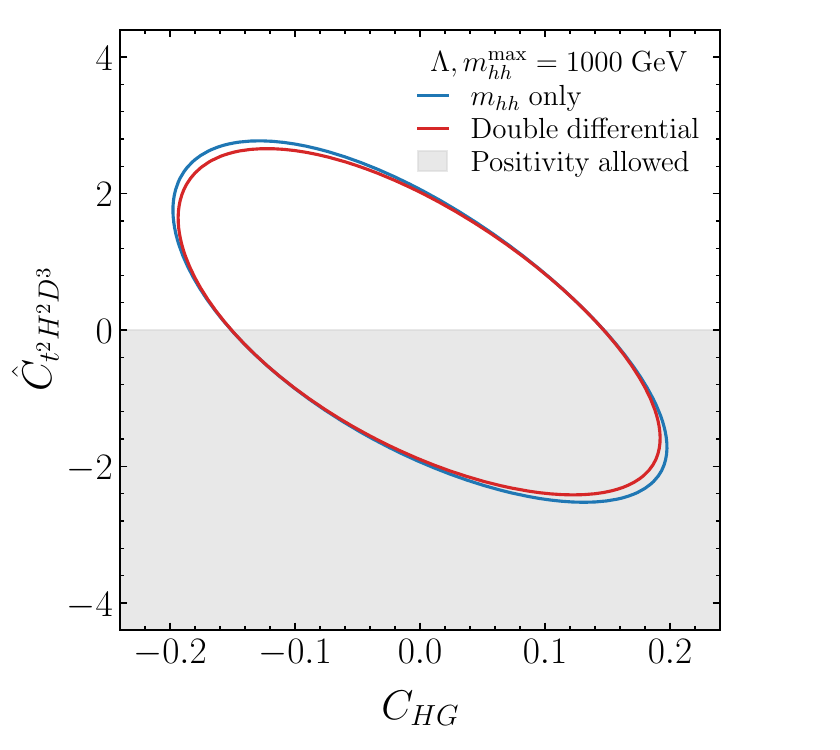}
\hspace{-0.55cm}
\includegraphics[width=0.345\textwidth]{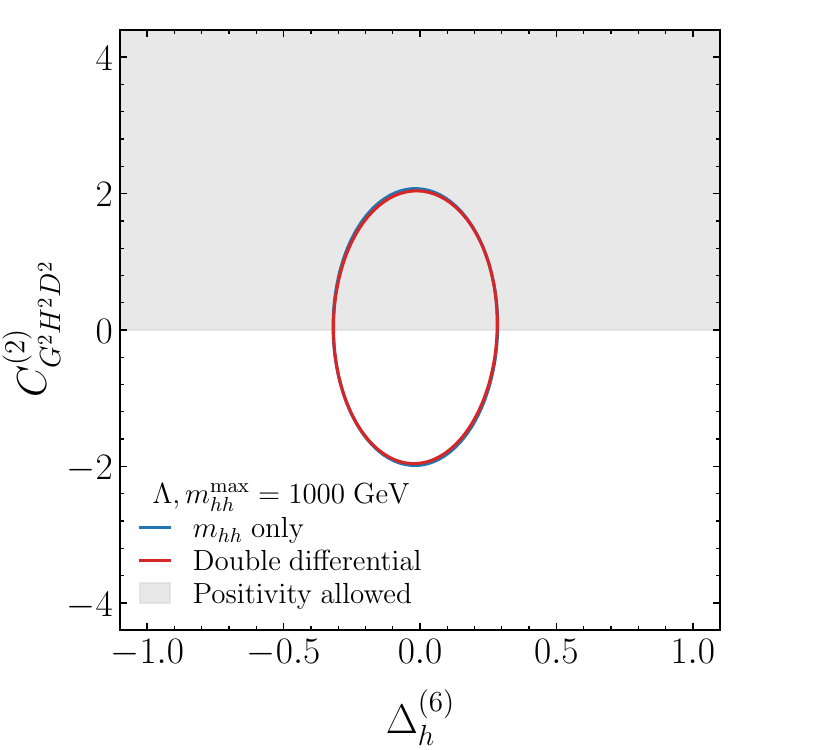}\\
\includegraphics[width=0.345\textwidth]{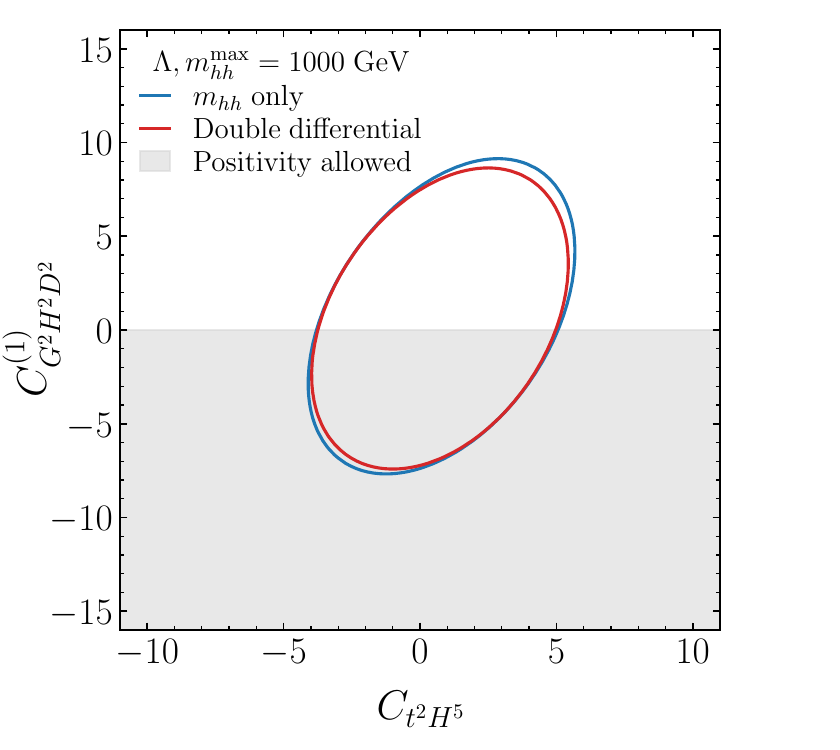}
\hspace{-0.55cm}
\includegraphics[width=0.345\textwidth]{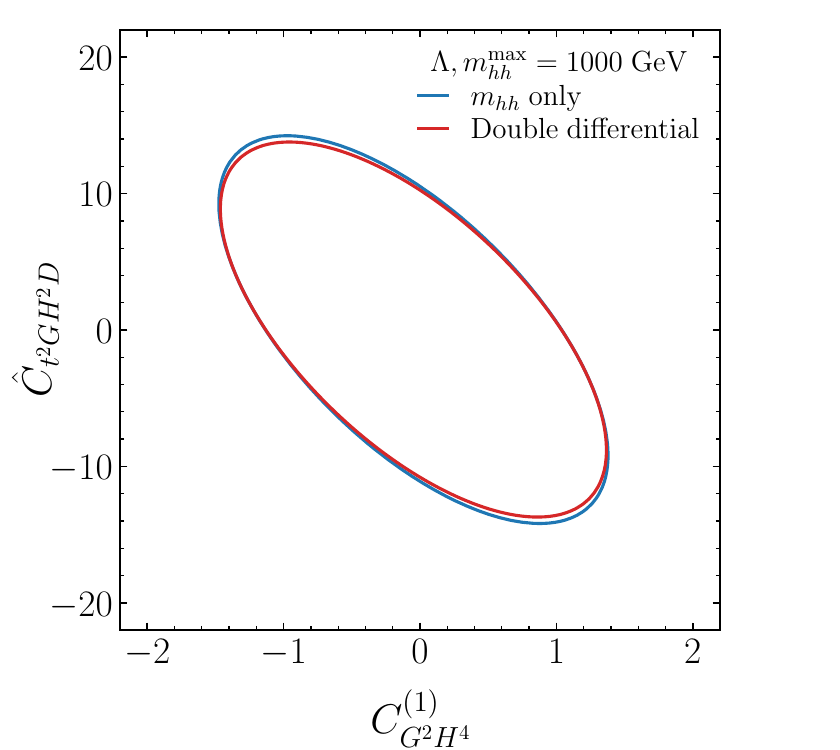}
\hspace{-0.55cm}
\includegraphics[width=0.345\textwidth]{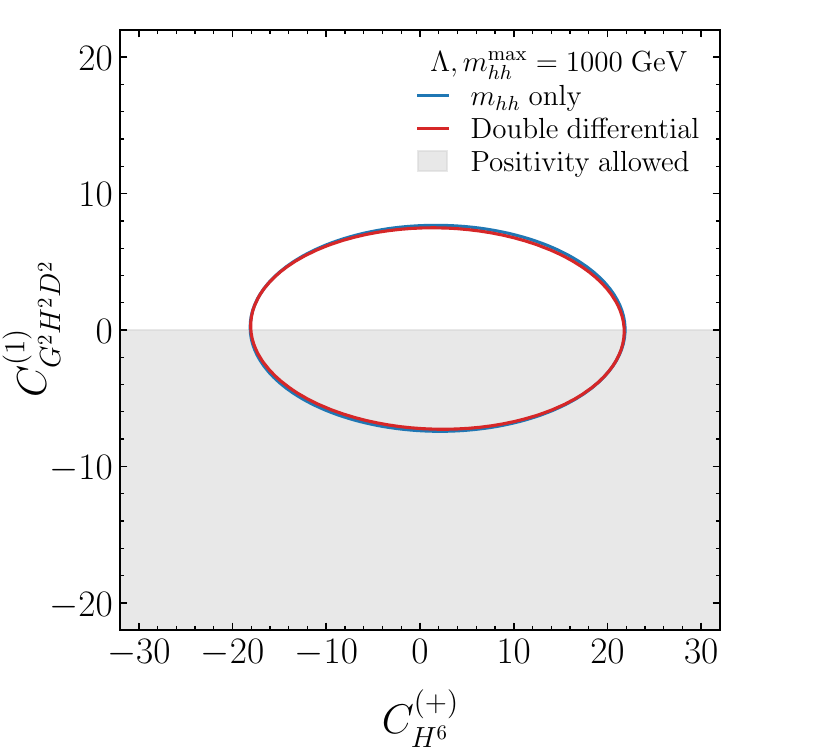}\\
\includegraphics[width=0.345\textwidth]{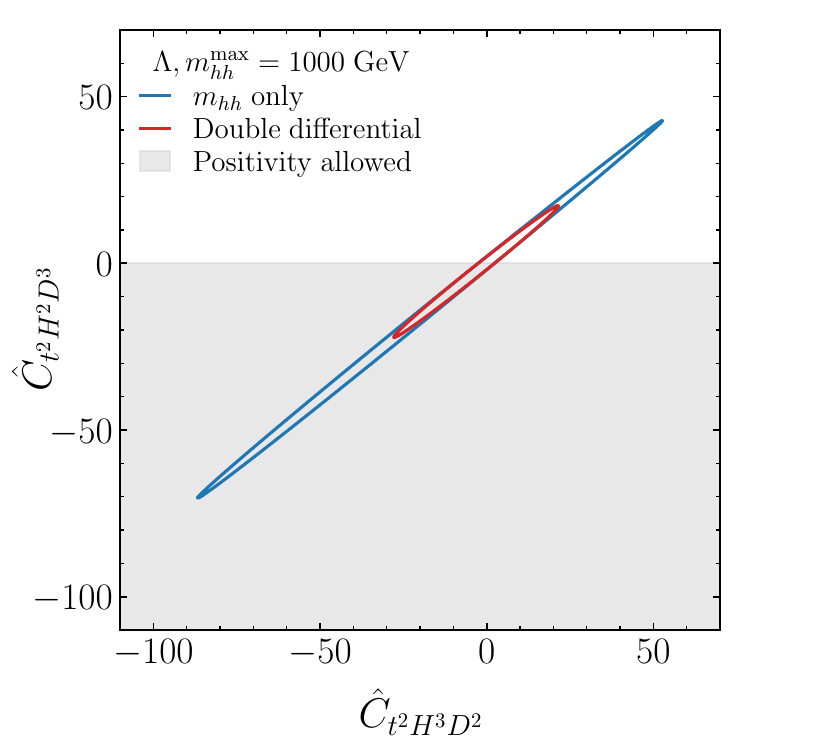}
\hspace{-0.55cm}
\includegraphics[width=0.345\textwidth]{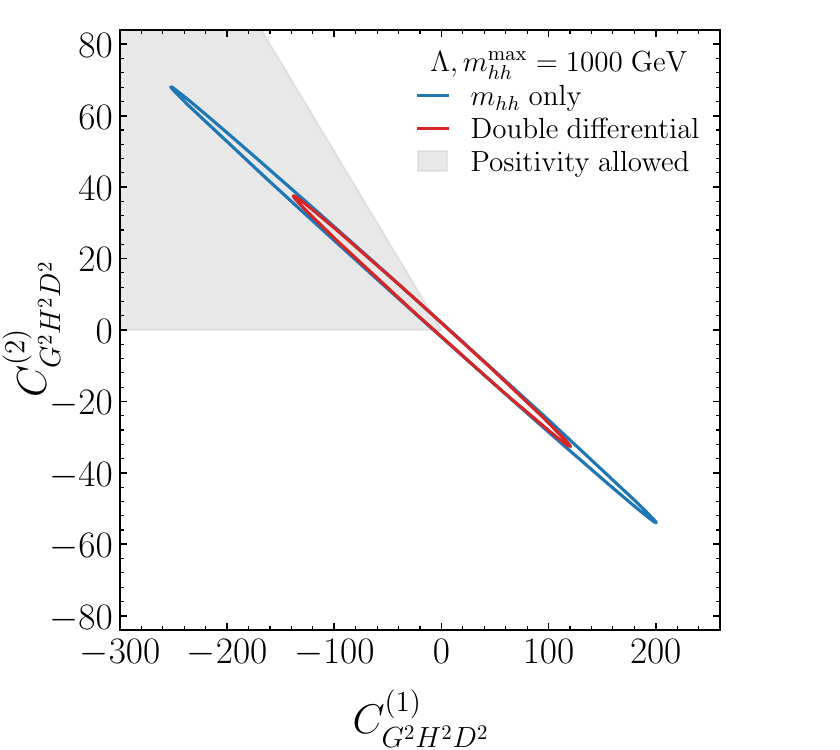}
\hspace{-0.55cm}
\includegraphics[width=0.345\textwidth]{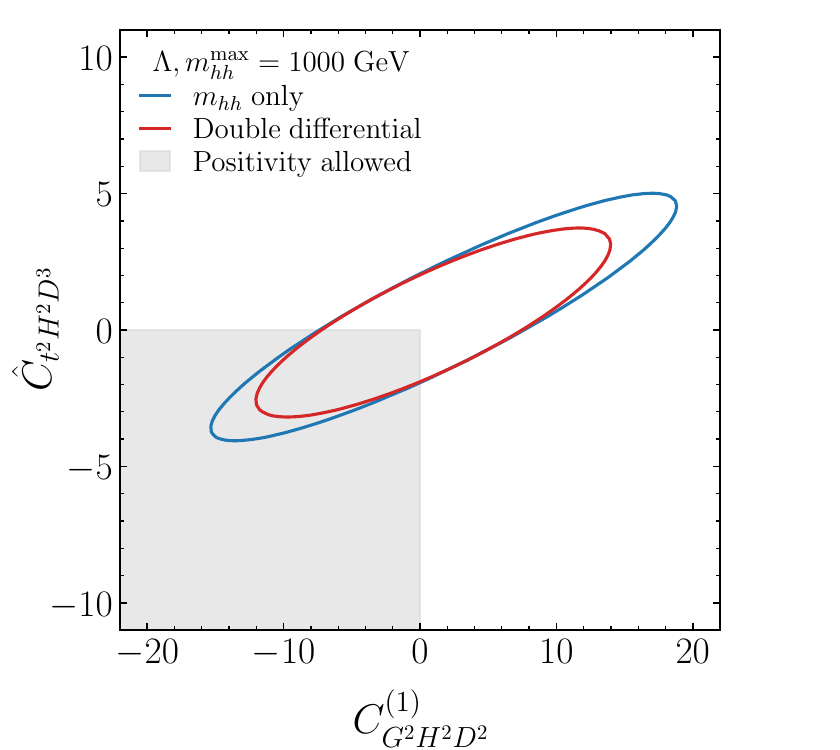}
\caption{ Selected individual, two-dimensional projected bounds on the SMEFT coefficients from differential di-Higgs data. Allowed regions at 95\% C.L. are shown assuming 3000 fb$^{-1}$ of HL-LHC data, taking into account only the $m_{hh}$ distribution (blue) or the  double-differential distribution in $(m_{hh}, |\cos\theta^\ast|)$ (red). Parameter regions allowed by positivity constraints are shaded in grey.}
\label{fig_bounds_2D}
\end{figure}

\paragraph{Two-dimensional constraints.}
Next, we consider two-dimensional bounds, which can highlight correlations between parameter directions, 
and again examine the impact of including double-differential information.
\Cref{fig_bounds_2D} presents a selection of projected, 2D constraints, where we have considered cases where either the correlations are the most significant and/or the impact of double-differential information is most pronounced. All other coefficients are set to zero in the respective figures. The upper (middle) row shows planes involving dimension-6 (dimension-8) operators that affect single-Higgs production and decay, and other dimension-8 operators, while the bottom row shows planes involving only pairs of dimension-8 operators that do not affect single Higgs processes. Regions allowed by positivity bounds are shaded in grey.

We see that operators affecting single Higgs processes can be correlated with those that do not, and in these cases, the impact of double-differential information is limited. In the bottom row, we see cases of strong correlations indicating quasi-flat directions in the dimension-8 parameter space. In these instances, the inclusion of double-differential information in the scattering angle significantly improves the constraints on the weakly-bounded direction. For example, the figure showing $C^{(1)}_{G^2 H^2 D^2}$ and $C^{(2)}_{G^2 H^2 D^2}$ projects out a quasi-flat direction, which originates from the form factor $\mathcal{M}_1$ (see~\cref{amplitude_form_factors}) depending on the fixed combination $\mathcal{M}_1 \propto (C^{(1)}_{G^2 H^2 D^2} + 4C^{(2)}_{G^2 H^2 D^2})$. The form factor $\mathcal{M}_2$, on the other hand, carries a dependence $\mathcal{M}_2 \propto C^{(1)}_{G^2 H^2 D^2}\, p_T^2$ and therefore probes a different direction in the parameter space, once a sensitivity to  the scattering angle is introduced.

 Applying the tree-level positivity constraints reduces the allowed parameter region significantly. We note that while, in general, the positivity constraints are not stable under RGE evolution~\cite{Remmen:2019cyz, Chala:2021wpj}, for the $X^2 H^2 D^2$ type operators they remain unchanged even at one-loop level~\cite{DasBakshi:2022mwk}.

 Overall, the results thus far show that di-Higgs data can constrain a variety of dimension-6 and dimension-8 operators in the SMEFT, but that significant correlations remain between the various Wilson coefficients within our simplified, projected HL-LHC sensitivity estimates. This suggests that the global sensitivity to any one degree of freedom will be significantly reduced with respect to its individual bound. It is also clear that double-differential measurements and positivity constraints can help improve the global picture. In the next section we focus on the global sensitivity to the Higgs self-coupling via $C_H$, the most important dimension-6 operator when it comes to di-Higgs production.
 
\subsection{Impact on \texorpdfstring{$C_H$}{cH} sensitivity} \label{sec_CH}
Out of all the dimension-6 coefficients that enter our study, $C_H$ is the only coefficient whose only direct probe is multi-Higgs production. State-of-the-art global analyses for the SMEFT focus on dimension-6, considering  $\mathcal{O}(100)$ Wilson coefficients simultaneously~\cite{terHoeve:2025gey, deBlas:2025hbr, deBlas:2025xhe, Mantani:2026fao}. A recent LHC combination of SM di-Higgs searches quotes an individual bound of $-0.71<\kappa_\lambda<6.1$~\cite{CMS:2026nuu}, which translates to $C_H \mathrel{\in}[-11,3.7]\, \,\text{TeV}^{-2}$, while a global combination with data from the single-Higgs, top and EW sectors (with fewer di-Higgs measurements as inputs) obtains $C_H \mathrel{\in}[-20,10]\, \,\text{TeV}^{-2}$~\cite{ATLAS:2026fyh}.  Several works have quantified the global sensitivity to $C_H$, through measurements of the di-Higgs signal strength, as well as possible one-loop contributions to single-Higgs processes both at the LHC and future lepton colliders~\cite{DiVita:2017vrr, Maura:2025rcv, terHoeve:2025omu,Bahl:2026uiw, Allwicher:2025mvd}. Reference~\cite{terHoeve:2025omu}, for example, quotes a projected HL-LHC bound at 95\% C.L. of approximately $C_{H}\mathrel{\in}[-1.2,1.2]$~TeV$^{-2}$ from a linear fit to the SMEFT. Interestingly, this sensitivity is found to be robust under possible variations of (i.e.~profiling/marginalising over) dimension-6 operators that also affect di-Higgs production, suggesting that single-Higgs measurements are expected to constrain those operators 
strongly enough that they cannot significantly dilute the sensitivity to $C_H$.\footnote{Note that the picture changes significantly for FCC-ee, where the sensitivity becomes dominated by precise single-Higgs measurements in which $C_H$ enters at one loop, as opposed to di-Higgs measurements. This scenario 
leads to larger correlations with dimension-6 operators~\cite{DiVita:2017vrr, Maura:2025rcv, terHoeve:2025omu,Bahl:2026uiw, Allwicher:2025mvd}.}

\begin{figure}[h!]
\centering
\includegraphics[width=0.345\textwidth]{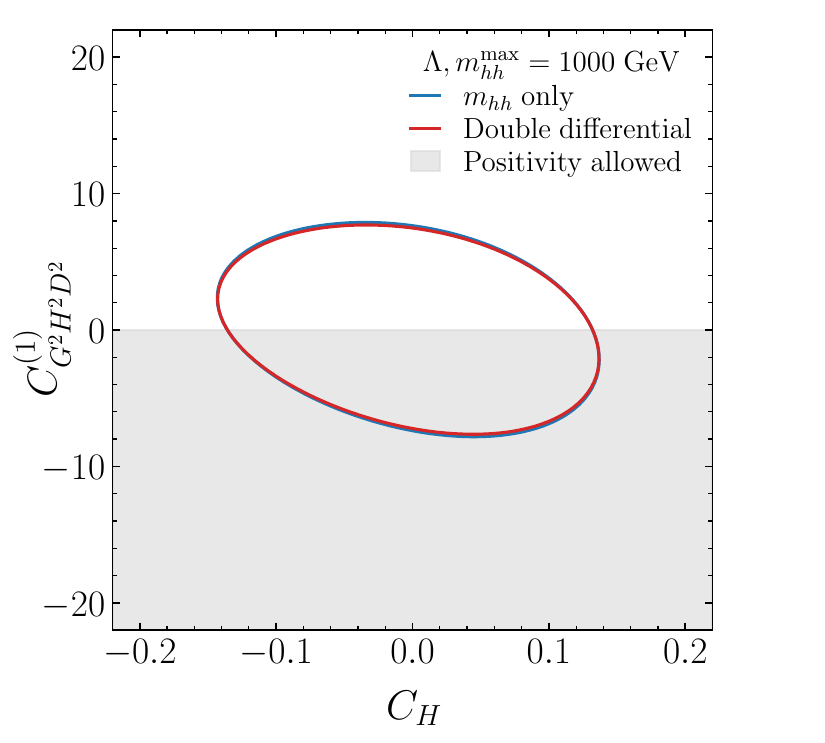}
\hspace{-0.55cm}
\includegraphics[width=0.345\textwidth]{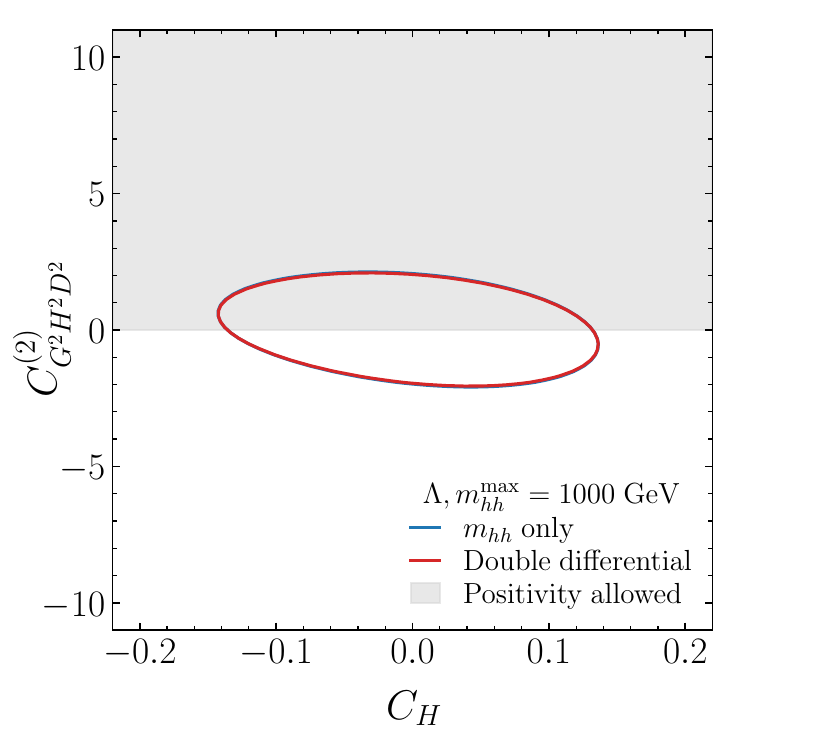}
\hspace{-0.55cm}
\includegraphics[width=0.345\textwidth]{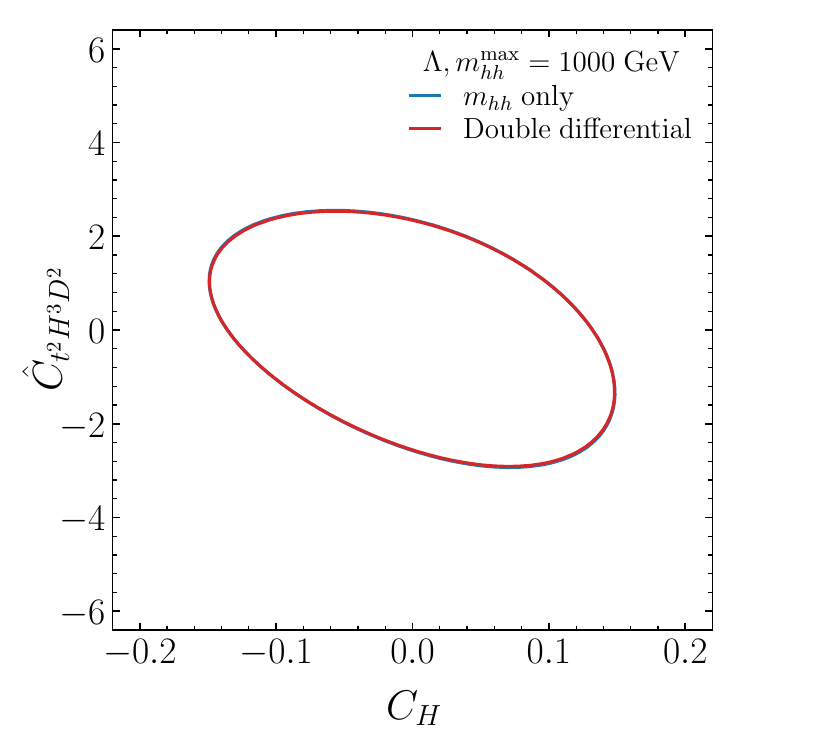}\\
\includegraphics[width=0.345\textwidth]{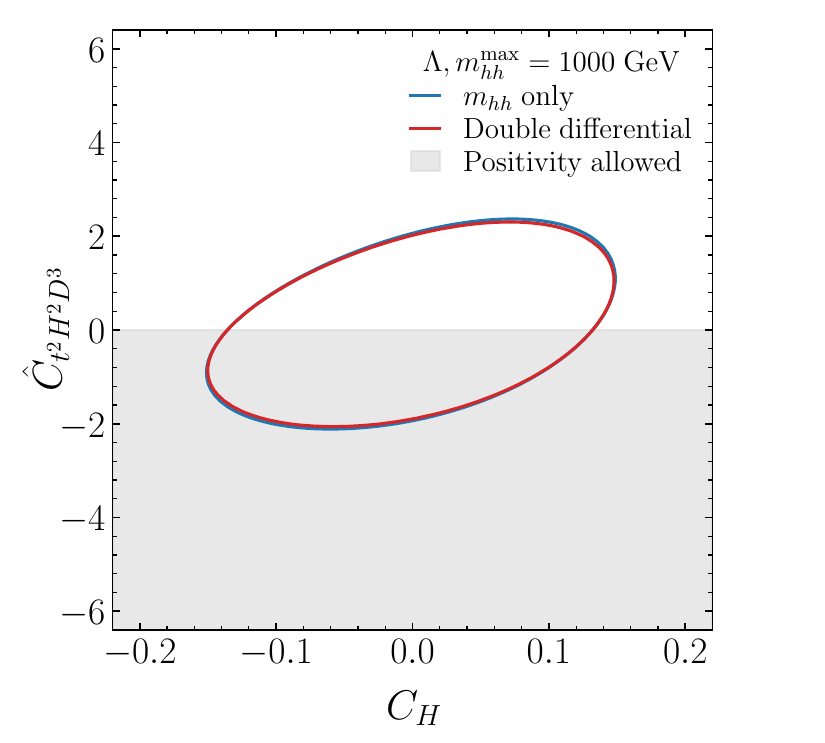}
\hspace{-0.55cm}
\includegraphics[width=0.345\textwidth]{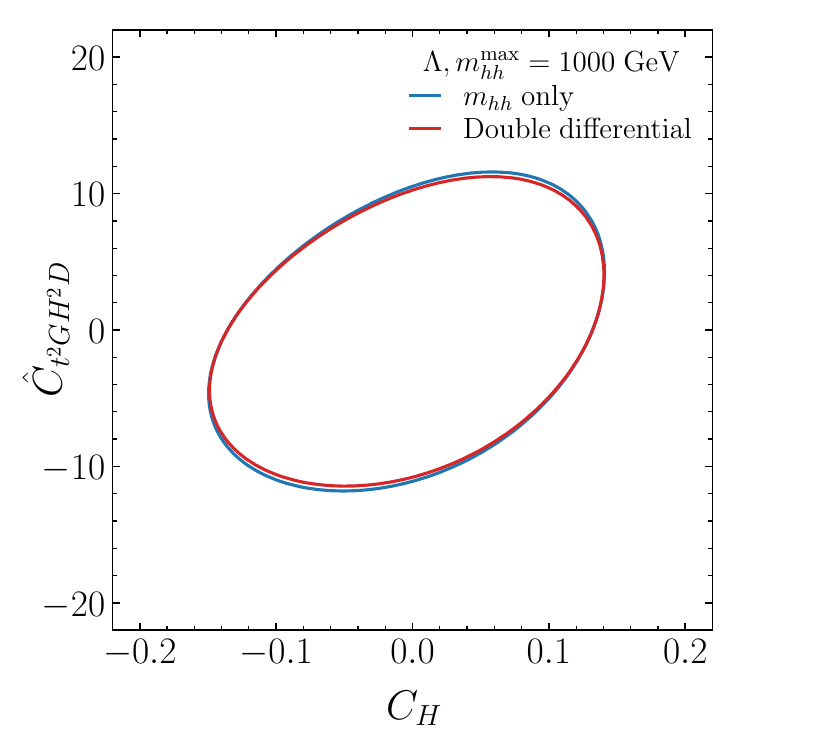}
\hspace{-0.55cm}
\includegraphics[width=0.345\textwidth]{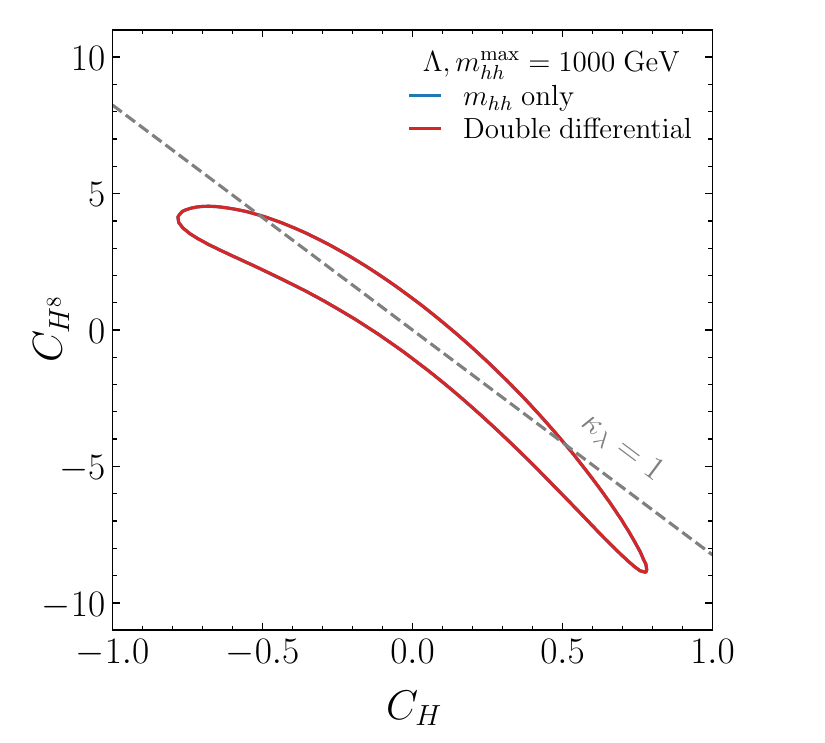}
\caption{Like figure~\ref{fig_bounds_2D}, showing two-dimensional planes of $C_H$ and dimension-8 coefficients that do not affect single-Higgs processes. 
}
\label{fig_bounds_2D_CH}
\end{figure}

Here, we explore the extent to which the sensitivity to $C_H$ in differential di-Higgs measurements is robust under the possible presence of dimension-8 operators. We first note that 
our idealised fit to differential data in $m_{hh}$ gives an individual sensitivity of $C_H \in [-0.1, 0.1]\,\mathrm{TeV}^{-2}$, see figure~\ref{fig_bounds_individual}. This points to a large potential for improvement over the signal-strength constraints, provided a more realistic analysis determines that such measurements are feasible, and properly accounts for backgrounds.
 To assess the global sensitivity, we first consider whether the projected measurements discussed in~\cref{sec_fits} imply correlations between $C_H$ and certain dimension-8 operators. \Cref{fig_bounds_2D_CH} plots individual, two-dimensional constraints in the space of $C_H$ and a selection of dimension-8 coefficients (the remaining three will be discussed separately below).
As in the previous section, blue and red curves indicate projected constraints obtained using single and double-differential information, respectively, although in these subspaces the double-differential data offers no gains over the 1D $m_{hh}$ distributions. 

The individual correlations shown are relatively mild, such that the bounds on $C_H$ are not expected to change significantly when profiling over any one of these individual directions. The only exception to this pattern is for $C_{H^8}$, which forms a quasi-flat direction with $C_H$. This degeneracy is only broken by the truncation of the total cross section to $\mathcal{O}(\Lambda^{-4})$, which artificially disentangles the dimension-6 and dimension-8 contributions to $\kappa_\lambda$. As this is an $\mathcal{O}(\Lambda^{-6})$ effect, the breaking is mild and $C_{H^8}$ remains poorly constrained.
Without triple-Higgs measurements, it is impossible to truly disentangle the effects of $C_{H^8}$ and $C_H$ in $\kappa_\lambda$. We will therefore omit $C_{H^8}$ from the rest of our analysis, and it should be understood going forward that any derived sensitivity to $C_H$ applies to the linear combination $(C_H+2C_{H^8}\,\hat v^2/\Lambda^2)$, that enters in the Higgs self-coupling modifier of~\cref{eq:kappa_lambda}.

As discussed earlier, several of the SMEFT operators that affect the di-Higgs process can also affect single-Higgs production and decay. In particular the remaining dimension-8 operators $C_{G^2H^4}^{(1)}$, $C_{t^2H^5}$ 
lead to modifications of $\kappa_g$, $\kappa_t$ respectively.
Their contributions to single-Higgs production and decay are therefore indistinguishable from the corresponding dimension-6 operators $C_{HG}$, $C_{tH}$. 
On the other hand, in the interactions that only affect double Higgs production (via $\kappa_{gg}$ and $\kappa_{tt}$), they enter in different linear combinations with their corresponding dimension-6 coefficient. Therefore this process can, in principle, de-correlate them from their dimension-6 counterparts. The coefficient $C_{H^6}^{(+)}$ also affects single-Higgs processes via $\kappa_t$ and $\Delta_h$, and it enters di-Higgs production via $\kappa_{tt}$ and $\kappa_\lambda$ as well. Therefore, in principle, it could also be disentangled by a combination of single- and di-Higgs measurements. Note that, unlike $C_{G^2H^4}^{(1)},\,C_{t^2H^5}$, $C_{H^6}^{(+)}$ enters several coupling modifiers, always together with other dimension-8 coefficients. Therefore, the bound on this parameter can change significantly depending on the assumptions on other parameters and, in general, it is more likely to exhibit near-flat-direction features.

Given the strong correlations between single and di-Higgs modifications in the SMEFT, a more realistic situation for the HL-LHC is to consider our projected di-Higgs measurements in combination with a suite of much more precise single-Higgs data. As a first approximation, we will quantify the impact of dimension-8 operators on di-Higgs while fixing the single-Higgs coupling modifiers to their SM values. The three places where operators affecting di-Higgs production can also affect single-Higgs are: through the modification of the Higgs kinetic term and associated linear field-redefinition (proportional to $\Delta_h$ in \cref{eq_DeltaH}), and through the gluon and top quark coupling modifiers, $\kappa_g$ and $\kappa_t$, whose expressions up to dimension-8 are given in~\cref{eq:kappa_g,eq:kappa_t}. We also assume EW precision tests to be infinitely precise compared to di-Higgs, allowing us to fix $C_{HD}$, $\Delta G_F^{(6)}$ and $\Delta G_F^{(8)}$ to zero, such that $v_T=\hat v$.\footnote{$C_{H^6}^{(2)}$ also breaks custodial symmetry and would be constrained alongside $C_{HD}$ by EW precision measurements, but since it only ever enters in di-Higgs through the linear combination $C_{H^6}^{(+)}$, there is no impact in setting it to zero.} 

In this limit, requiring that each of these agrees with the SM value up to dimension-8 ($\Delta_h=0$, $\kappa_g=0$ and $\kappa_t=1$) imposes the following relations between the dimension-6 and -8 coefficients\footnote{The first of the relations sets the coefficient of the Higgs kinetic term modification to zero, which removes the need for a linear term in the field redefinition of~\cref{eq_Higgs_field_redef} and hence avoids shifts in all of the single Higgs coupling modifiers. We emphasise that these relations are exact, while \cref{eq_Higgs_field_redef,eq:kappa_g,eq:kappa_t} are truncated at $\mathcal{O}(\Lambda^{-4})$. Plugging in the relations into the equations recovers SM-like coupling modifiers up to $\mathcal{O}(\Lambda^{-6})$.} 
\begin{align}
C_{H\Box} =\frac{\hat v^2}{\Lambda^2}\frac{C_{H^6}^{(+)}}{8}
\,,\quad
C_{HG} = -\frac{\hat v^2}{\Lambda^2}C_{G^2H^4}^{(1)}\,,\quad
C_{tH} = -\frac{\hat v^2}{\Lambda^2}C_{t^2H^5}\,.    
\label{eq:kappa_relations}
\end{align}
When these relations are satisfied, all of the effects of the dimension-8 operators are confined to modifying $\kappa_\lambda$, $\kappa_{gg}$, and $\kappa_{tt}$, which can only be probed at leading order in di-Higgs production processes. Imposing these relations in our di-Higgs fit can be viewed as a simplistic way of approximating the case where we would combine di-Higgs measurements with single-Higgs and electroweak precision observable (EWPO) data in a global analysis at the HL-LHC. Our omission of SMEFT effects in Higgs decays is also more justified in this particular scenario.

\begin{figure}[h!]
\centering
\includegraphics[width=0.345\textwidth]{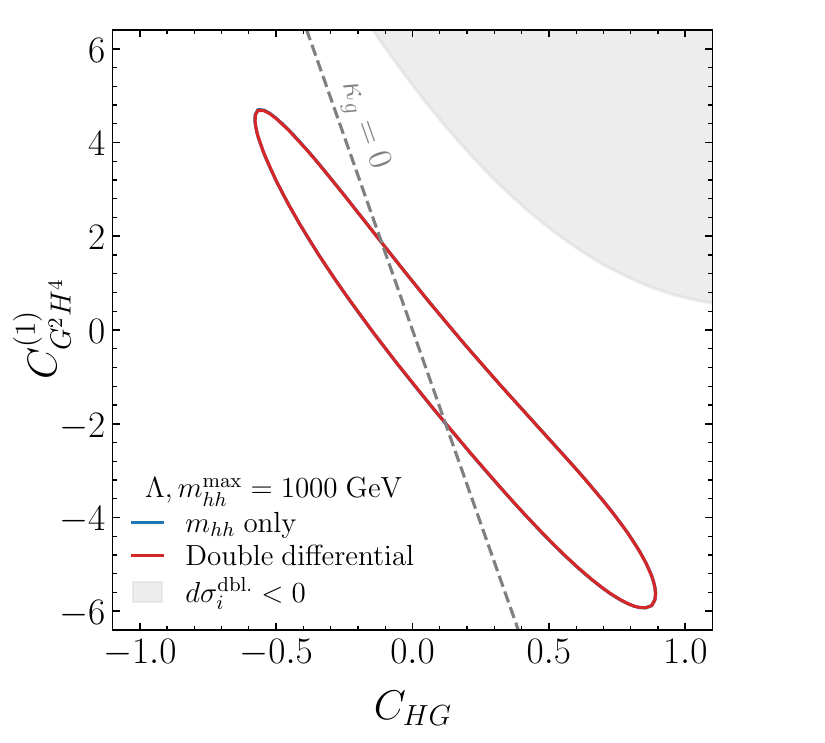}
\hspace{-0.55cm}
\includegraphics[width=0.345\textwidth]{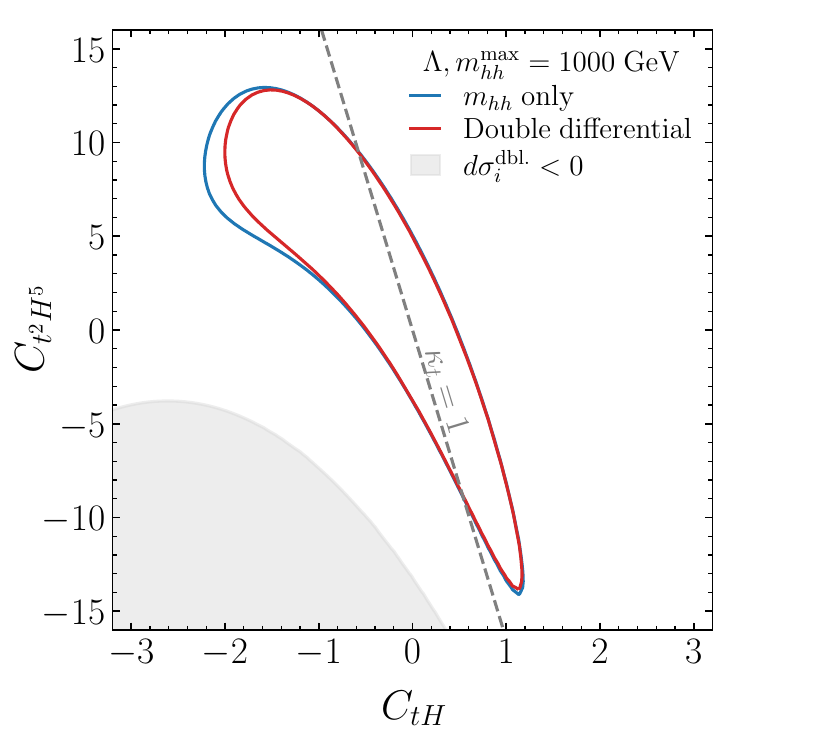}
\hspace{-0.55cm}
\includegraphics[width=0.345\textwidth]{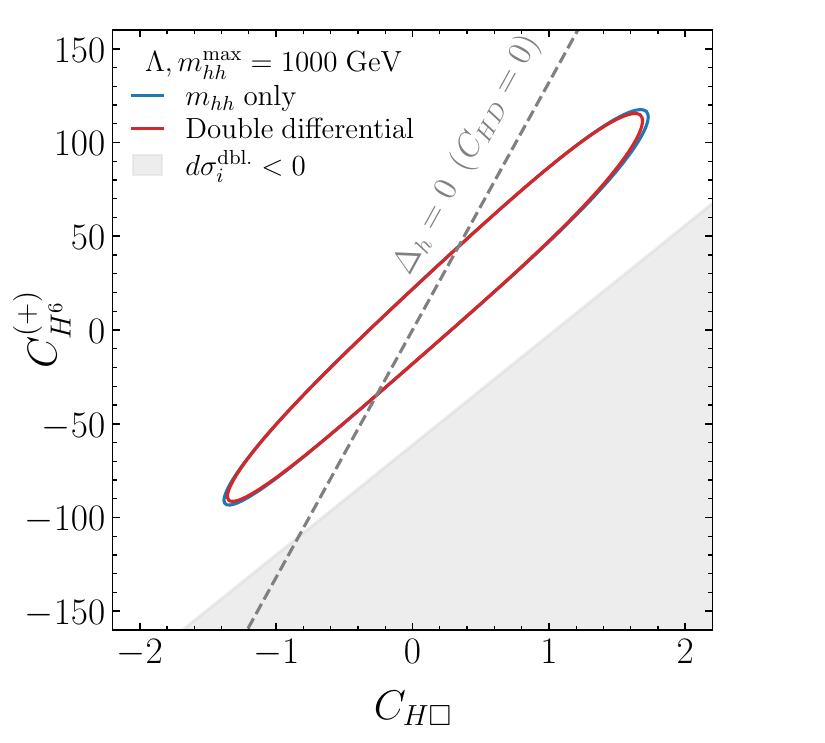}
\caption{Like figures~\ref{fig_bounds_2D} and~\ref{fig_bounds_2D_CH}, showing pairs of dimension-6 and dimension-8 coefficients that affect single-Higgs couplings. Dashed grey lines indicate the directions in parameter space that lead to a SM-like single-Higgs coupling, and the shaded grey areas indicate regions where certain bins of the double-differential di-Higgs distributions become negative. \emph{Left:} $(C_{HG},C^{(1)}_{G^2H^4})$ plane, which modifies $\kappa_g$.
\emph{Middle:} $(C_{tH},C_{t^2H^5})$, which modifies $\kappa_t$. 
\emph{Right:} $(C_{H\Box},C^{(+)}_{H^6})$, which modifies $\Delta_h$, defined in~\cref{eq_DeltaH}.
}
\label{fig_bounds_2D_kappas}
\end{figure}

\begin{figure}[h!]
\centering
\includegraphics[width=0.345\textwidth]{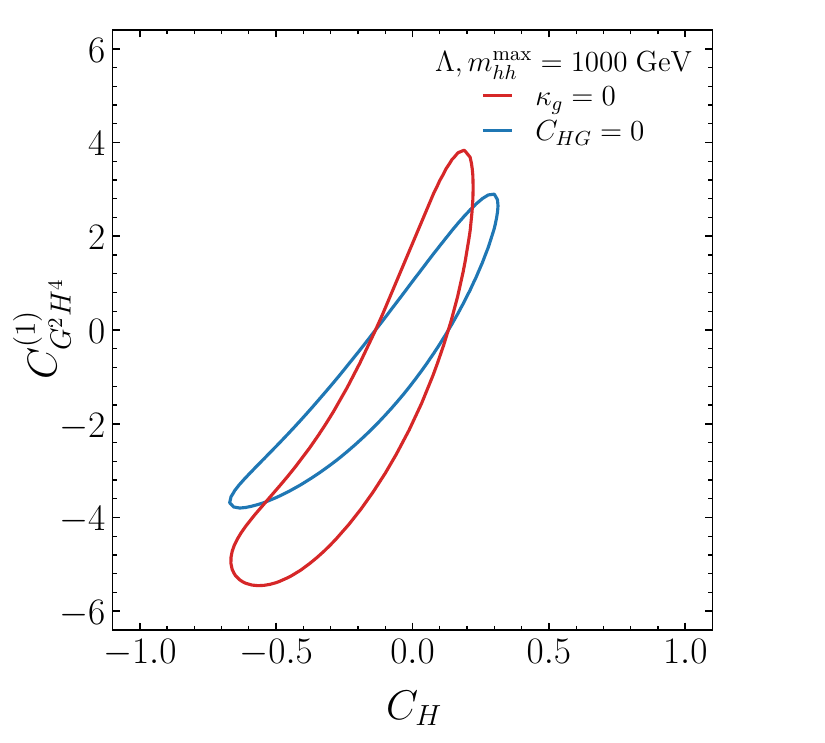}
\hspace{-0.55cm}
\includegraphics[width=0.345\textwidth]{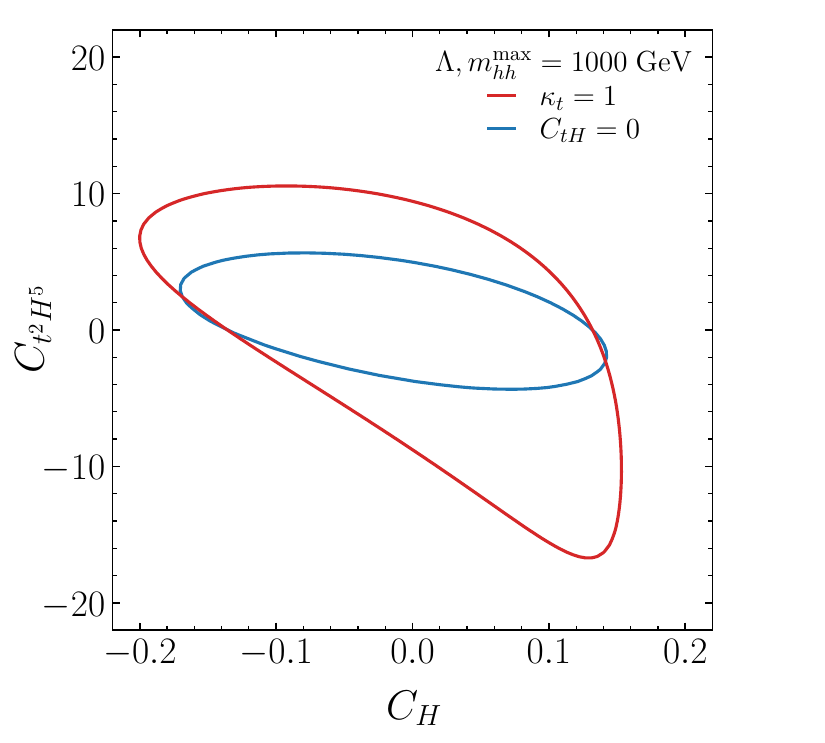}
\hspace{-0.55cm}
\includegraphics[width=0.345\textwidth]{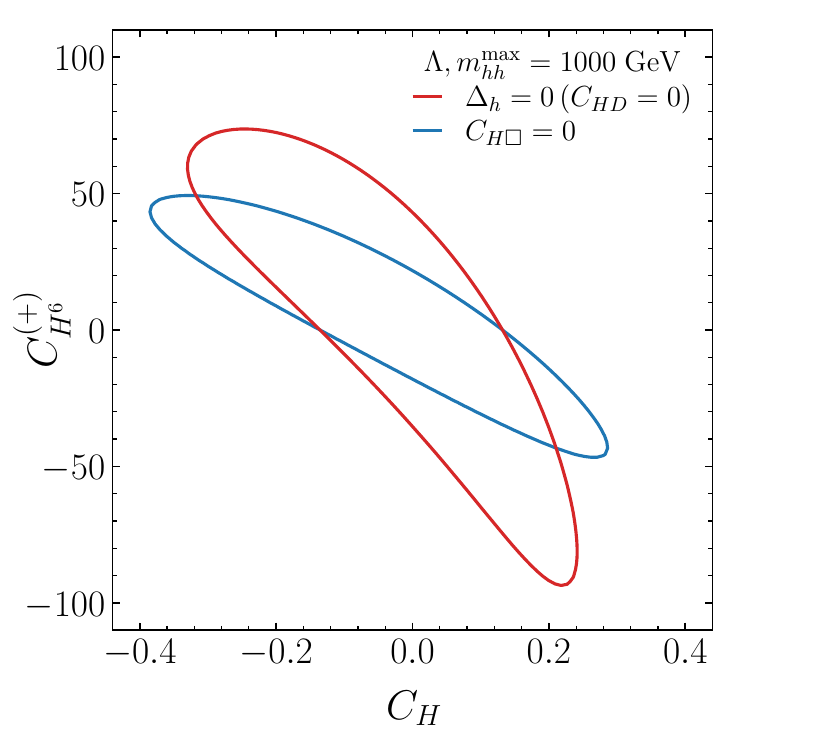}
\caption{Individual, two-dimensional constraints on dimension-8 coefficients that affect single-Higgs couplings vs $C_H$. Allowed regions at 95\% C.L. are shown assuming 3000 fb$^{-1}$ of HL-LHC data, using the double-differential distributions, with the corresponding dimension-6 operator either set to zero (blue) or fixed to the value that makes the associated single-Higgs coupling SM-like (red). 
}
\label{fig_bounds_2D_kappas_CH}
\end{figure}

\Cref{fig_bounds_2D_kappas} plots individual, two-dimensional di-Higgs constraints in the planes of the pairs of dimension-6 and dimension-8 operators that contribute to each of the single-Higgs coupling modifiers. The dashed grey lines show the relations of~\cref{eq:kappa_relations}, and the grey shaded areas map out regions where negative cross sections appear in the bins of the double-differential cross section, and the EFT expansion breaks down. 
As expected, the parameter pairs display significant correlations, and the sensitivity to the dimension-8 coefficient is expected to significantly differ depending on whether the associated dimension-6 coefficient is neglected (set to zero), or whether it is imposed to have a value that cancels the impact on the single-Higgs coupling modifier.
The two different assumptions lead to different conclusions regarding the correlations of the dimension-8 operators and $C_H$, as shown in figure~\ref{fig_bounds_2D_kappas_CH}, which plots the 2D constraints in the relevant subspaces. The blue contours display the constraints when neglecting the related dimension-6 operator, while the red contour takes into account the relation that imposes single-Higgs measurements (and EW precision tests) to be consistent with the SM. 
The figures show the different ways in which the presence of these dimension-8 operators may indirectly impact the global sensitivity to $C_H$. For the operators related to $\kappa_g$, $(C_{HG},C^{(1)}_{G^2H^4})$, shown in the left panel, imposing $\kappa_g=0$ reduces the correlation with $C_H$. Similarly, in the right panel showing $C_{H^6}^{(+)}$, requiring the linear Higgs field redefinition to vanish leads to a narrower projected constraint on $C_H$. Instead, for $C_{t^2H^5}$ in the middle panel, which affects $\kappa_t$, setting $\kappa_t=1$ broadens the expected sensitivity to $C_H$. Overall, we see a tendency for negative values of $C_{H}$ to be more weakly constrained when allowing for the variation of these three dimension-8 coefficients, which is a feature that will become more pronounced in what follows.

\begin{figure}[h!]
\centering
\includegraphics[width=0.4\textwidth]{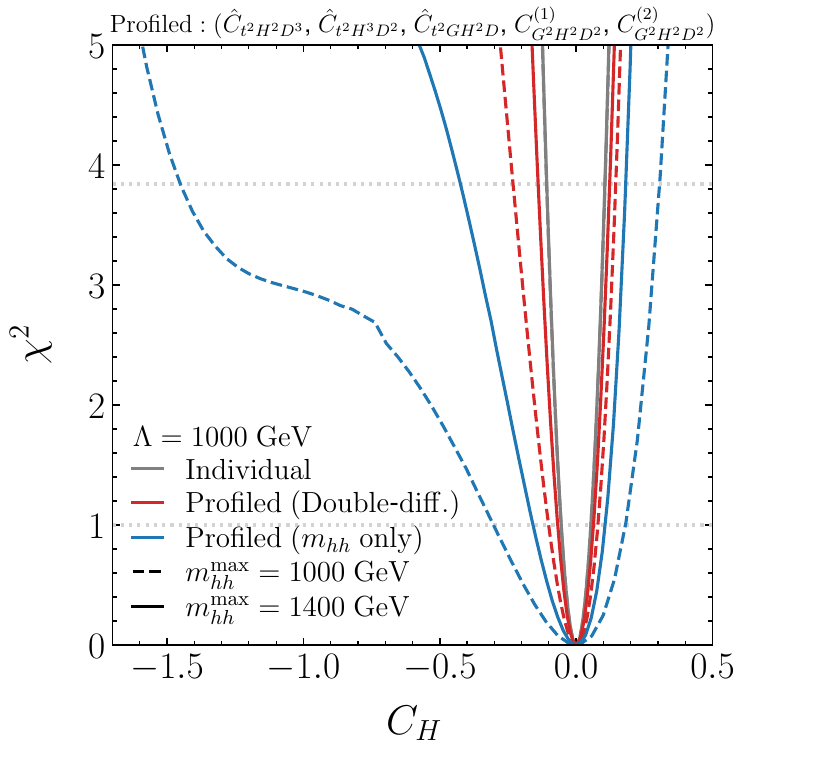}
\hspace{-0.4cm}
\includegraphics[width=0.4\textwidth]{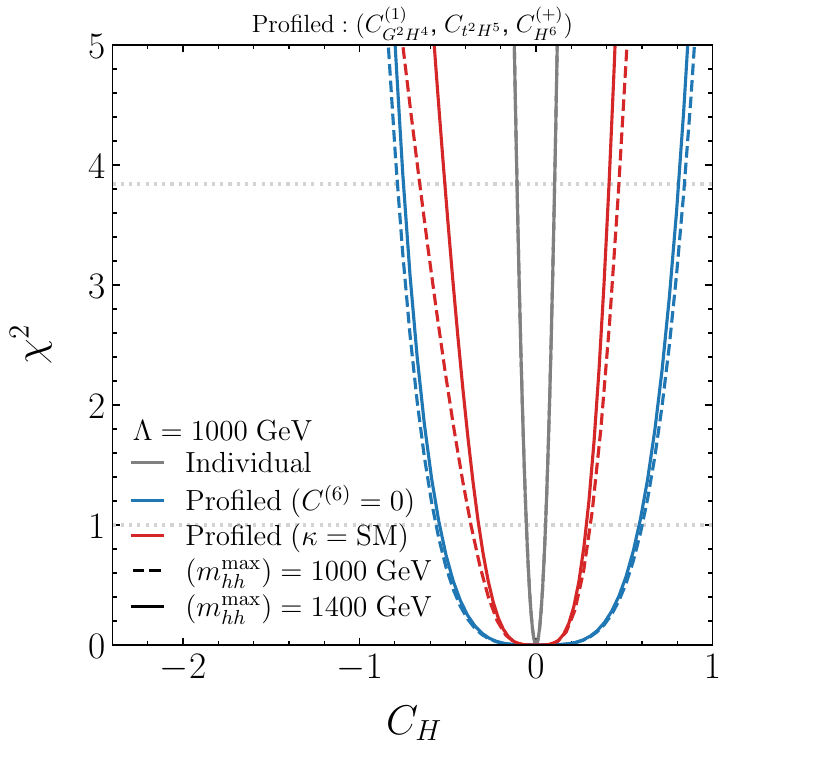}
\caption{ Projected $\chi^2$ as a function of $C_H$ from differential di-Higgs data, profiled over various sets of dimension-8 coefficients. Solid lines and dashed lines indicate the sensitivity given an upper bound on the di-Higgs invariant mass of 1400 and 1000 GeV, respectively. \emph{Left:} Profiling performed over `pure' dimension-8 operators that do not affect single-Higgs processes. The blue and red lines show the sensitivity given by including only single differential information in $m_{hh}$ and double-differential information in $m_{hh},|\cos\theta^\ast|$, respectively. \emph{Right:} Profiling performed over dimension-8 operators that also affect single-Higgs processes, depending on whether the associated dimension-6 coefficients ($C_{HG},\,C_{tH},\,\Delta_h^{(6)}$) are set to zero (blue) or are varied such that the corresponding single Higgs couplings ($\kappa_g,\,\kappa_t,\,\Delta_h$) are fixed to be SM-like (red).
}
\label{fig_bounds_CH_profiled}
\end{figure}

In order to understand the extent to which the HL-LHC can robustly probe the Higgs self-coupling via $C_H$, we move to the more global case when more than one additional coupling is allowed to float simultaneously alongside $C_H$. \Cref{fig_bounds_CH_profiled} plots the profiled $\chi^2$ from our projected, differential measurements of di-Higgs at the HL-LHC. In all cases, the grey lines indicate the individual $\chi^2$ with all other coefficients set to zero for reference, and dashed and solid curves indicate constraints obtained with maximum invariant masses $m_{hh}^\mathrm{max}$ of 1000 and 1400 GeV, respectively. The choice of $m_{hh}^\mathrm{max}$ does not impact the individual constraint, supporting the well-known fact that the majority of the information on $C_H$ lies in the bulk of the distribution near threshold. In the profiling, dimension-8 coefficients are allowed to vary arbitrarily as long as no negative cross sections are encountered in any bin and (optionally) the positivity bounds are satisfied. \par
The left panel shows the $\chi^2$ profiled over the 5 directions in the space of dimension-8 operators that do not affect single-Higgs couplings, namely $C_{G^2H^2D^2}^{(1),(2)},\, \hat C_{t^2H^2D^3},\, \hat C_{t^2H^3D^2},$ and  $\hat C_{t^2GH^2D}$. The blue curves show the profiled sensitivity when using only single-differential distributions in $m_{hh}$ while the red curves show the sensitivity when including double-differential data in $(m_{hh}, |\cos\theta^\ast|)$.  We see that both the inclusion of angular information, as well as an increased maximum invariant mass lead to improved profiled sensitivity to $C_H$. In particular, using only the single differential data leads to significantly worse bounds, particularly for $m_{hh}^\mathrm{max}=1000$ GeV. This supports our previous lower-dimensional analysis that suggested that angular information plays an important role in disentangling the various dimension-8 operators that grow strongly with energy. This becomes acutely apparent when considering the global sensitivity to $C_H$ in this way. Moreover, including the double-differential distributions also leads to a reduced dependence on the invariant mass cutoff. Moving forward, we will always make use of double-differential data now that we are convinced of its importance. Although we do not show it here, we find that imposing the positivity constraints mainly impacts the single-differential profiled $\chi^2$ by mildly improving the bounds for the lower choice of $m_{hh}^\mathrm{max}$. 

In the right panel, we show the sensitivity to $C_H$  profiled over the three dimension-8 operators that affect single Higgs data, namely $C_{G^2H^4}^{(1)},\,C_{t^2H^5},\, C_{H^6}^{(+)}$.  Here the blue and red curves indicate whether the dimension-6 operators have been neglected, or set to values that recover SM-like single-Higgs couplings. Again, the dashed and solid lines show the two options for maximum invariant mass. In this case, particularly for $m_{hh}^\mathrm{max}$=1400 GeV, fixing the single-Higgs couplings to be SM-like leads to a much improved global sensitivity to $C_H$. Imposing the relations of~\cref{eq:kappa_relations} leads to additional contributions to di-Higgs that prevent the related dimension-8 coefficients from varying as freely within the projected experimental sensitivity. We also see that the projected bounds are asymmetric, favouring negative values of $C_H$. The asymmetry becomes more pronounced as we lower the maximum invariant mass, and for $m_{hh}^\mathrm{max}=1000$ GeV, the lower bound on $C_H$ is similar to the case where the dimension-6 coefficients are neglected.

\begin{figure}[h!]
\centering
\includegraphics[width=0.4\textwidth]{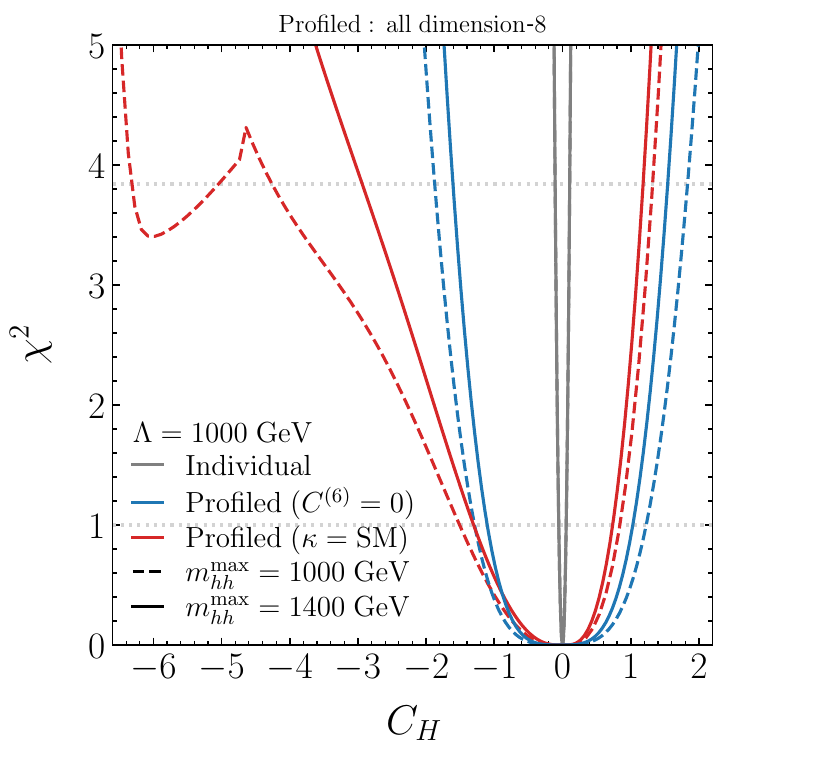}
\hspace{-0.4cm}
\includegraphics[width=0.4\textwidth]{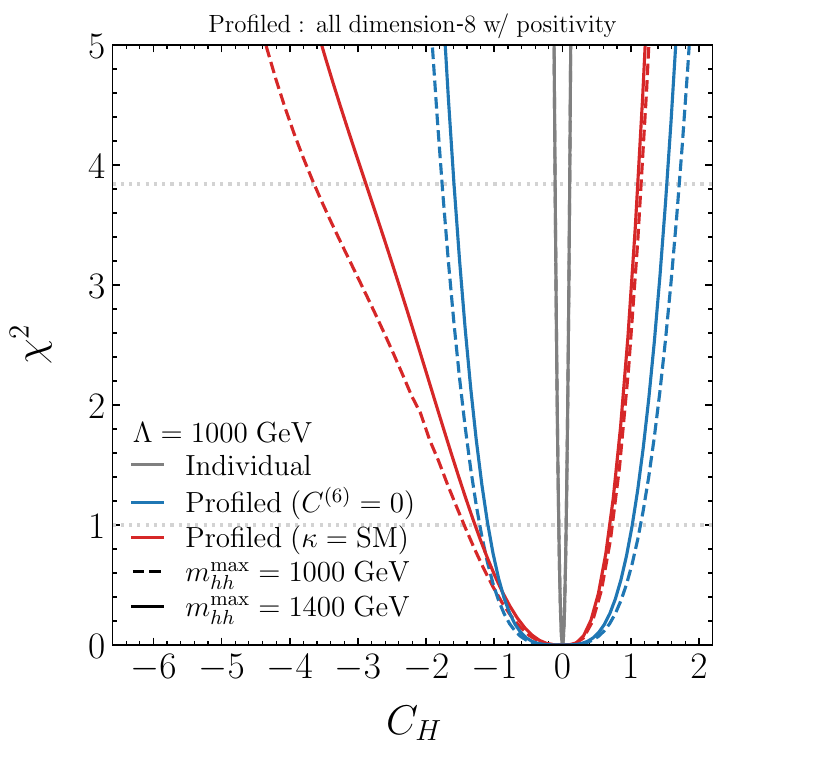}
\caption{ Same as figure~\ref{fig_bounds_CH_profiled}, but profiling performed over all eight relevant dimension-8 operators, with (\emph{right}) and without (\emph{left}) imposing positivity bounds.
}
\label{fig_bounds_CH_profiled_all}
\end{figure}

Finally, figure~\ref{fig_bounds_CH_profiled_all} shows the $\chi^2$ as a function of $C_H$ when profiling over all 8 relevant, dimension-8 degrees of freedom.
 As in the right panel of figure~\ref{fig_bounds_CH_profiled}, the blue and red curves indicate whether the dimension-6 operators have been neglected, or set to values that recover SM-like single-Higgs couplings. This figure represents the projected, global sensitivity to $C_H$ obtained from di-Higgs data, and can be viewed as the most robust bounds obtained within our study insofar as they allow for all possible variations in the space of dimension-8 operators affecting this process. The right and left panels, respectively, show bounds with and without the application of positivity bounds, which predominantly affect the (red, dashed) $m_{hh}^\mathrm{max}=1000$ GeV curve where the single-Higgs couplings are set to their SM values. There, the positivity bounds cut out the second minimum that appears for large negative values of $C_H$, as well as leading to modest improvements of the bounds obtained in the other scenarios. Overall we find an especially pronounced asymmetry in the limits in the scenario where we assume infinitely precise single-Higgs and EW precision measurements, with $C_H$ being constrained within about $[-3, 1]$ for $\Lambda=1$ TeV, with a relatively mild dependence on $m_{hh}^\mathrm{max}$. On the positive side, the bound degrades with respect to the individual case by a factor of about 10, while on the negative side it degrades by a factor of about 30. The strong degradation of the bounds suggests that there remain strong correlations between certain dimension-8 operators that lead to quasi-flat directions in the global fit.
While the approximation of infinitely precise single-Higgs measurements provides an additional handle to restrict the parameter space in our fit to a more experimentally realistic region, the resulting profiled fits have a tendency to probe extreme regions where the EFT expansion may be breaking down. 
When the dimension-6 coefficients are neglected the allowed range is much more symmetric, with bounds degrading by a factor of about 15 in either direction.

\begin{figure}[b!]
\centering
\includegraphics[width=\textwidth]{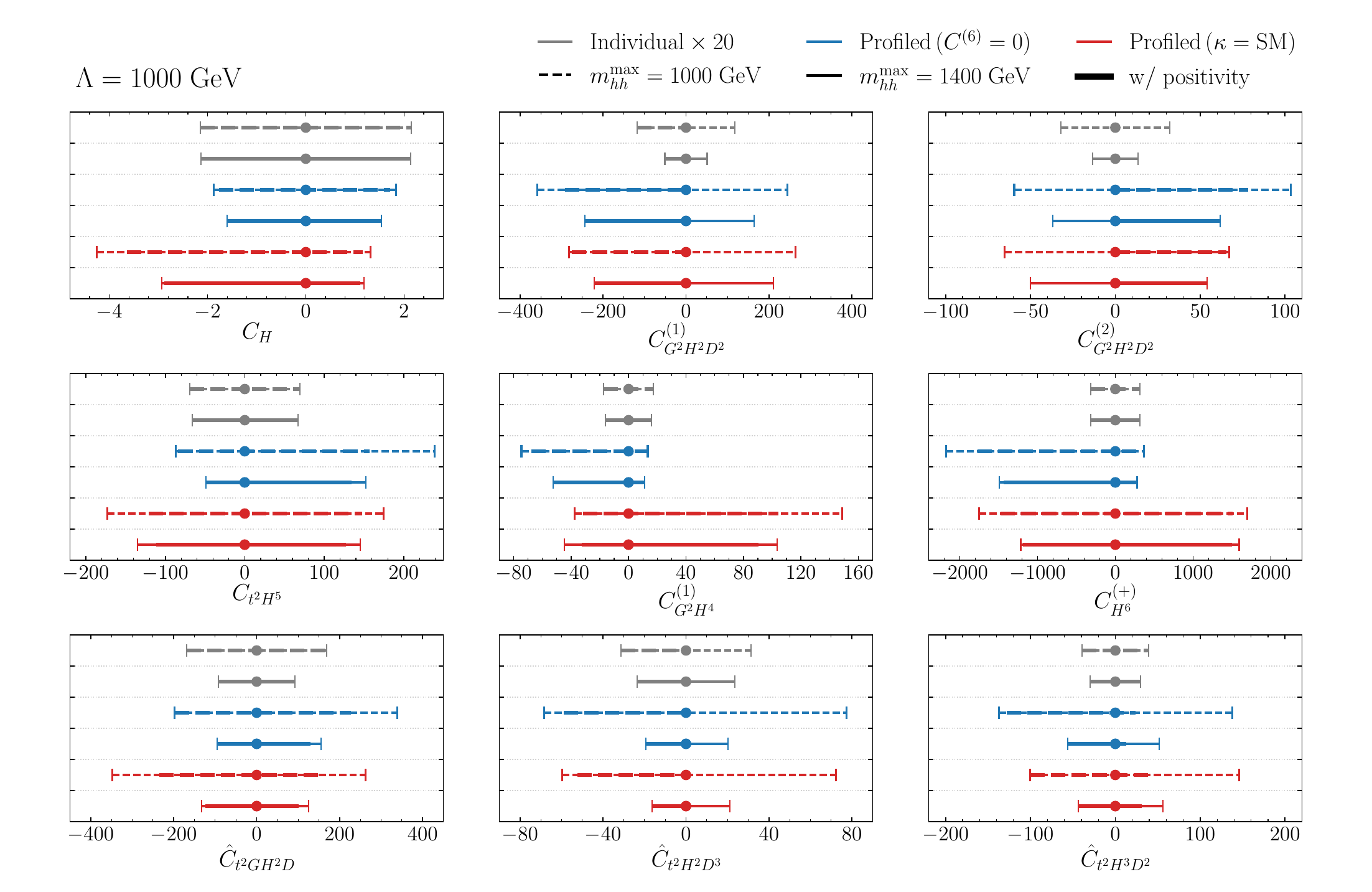}
\caption{ 
Summary of the projected one-dimensional bounds obtained on $C_H$ and relevant dimension-8 operators from HL-LHC differential di-Higgs data, with $\Lambda=1$ TeV. Grey intervals indicate the individual bounds on each coefficient multiplied by 20, setting all other coefficients to zero, blue intervals indicate profiled bounds assuming dimension-6 coefficients are set to zero, and the red intervals indicate profiled bounds when profiling over all coefficients but fixing single-Higgs properties to be SM-like. Solid and dashed lines indicate the two choices of $m_{hh}^\mathrm{max}=1400$ and 1000 GeV, respectively, and the thicker line style indicates the corresponding bounds obtained when also imposing positivity bounds. }
\label{fig_1D_profiled_bounds}
\end{figure}

Finally, we show a summary of the profiled bounds obtained on the nine Wilson coefficients considered in figure~\ref{fig_1D_profiled_bounds}. The upper left panel summarises the individual and profiled bounds on $C_H$ for various assumptions,\footnote{Neglecting the second minimum observed in figure~\ref{fig_bounds_CH_profiled_all} for $m_{hh}^\mathrm{max}=1000$ GeV and fixing the single-Higgs couplings to be SM-like.} alongside those obtained for the eight dimension-8 Wilson coefficients treated as nuisance parameters in the analysis of the global $C_H$ sensitivity discussed above. 
In keeping with the presentation of the previous figures, grey intervals indicate individual bounds (multiplied by 20), red intervals are those obtained when fixing single-Higgs couplings to the SM, and blue intervals are those obtained when neglecting all dimension-6 coefficients apart from $C_H$. Solid and dashed styles indicate the use of $m_{hh}^\mathrm{max}=1400$ and 1000 GeV, respectively and the thicker lines denote the profiled intervals obtained when the positivity bounds are applied as additional constraints in the profiling. 

Besides restricting the three relevant coefficients to a particular sign, we see that imposing positivity also indirectly improves the intervals on $C_H$ as well as a number of dimension-8 coefficients that are not themselves subject to positivity constraints. The improvement can be very significant in some cases, particularly for $m_{hh}^\mathrm{max}=$1000 GeV. As discussed above, the positivity bounds only lead to modest improvements in the $C_H$ direction in the case where the dimension-6 coefficients are neglected. 

It is clear that the global sensitivity to the dimension-8 Wilson coefficients is limited, with the confidence intervals spanning extremely large values in some cases, where the validity of the EFT expansion should clearly be examined. We remind the reader here that $C_{G^2H^4}^{(1)}$, $C_{G^2H^2D^2}^{(1)}$, and $C_{G^2H^2D^2}^{(2)}$ have been defined with an $\alpha_s/4\pi$ normalisation of their associated operator, partly mitigating the seemingly large values of at least these coefficients. It would be interesting to consider alternative processes that could uniquely probe these dimension-8 operators to further improve our sensitivity in this space, especially with a view to indirectly improving our global sensitivity to $C_H$. We will discuss a few possible directions along these lines in the next section.

Overall, within the assumptions built into our statistical analysis and profiling procedure, we are encouraged to find that allowing for the possibility of a large number of dimension-8 coefficients does not completely negate our ability to bound $C_H$ in a robust way. Our analysis also suggests that a combination with single-Higgs data and EWPO should lead to a very different picture compared to using di-Higgs data alone and neglecting dimension-6 effects. Moreover, we have shown that double-differential data in both $m_{hh}$ and $|\cos\theta^\ast|$, while not essential when looking at smaller subspaces of Wilson coefficients, becomes crucial in disentangling the effects of dimension-8 operators in the most global analyses, and that positivity bounds can also impact the global sensitivity to $C_H$. We conclude that the inclusion of dimension-8 effects dilutes the global sensitivity of di-Higgs to $C_H$ by about a factor of 15--20.

\subsection{Complementary experimental probes\label{subsec:other_processes}}
Our analysis has identified the complete set of SMEFT operators up to dimension-8 that can affect the $gg\to hh$ amplitude up to one-loop, assuming a weakly-coupled UV completion. There are more than 25 such operators, which enter the process in 4 (13)  linear combinations at dimension-6(-8), mostly affecting the process at one-loop. As we have seen, these operators have an impact on our ability to robustly constrain the Higgs self-coupling. Moreover, sets of operators within a given linear combination entering in di-Higgs cannot be distinguished from each other in this process. However, it is worthwhile to consider how they may be constrained in measurements of complementary processes. These operators involve combinations of quark currents, Higgs doublets, gluon field-strength tensors and/or several covariant derivatives, and generally lead to higher-point contact interactions with quarks, gluons, Higgs bosons and EW vector bosons. 

In general, vertices with the largest number of Higgs bosons predict the largest energy growth, since each case where a Higgs boson is not present implies a vacuum expectation value insertion and therefore a relative suppression of $v/\Lambda$ compared to the maximal $E^4/\Lambda^4$ scaling with respect to the SM available at dimension-8. Moreover, since our operators of interest are those that affect di-Higgs production, it is logical to also consider alternative processes with Higgs bosons in the final state to ensure that they do not bring in a dependence on other, independent dimension-8 operators that we have not considered in this study.

We have already discussed the case of light-quark current operators in the $\mathcal{O}^{(n)}_{q^2H^2D^3}$, $\mathcal{O}^{(n)}_{d^2H^2D^3}$ and $\mathcal{O}^{(n)}_{u^2H^2D^3}$ families leading to tree-level, chirality-conserving $q\bar{q}\to hh$ amplitudes. These represent a new class of amplitudes not present up to dimension-6 that deserve further investigation. Moreover, the relevant operators also induce a host of higher-point contact interactions, such as $q\bar{q}hhV$, where $V$ is any SM gauge boson (and yet higher points  involving up to 3 $V$'s). $C_{H^6}^{(+)}$ also generates $h^n Z^\mu Z_\mu$ contact terms with $n\leq 6$, and the $n=2$ case is also known as the $\kappa_{2Z}$ parameter that could be probed in di-Higgs production in association with a $Z$-boson~\cite{Grober:2026smr} or via vector boson fusion. 

The dimension-8 operators mediating $gg\to hh$  at tree-level, $\mathcal{O}^{(n)}_{G^2H^2D^2}$, also predict the 5-point $ggghh$, $gggW^+W^-$, $gggZZ$, $gghW^+W^-$ and $gghZZ$ amplitudes, which could be probed via searches for $hW^+W^-$ and $hZZ$ production via gluon fusion as well as $W^+W^-$, $ZZ$ and $hh$ production in association with a jet. Although they also predict 4-point $ggZZ$ and $ggW^+W^-$ contact interactions, these amplitudes carry an intrinsic $v^2/\Lambda^2$ suppression. Moreover, gluon-fusion initiated di-boson production could also receive contributions from other dimension-8 operators (\emph{e.g.}, Euler--Heisenberg type couplings of the form $G^A_{\mu\nu}G^{A\mu\nu}V_{\rho\sigma}V^{\rho\sigma}$~\cite{Ellis:2018cos}), such that these processes would not be the most promising, unique probe of the operators of interest, that also affect di-Higgs. 

Quark current operators in the $\mathcal{O}^{(1)}_{u^2GH^2D}$,  $\mathcal{O}^{(1)}_{q^2GH^2D}$ and  $\mathcal{O}^{(5)}_{q^2GH^2D}$ classes predict 5-point $q\bar{q}ghh$ and $q\bar{q}ggh$ vertices as well as charged-current $u\bar{d}ghW^-$ and $u\bar{d}ggW^-$ (plus charge-conjugates) vertices. For the currents involving the light generations, these would lead to $hh$, $hW$ production in association with a jet, or single $h$ or $W$ production in association with 2 jets. As with the discussion of the tree-level $q\bar{q}\to hh$ amplitudes mediated at dimension-8, the contact terms involving a Higgs boson have essentially no SM counterpart, as the corresponding SM amplitudes are Yukawa suppressed. Again, the operators also predict 4-point $q\bar{q}gh$ and $u\bar{d}gW^-$ vertices, with corresponding $v/\Lambda$ and $v^2/\Lambda^2$ suppressions. The former are also predicted at the dimension-6 level by chromomagnetic dipole operators, albeit with a chirality-flipping configuration. Crucially, these dimension-8 operators predict no three-point vertices, while dimension-6 vertices generally modify 3-point functions, which could be more easily tested in different ways.  
For third-generation quarks in particular, probing the operators would involve processes with top quarks in the final state. 

Altogether, the set of dimension-8 operators that enter our di-Higgs calculation also predicts higher-point contact interactions that could be explicitly searched for beyond inclusive di-Higgs production via gluon fusion. The leading probes in terms of energy growth always also involve a pair of Higgs bosons in the final state and possibly an additional SM gauge boson. Potentially interesting probes include $q\bar{q}$-initiated di-Higgs production, di-Higgs production in association with a hard jet, and various tri-boson processes involving one or more Higgses. Each of these processes has unique considerations regarding SM backgrounds and potential additional dimension-6 or -8 contributions, and we leave a detailed study for future work.

\subsection{The 2HDM as a UV completion}
Since from the bottom-up perspective the SMEFT at dimension-8 contains a large number of independent degrees of freedom, it is essential to also provide a comparison to motivated UV scenarios. These typically generate a smaller subset of Wilson coefficients, which depend on an even smaller number of UV parameters such as mass scales, coupling constants and mixing angles. While various UV completions have been matched to the SMEFT up to dimension-8 in previous
literature~\cite{Ellis:2023zim, Dawson:2022cmu, DasBakshi:2024krs, Dawson:2024ozw}, we focus here on the
two-Higgs-doublet model (2HDM), in which dimension-8 effects can be numerically
important~\cite{Dawson:2022cmu}. The 2HDM also admits a non-decoupling regime, in which a
sizeable fraction of the heavy Higgs masses originates from EWSB; such a regime is better described by the HEFT than by the
SMEFT~\cite{Cohen:2020xca}. Di-Higgs production in the SMEFT matched to the 2HDM has previously been considered, e.g. in refs.~\cite{Carvalho:2017vnu,Asiain:2026sio}. Here we use the SMEFT matching valid in the decoupling regime defined below, and test its range of applicability in a scan over physical 2HDM parameters.

The aim of this section is to determine, within a viable UV scenario, i.e.\ one compatible with theoretical and experimental constraints, how large the dimension-8 Wilson coefficients can be, how much their contributions can change the predicted di-Higgs cross section compared to a dimension-6 analysis, and how much they improve the agreement with the UV prediction. To this end, we follow the approach of ref.~\cite{Asiain:2026sio}, extending it to
dimension-8: we scan over the 2HDM parameter space, keep only the benchmark points that satisfy all relevant constraints, and evaluate for each of them the Wilson coefficients and the di-Higgs cross section, both in the full model and in the SMEFT at different orders in the EFT expansion. In the following we first
define the model and review its tree-level matching onto the SMEFT up to dimension-8, then specify the constraints and the settings of the scan.

\paragraph{Model and matching to SMEFT.}
We consider the CP-conserving 2HDM with a softly broken $\mathbb{Z}_2$ symmetry,
$\Phi_1\to\Phi_1$, $\Phi_2\to-\Phi_2$. Its potential, written in terms of the
complex doublets $\Phi_1$ and $\Phi_2$, reads
\begin{equation}
\begin{aligned}
    V(\Phi_1, \Phi_2) &= m_{11}^2 \Phi_1^{\dagger} \Phi_1 + m_{22}^2 \Phi_2^{\dagger} \Phi_2 - m_{12}^2 \left(\Phi_1^{\dagger} \Phi_2 + \mathrm{h.c.} \right) + \frac{\lambda_1}{2} (\Phi_1^{\dagger} \Phi_1)^2 + \frac{\lambda_2}{2} (\Phi_2^{\dagger} \Phi_2)^2 \\
    &+ \lambda_3 (\Phi_1^{\dagger} \Phi_1) (\Phi_2^{\dagger} \Phi_2) + \lambda_4 (\Phi_1^{\dagger} \Phi_2) (\Phi_2^{\dagger} \Phi_1) + \frac{\lambda_5}{2}  \left[(\Phi_1^{\dagger} \Phi_2)^2 + \mathrm{h.c.} \right] \, ,
\end{aligned}
\label{eq:V2HDM}
\end{equation}
with all parameters real. The parameter $m_{12}^2$ breaks the $\mathbb{Z}_2$
symmetry softly, and we define $M^2\equiv m_{12}^2/(s_\beta c_\beta)$. The doublets
acquire vacuum expectation values $\langle\Phi_i\rangle = (0,\,v_i/\sqrt2)^T$,
with $t_\beta \equiv v_2/v_1$ and
\begin{equation}
v = \sqrt{v_1^2+v_2^2} \simeq 246~\text{GeV}\,.
\label{eq:vev}
\end{equation}
The $\mathbb{Z}_2$ symmetry is extended to the Yukawa sector, so that each
fermion species couples to only one of the two doublets and tree-level
flavour-changing neutral currents are absent. By convention the up-type quarks
couple to $\Phi_2$, and the four types of 2HDM (I, II, X and Y) differ only in
the doublet coupled to down-type quarks and to charged leptons. For di-Higgs
production in gluon fusion only the top-quark Yukawa coupling is relevant at
the order we consider, so the matching results quoted below apply to all four
types.

The tree-level matching of this model onto the SMEFT up to dimension-8 was
derived in ref.~\cite{Dawson:2022cmu} for heavy scalars degenerate with the
matching scale, and generalised to non-vanishing mass splittings in
ref.~\cite{DasBakshi:2024krs} whose results we use in our study. We will summarise the setup and the
assumptions on which they rely, since these will be relevant for the
interpretation of our numerical results. The matching is performed in the Higgs basis,
\begin{equation}
\begin{pmatrix} H_1\\ H_2\end{pmatrix}
=\begin{pmatrix} c_\beta & s_\beta\\ -s_\beta & c_\beta\end{pmatrix}
\begin{pmatrix}\Phi_1\\ \Phi_2\end{pmatrix},
\label{eq:HiggsBasis}
\end{equation}
with $s_\beta=\sin\beta$ and $c_\beta=\cos\beta$, in which only $H_1$ acquires a
vacuum expectation value. $H_1$ is identified with the SM Higgs doublet, while
$H_2$ is integrated out as a complete $SU(2)_L$ doublet. The EFT scale is
identified with its mass parameter, $\Lambda^2\equiv Y_2$, where $Y_2$ is the
coefficient of $H_2^\dagger H_2$ in the Higgs-basis potential.

After EWSB the doublets can be parametrised as
\begin{equation}
H_1=\begin{pmatrix} G^+\\ \frac{1}{\sqrt2}\left(v+\varphi_1+iG^0\right)\end{pmatrix},
\qquad
H_2=\begin{pmatrix} H^+\\ \frac{1}{\sqrt2}\left(\varphi_2+iA\right)\end{pmatrix},
\label{eq:H1H2}
\end{equation}
which identifies the CP-odd Higgs boson $A$ and the charged states $H^\pm$. The
physical CP-even neutral states are obtained by the rotation
\begin{equation}
\begin{pmatrix} H\\ h\end{pmatrix}
=\begin{pmatrix} c_{\beta-\alpha} & -s_{\beta-\alpha}\\ s_{\beta-\alpha} & c_{\beta-\alpha}\end{pmatrix}
\begin{pmatrix}\varphi_1\\ \varphi_2\end{pmatrix},
\label{eq:CPevenRot}
\end{equation}
with $s_{\beta-\alpha}\ge 0$, so that $h=\varphi_1$ in the alignment limit
$c_{\beta-\alpha}=0$. In terms of the physical parameters, the matching scale
reads~\cite{Asiain:2026sio}
\begin{equation}
\Lambda^2 = M^2 - \frac12\left(s_{\beta-\alpha}^2\, m_h^2 + c_{\beta-\alpha}^2\, m_H^2\right)
 - s_{\beta-\alpha}c_{\beta-\alpha}\cot 2\beta\left(m_h^2-m_H^2\right),
\label{eq:Lambda2}
\end{equation}
and we define the splittings of the heavy masses from this scale as
\begin{equation}
\Delta m_H^2\equiv m_H^2-\Lambda^2\,,\qquad
\Delta m_A^2\equiv m_A^2-\Lambda^2\,,\qquad
\Delta m_{H^\pm}^2\equiv m_{H^\pm}^2-\Lambda^2\,.
\label{eq:heavyMasses}
\end{equation}

In refs.~\cite{Dawson:2022cmu,DasBakshi:2024krs}, $H_2$ is integrated out
assuming that $Y_2$ is the only large scale and that the quartic couplings of
the Higgs-basis potential are perturbative. The result is then rewritten in
terms of physical parameters and expanded in the decoupling regime, defined by
the power counting
\begin{equation}
\Lambda^2\gg v^2\,,\qquad
\Delta m_H^2,\,\Delta m_A^2,\,\Delta m_{H^\pm}^2 = \mathcal{O}(v^2)\,,\qquad
c_{\beta-\alpha}=\mathcal{O}(v^2/\Lambda^2)\,,
\label{eq:decoupling}
\end{equation}
i.e.\ the heavy states are split from $\Lambda$ by EWSB effects only, and
decoupling enforces approximate alignment. Under these assumptions, and keeping terms up to
second order in the combined expansion in $v^2/\Lambda^2$ and
$c_{\beta-\alpha}$, the Wilson coefficients entering di-Higgs production from
gluon fusion are~\cite{DasBakshi:2024krs} 
\begin{equation}
\begin{aligned}
\frac{C_H}{\Lambda^2} &= c_{\beta-\alpha}^2\,\frac{\Lambda^2}{\hat v^4}
 + 4c_{\beta-\alpha}^2\,\frac{\Delta m_H^2-m_h^2}{\hat v^4}\,,\\
\frac{C_{tH}}{\Lambda^2} &= -\sqrt2\,\frac{m_t}{\hat v^3}\,\frac{c_{\beta-\alpha}}{t_\beta}
 - \frac{c_{\beta-\alpha}\, m_t}{\sqrt2\,\hat v^3}
 \left[c_{\beta-\alpha} + \frac{2}{t_\beta}\,\frac{2\Delta m_H^2-3m_h^2}{\Lambda^2}\right],
\end{aligned}
\label{eq:dim6coeffs}
\end{equation}
at dimension-6 and
\begin{equation}
\begin{aligned}
\frac{C_{H^8}}{\Lambda^4} &= 2c_{\beta-\alpha}^2\,\frac{m_h^2-\Delta m_H^2}{\hat v^6}\,,
\\
\frac{C^{(1)}_{H^6}}{\Lambda^4} &= -\frac{c_{\beta-\alpha}^2}{\hat v^4}\,,\\
\frac{C_{t^2H^5}}{\Lambda^4} &= \frac{\sqrt2\,c_{\beta-\alpha}\, m_t}{\hat v^5}
 \left[c_{\beta-\alpha} + \frac{1}{t_\beta}\,\frac{2\Delta m_H^2-3m_h^2}{\Lambda^2}\right],
 \\
\frac{\hat C_{t^2H^3D^2}}{\Lambda^4} &= \frac{6\sqrt2\,c_{\beta-\alpha}\, m_t}{t_\beta\,\hat v^3\Lambda^2}\,,
\end{aligned}
\label{eq:dim8coeffs}
\end{equation}
at dimension-8, where we have used that $v=\hat v$ at tree level in the 2HDM.
All other coefficients relevant for $gg\to hh$ vanish at tree level, including
$C_{H\Box}$, $C_{HD}$, $C_{HG}$, and $C^{(2)}_{H^6}$. Note that $C^{(1)}_{H^6}$
additionally shifts the Fermi constant at dimension-8, $\Delta G_F^{(8)}$,
see~\cref{eq_decay_width_shifts}.

In summary, the matching generates two dimension-6 and four dimension-8
coefficients, as well as $\Delta G_F^{(8)}$. They are completely determined by
the four UV parameters $c_{\beta-\alpha}$, $t_\beta$, $m_H$ and $M$ (the latter
entering through $\Lambda$, see~\cref{eq:Lambda2}), together with the SM inputs
$m_h$, $m_t$ and $\hat v$. The masses $m_A$ and $m_{H^\pm}$ do not enter at
this order, but they affect the constraints discussed below.

We stress that the conditions in~\cref{eq:decoupling} are assumptions of the
matching, and are \emph{not directly} imposed in our numerical analysis. The scan
described below is performed directly over the physical parameters
$(c_{\beta-\alpha},\,t_\beta,\,m_H,\,M)$, and $\Lambda$ and $\Delta m_H^2$ are
computed for each point from~\cref{eq:Lambda2,eq:heavyMasses}. This differs
from refs.~\cite{Dawson:2022cmu,DasBakshi:2024krs}, where $Y_2=\Lambda^2$ is
itself an input and the splittings can be directly chosen to be small. We deliberately use $M$ instead: together with the physical masses and mixing angles it is the standard input set of the $\mathbb{Z}_2$-symmetric 2HDM, adopted in the scan of ref.~\cite{Asiain:2026sio}, and it does not restrict the scan a priori to the region in which the SMEFT expansion converges. In particular, it allows us to ask whether points that pass all constraints can lie in the non-decoupling, HEFT-like regime, in which a sizeable part of the heavy masses originates from EWSB. The two parametrisations are related exactly by~\cref{eq:Lambda2}. With $M$ as
input one has instead
\begin{equation}
\Delta m_H^2 = m_H^2 - M^2
 + \frac12\left(s_{\beta-\alpha}^2\, m_h^2 + c_{\beta-\alpha}^2\, m_H^2\right)
 - s_{\beta-\alpha}c_{\beta-\alpha}\cot 2\beta\left(m_H^2-m_h^2\right),
\label{eq:DeltamH}
\end{equation}
which is $\mathcal{O}(v^2)$ only if $m_H^2-M^2$ and
$c_{\beta-\alpha}\cot 2\beta\, m_H^2$ are. The benchmark
points are only required to pass the theoretical and experimental constraints
listed below. In particular, perturbative unitarity allows quartic couplings
well above $\mathcal{O}(1)$, so that neither $\Delta m_H^2/\Lambda^2$ nor
$c_{\beta-\alpha}\Lambda^2/v^2$ is guaranteed to be small. For such points,
\cref{eq:dim6coeffs,eq:dim8coeffs} still define the SMEFT prediction that we
compare to the full model, but they are evaluated outside the regime in which
they were derived, and the SMEFT expansion is not expected to converge a
priori. Identifying where in the physical parameter space this happens and whether the expansion up to dimension 8 improves on that is one
of the purposes of the comparison below.

Up to this point the discussion applies to all four $\mathbb{Z}_2$ types of
2HDM. For the constraints we specialise to the Type-I 2HDM.

\paragraph{Constraints.} 
The benchmark points determined in the numerical scan are required to respect the following theoretical and experimental constraints:
\begin{enumerate}
    \item In order for the potential $V(\Phi_1, \Phi_2)$ to be bounded from below, we have to enforce the conditions
    \begin{equation}
    \label{eq_bounded}
    \begin{aligned}
        \lambda_1 \geq 0 \, ,\quad
        \lambda_2 \geq 0 \, ,\quad
        \lambda_3 + \sqrt{\lambda_1 \lambda_2} \geq 0 \, ,\quad
        \lambda_3 +\lambda_4 - |\lambda_5| + \sqrt{\lambda_1 \lambda_2} \geq 0 \, .
    \end{aligned}
    \end{equation}
    \item Perturbative unitarity of the tree-level scattering matrix poses complementary constraints on the $\lambda_i$ that have been reported in refs.~\cite{Bhattacharyya:2015nca, Akeroyd:2000wc, Arco:2020ucn}:
    \begin{equation}
    \begin{aligned}
        \left|\lambda_{3}\pm\lambda_{4}\right| \le16\pi \,, \quad
	\left|\lambda_{3}\pm\lambda_{5}\right|\le16\pi \,,\quad
	\left|\lambda_{3}+2\lambda_{4}\pm3\lambda_{5}\right|\le16\pi \,,
        \end{aligned}
    \end{equation}
    and
        \begin{equation}
    \begin{aligned}
	\left|\frac{1}{2}\left(\lambda_{1}+\lambda_{2}\pm\sqrt{\left(\lambda_{1}-\lambda_{2}\right)^{2}+4\lambda_{4}^{2}}\right)\right|&\le16\pi\, ,\\
	\left|\frac{1}{2}\left(\lambda_{1}+\lambda_{2}\pm\sqrt{\left(\lambda_{1}-\lambda_{2}\right)^{2}+4\lambda_{5}^{2}}\right)\right|&\le16\pi\,,\\
	\left|\frac{1}{2}\left(3\lambda_{1}+3\lambda_{2}\pm\sqrt{9\left(\lambda_{1}-\lambda_{2}\right)^{2}+4\left(2\lambda_{3}+\lambda_{4}\right)^{2}}\right)\right|&\le16\pi\,.
    \end{aligned}
    \label{eq_perturbativity}
    \end{equation}

    \item Constraints from EW precision tests (particularly on the $T$ parameter) are most easily avoided by fixing $m_{H^\pm}\simeq m_A$~\cite{Arco:2020ucn}, i.e. assuming that the mass splitting between the pseudo-scalar and charged Higgs bosons is suppressed. For simplicity, we will work within the assumption that the two masses are exactly equal.
    
    \item Flavour physics bounds from $B \to  X_s \gamma$ and $B_s \to \mu^+ \mu^{-}$ decays can be evaded by considering $m_{H^{\pm}} > 1 \, \mathrm{TeV}$ with $t_{\beta} > 0.9$~\cite{Arco:2020ucn}.
    \item We require the dimension-6 Wilson coefficients modifying Higgs couplings to be compatible with the global analysis results by the ATLAS Collaboration in ref.~\cite{ATLAS:2024lyh}. More precisely, we require the points of the scan to satisfy $\Delta\chi^2<5.99$, see ref.~\cite{Asiain:2026sio}.
    
\end{enumerate}

\begin{figure}[t!] \centering
{\includegraphics[width=0.9\textwidth]{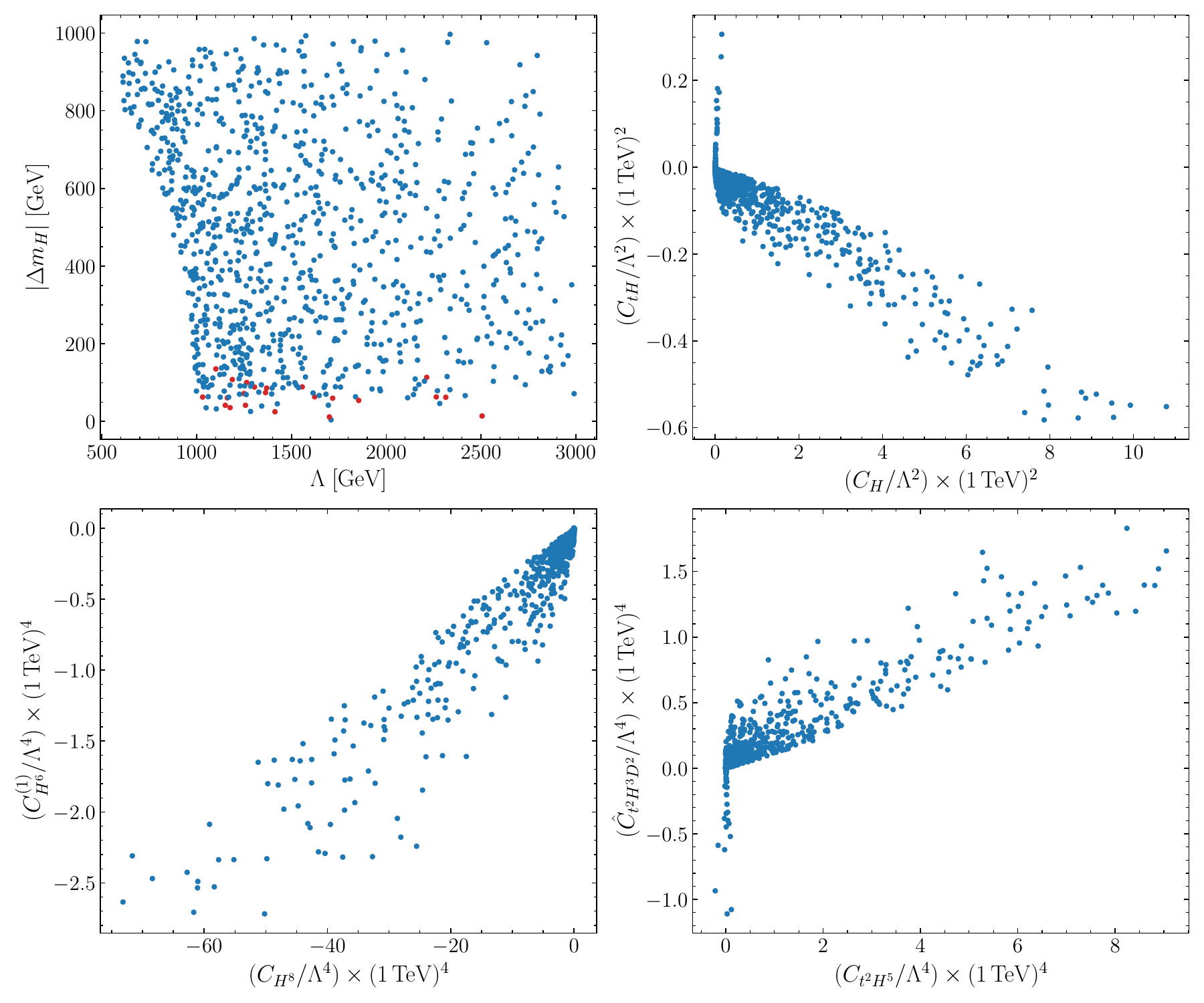}}
\caption{Mass scales $|\Delta m_H|$, $\Lambda$ and SMEFT Wilson coefficients covered by the points in the parameter scan of ref.~\cite{Asiain:2026sio}. Red dots in the first panel indicate that $\Delta m_H^2<0$.}
\label{fig_scan_2HDM}
\end{figure}

\paragraph{Parameter scan.} 
Our numerical analysis reuses the points obtained in the scan of ref.~\cite{Asiain:2026sio}, which we summarise here.
The 2HDM parameter space is fully described by 8 independent quantities, that can be chosen as $\hat v^2$, $m_h^2$, $m_H^2$, $c_{\beta-\alpha}$, $t_\beta$, $ M^2$, $m_A^2$ and $m_{H^\pm}^2$. The values of $\hat v$ and $m_h$ are directly fixed by measurements and, as indicated above, we will fix $m_A^2=m_{H^\pm}^2$ in order to avoid EW precision constraints. This leaves 5 independent directions. The parameters $c_{\beta-\alpha},\, t_{\beta}, \, m_H$ and $M^2$ are sampled uniformly within the intervals 
\begin{equation}
\begin{aligned}
    c_{\beta-\alpha} &\in [-0.2, 0.2] \,,
    &
    t_{\beta} &\in [0.9, 50] \, ,
    \\
    m_H &\in [1000, 3000] \, \mathrm{GeV} \, , 
    &
    M^2 &\in [1000^2, 3000^2] \, \mathrm{GeV}^2 \, .
\end{aligned}
\end{equation}
Effectively, the scan generated parameters only in a smaller range $c_{\beta-\alpha} \in [-0.02, 0.1] $ and $t_{\beta} \in [0.9, 20]$ as well as $M^2\sim m_H^2 \cos^2\alpha/\sin^2\beta$, the latter to fulfil perturbativity bounds~\cite{Arco:2020ucn}.
The remaining free parameter $m_A^2 = m_{H^\pm}^2$ does not affect our quantities of interest, and it only enters the analysis via stability and perturbativity constraints (\crefrange{eq_bounded}{eq_perturbativity}). For each $(c_{\beta-\alpha},\, t_\beta,\, m_H^2,\, M^2)$ point, those constraints are therefore only required to be fulfilled for at least one value of $m_A^2 = m^2_{H^{\pm}} \in [10^6, 10^9]\,\text{GeV}^2$. 

\begin{figure}[t!]
\centering
\includegraphics[width=0.9\textwidth]{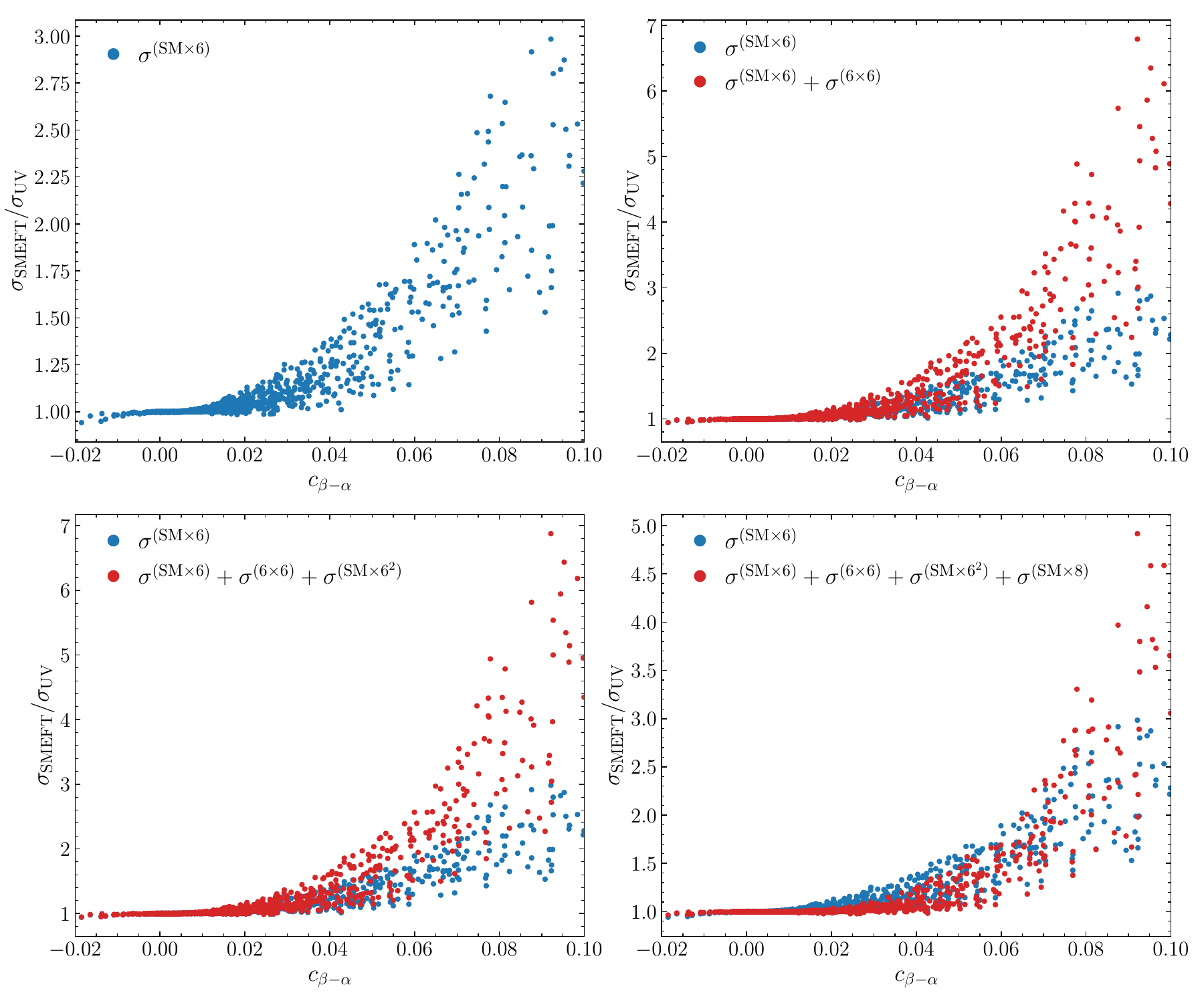}
\caption{Comparison of the SMEFT and 2HDM (UV) cross sections for our parameter scan. We compare different truncations of the SMEFT prediction. In all panels, the blue dots account only for the SM plus SM-dimension-6 interference contributions.  The red dots include, on top of this, increasingly more terms from~\cref{SMEFT_expansion}: the dimension-6 matrix element squared (upper right), the dimension-6 double-insertions (lower left) and the full dimension-8 contribution (lower right).}
\label{fig_ratios_2HDM}
\end{figure} 
\begin{figure}[!t]
\centering
\includegraphics[width=0.65\textwidth]{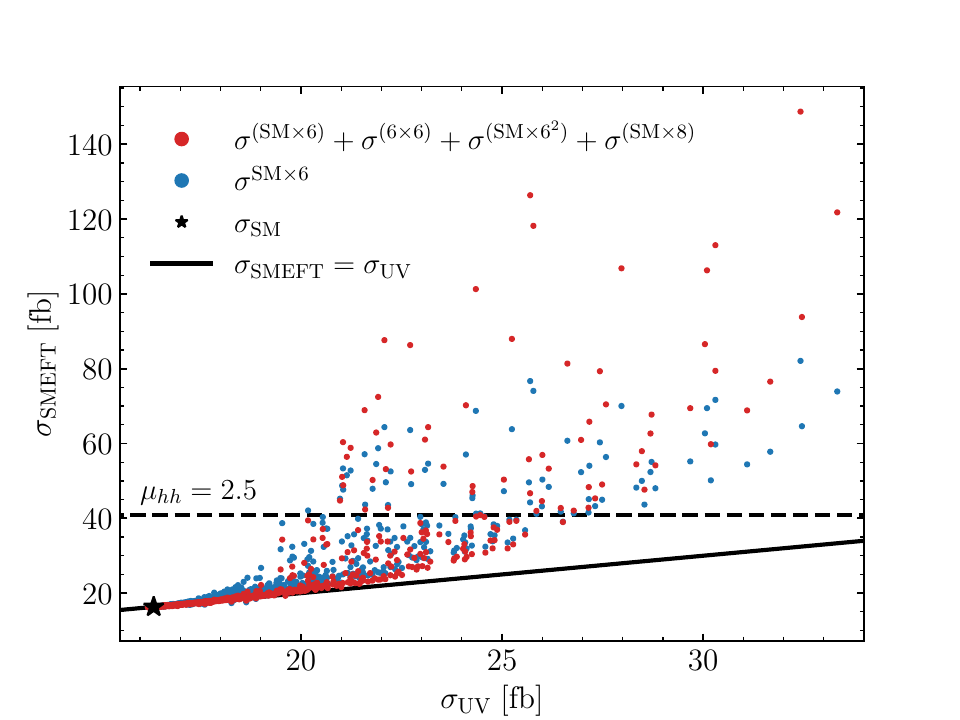}
\caption{Comparison of the total LO di-Higgs cross section of the 2HDM and the full SMEFT predictions up to order $\mathcal{O}(\Lambda^{-2})$ and $\mathcal{O}(\Lambda^{-4})$, respectively. The SM cross section is indicated with a black star and the solid black line denotes $\sigma_{\rm SMEFT} = \sigma_{\rm UV}$. The dashed black line corresponds to a signal strength of $\mu_{hh} = 2.5$, which approximately corresponds to the upper limit set by the current experimental combination for the SM~\cite{CMS:2026nuu}. While the experimental bounds generally exhibit a strong dependence on the kinematic distribution~\cite{ATLAS:2023gzn, ATLAS:2023qzf, ATLAS:2024pov}, the adopted value can give a rough indication of the points in our sample that have the potential to be excluded by current data.
}
\label{fig_SMEFT_2HDM_total_xsections}
\end{figure} 

~\Cref{fig_scan_2HDM} shows the mass scales and Wilson coefficients values obtained at the points passing all requirements.
As can be seen, the parameter scan allows for rather large values of $\Delta m_H$, questioning for a significant part of the points the assumption that most of $m_H$ comes from an explicit Lagrangian parameter rather than from EWSB~\cite{Cohen:2020xca}.
Normalised to the reference scale 1 TeV, the largest values for Wilson coefficients are obtained for $C_{H^8}$ at dimension-8, followed by $C_{H}$ at dimension-6 and $C_{t^2H^5}$ at dimension-8. 
In figure~\ref{fig_ratios_2HDM}, we display the ratio of the EFT and 2HDM cross sections for the points of our parameter scan, employing different assumptions on the SMEFT truncation and in figure~\ref{fig_SMEFT_2HDM_total_xsections} we show the total cross section for these points at full dimension 6 and full dimension 8. As already pointed out in ref.~\cite{Asiain:2026sio}, the dimension-6 SMEFT describes the UV model well for relatively small mixings $c_{\beta-\alpha}$. Conversely, for larger values of $c_{\beta-\alpha}$ an EFT description in terms of HEFT has been shown to provide results that are more compatible with the UV theory. \par
A conclusion specific to the present study is that the inclusion of contributions proportional to the product of two (different or same) dimension-6 Wilson coefficients, which enter the cross section either via double insertions or via the square of the dimension-6 amplitude has an equal or worse coverage than the interference between the SM and dimension-6 for any value of $c_{\beta-\alpha}$.\footnote{Similar model-dependent observations on the convergence of the SMEFT expansion have been made, for example, in ref.~\cite{Corbett:2024evt}.} On the other hand, including the contributions from the dimension-8 Wilson coefficients, providing a consistent description up to $\mathcal{O}(\Lambda^{-4})$, the coverage improves compared to the $\mathcal{O}(\Lambda^{-2})$ analysis for $c_{\beta-\alpha} \lesssim 0.06$. Since the prediction, which is of higher order in the EFT, does not improve the numerical result for the agreement with the result in the full UV model, this suggests that for mixing angles $c_{\beta-\alpha} \gtrsim 0.06$ the SMEFT framework breaks down and does not provide a reasonable description of the UV theory in the corresponding parametric range. However, we emphasise again that the scan led to rather large values of $\Delta m_H^2$ and the concrete validity range in $c_{\beta-\alpha}$ will depend on the allowed values of the mass splitting $\Delta m_H^2$~\cite{Asiain:2026sio}.  

\section{Conclusions} \label{sec_conclusions}
In this work, we have presented the calculation of di-Higgs production from gluon fusion in the SMEFT involving dimension-8 operators. In~\cref{sec_theo_framework}, we started by categorising the dimension-6 and dimension-8 terms that enter the calculation via modifications of the Higgs potential, of the Higgs and gluon kinetic terms and of the $m_h$, $m_t$ and $G_F$ input quantities, plus those that give a genuine contribution to the $gg\to hh$ amplitude when working up to one-loop level. Specifically, we focused on structures that preserve CP and an approximate $U(2)_q\times U(2)_u\times U(3)_d$ flavour symmetry in the quark sector, and we employed the assumption of a weakly-coupled and renormalisable UV completion. We have provided explicit expressions for the relevant phenomenological couplings in terms of Wilson coefficients in~\cref{sec_Lagrangian_after_EWSB}, as well as explicit intermediate formulas for the shifts of the Higgs boson vacuum expectation value, for the kinetic term normalisation and for the shifts of the input quantities in~\cref{sec_Higgs_sector,sec_input_scheme}, including the corrections to Fermi's constant reported in~\cref{app_GF}. 
\par
With this setup, we presented our calculation of the $gg\to hh$ amplitude in~\cref{sec_di_higgs_calculation}, reviewing the well-known form-factor decomposition and identifying the two $G^2 H^2 D^2$ operators as the counterterms required for the renormalisation at $\mathcal{O}(\Lambda^{-4})$, absorbing UV divergences that are produced in triangle diagrams containing class $\psi^2H^2D^3$ operators. We also discussed the vanishing of certain loop topologies containing a $\bar tt Gh$ contact vertex.
A novel feature of the dimension-8 two-fermion operators is the appearance of light-quark contributions, which, in contrast to the LO SM calculation, do not vanish when taking the massless-quark limit.  These operators additionally introduce a light-quark fusion channel that can be
phenomenologically relevant, as demonstrated in~\cref{app_LQ}. The $q\bar{q}\to hh$ subprocess is expected to be the leading probe for these directions, so we omitted the corresponding light-quark operators from our study of $gg\to hh$, leaving a detailed phenomenological analysis for future work.  

Our calculation identified 13 relevant directions in the dimension-6 plus dimension-8 Wilson coefficient space that affect the $gg\to hh$ amplitude. In~\cref{sec_heft_comparison}, we compared our calculation with the results obtained in the HEFT framework, highlighting the differences between the power counting in terms of canonical mass-dimension and chiral dimension in the respective approaches.  In particular, this comparison showed that the set of relevant phenomenological interactions is essentially the same in both EFTs, with the only exception being the top chromomagnetic dipole operator $\mathcal{O}_{tG}$, that is retained in the HEFT calculation but neglected in the SMEFT as a consequence of assuming a weakly-interacting UV completion. The similarity in terms of effective vertices is maintained whether the calculations are truncated at leading ($\mathcal{O}(\Lambda^{-2})$ and $N_{\rm HEFT}^{s,\mathcal{M}}=4$) or subleading ($\mathcal{O}(\Lambda^{-4})$ and $N_{\rm HEFT}^{s,\mathcal{M}}=6$) order in the EFT, provided the comparison is performed consistently at the level of amplitudes, rather than Lagrangian orders. 
We also found that, although the dimension-8 operator $\mathcal{O}^{(1)}_{G^2H^4}$ lifts the linear dimension-6 relation $\kappa_g = 2\kappa_{gg}$, a non-linear relation among $\kappa_{gg}$, $\kappa_t$ and $\kappa_{tt}$ still holds at $\mathcal{O}(\Lambda^{-4})$, see~\cref{eq_kgg8_relation}.
Overall, the main differences between the two EFTs arise from the fact that HEFT i) retains $\mathcal{O}_{tG}$, ii) treats $\kappa_{gg}$ as independent of the other couplings, iii) does not perform any truncation in $\kappa_i$ insertions (while SMEFT neglects certain multiple insertions in diagrams and treats differently the dimension-6 and -8 contributions to each $\kappa_i$), and iv) in general retains a different set of Feynman diagrams at any given EFT order, as a consequence of the chiral power counting.

In the phenomenological analysis of~\cref{sec_pheno}, we began by discussing the theoretical bounds on a subset of relevant coefficients arising from positivity. We then investigated the kinematical distributions induced by the various coefficients, concentrating in particular on double-differential distributions in the invariant mass and in the scattering angle of the outgoing Higgs bosons in the COM frame. We qualitatively assessed the form of shape distortions compared to the SM for the invariant mass and double-differential spectra, concluding that angular information can be particularly significant for some of the dimension-8 degrees of freedom, as these non-trivial angular shapes appear for the first time at dimension-8.  

Based on these distributions we derived projected, HL-LHC sensitivities in the space of Wilson coefficients, assuming the measurement of single- and double-differential, normalised distributions and simplistic reconstruction efficiencies. These were used to obtain projected one- and two-dimensional constraints on the coefficients, highlighting correlations and the impact of energy growth and angular information in the dimension-8 sector. 
In addition, we investigated the interplay between di-Higgs production and future single-Higgs and EWPO on the expected bounds for those pairs of dimension-6 and dimension-8 coefficients that enter the multiplicative single-Higgs and double-Higgs modifiers. We found that the sensitivity to dimension-8 effects is significantly modified when one assumes that di-Higgs data will be combined with a suite of more precisely measured single-Higgs data and EWPO.

Finally, we focused on the dimension-6 $C_H$ coefficient associated with modifications of the Higgs self-couplings. We quantified the robustness of the global sensitivity to $C_H$ by profiling over the dimension-6 and dimension-8 degrees of freedom in our analysis of multi-differential di-Higgs data. While the global sensitivity is diluted by roughly one order of magnitude compared to the individual bound, the angular observable was shown to provide significant complementary information that helps to disentangle dimension-8 effects from $C_H$, and that combining with single-Higgs and EWPO will also be essential to additionally constrain the space. However, a more definitive statement would require a full global fit that captures multiple observables, as well as more realistic background treatment and uncertainty assumptions. To conclude the phenomenological analysis, we briefly discussed potential alternative probes of the dimension-8 parameter space through higher-point contact interactions induced by the associated operators.\par

Lastly, we discussed different truncation prescriptions for the SMEFT series using the 2HDM as a specific UV completion. At tree-level, the matching in the decoupling limit generates six of the Wilson coefficients that enter di-Higgs production.  We performed a parameter scan over the UV parameters, using theoretical and recent experimental constraints to discuss the SMEFT coverage of the full UV cross section for the various truncations. In particular, we concluded that in this specific case, partial $\mathcal{O}(\Lambda^{-4})$ contributions provide a worse description than the $\mathcal{O}(\Lambda^{-2})$ terms. When going to the full $\mathcal{O}(\Lambda^{-4})$ however, for the employed matching assumptions we find improved results if $c_{\beta-\alpha} \lesssim 0.06$, which approximately corresponds to the regime of validity of the SMEFT expansion.

\acknowledgments
Our calculations made use of the \texttt{Mathematica} packages \texttt{FeynRules}~\cite{Alloul:2013bka}, \texttt{FeynArts}~\cite{Hahn:2000kx}, \texttt{FeynCalc}~\cite{Mertig:1990an, Shtabovenko:2016sxi, Shtabovenko:2020gxv}, and \texttt{FeynHelpers}~\cite{Shtabovenko:2016whf}. The shown Feynman diagrams have been created with \texttt{FeynGame}~\cite{Harlander:2020cyh, Harlander:2024qbn}. CloudVeneto is acknowledged for the use of computing and storage facilities. \par
KS would like to thank Luigi Bresciani and Xu Li for useful discussions on positivity bounds. Furthermore, KS is indebted to Lukas Born for help with \texttt{Matchete}~\cite{Fuentes-Martin:2022jrf} and Álvaro Díaz Carmona for correspondence regarding ref.~\cite{DasBakshi:2022mwk}. KS thanks the University of Southampton for hospitality during the completion of substantial parts of this work. \par
We acknowledge support by the COST Action COMETA CA22130, particularly through a Short-Term Scientific Mission. The work of RG is supported by a STARS@UniPD grant under the acronym ``HiggsPairs'' and in part by the Italian MUR Departments of Excellence grant 2023-2027 ``Quantum Frontiers''.  KM is supported by the UK STFC-funded Ernest Rutherford Fellowship Grant~ST/X004155/1 and the Particle Physics Theory Consolidated Grant~ST/C004240/1. IB is partially supported by SNF through the PRIMA grant no. 201508.

\appendix

\section{Full expressions of relevant effective couplings} \label{sec_Lagrangian_after_EWSB}
\newcommand{\de}{\partial}
In this appendix we report complete expressions for the phenomenological couplings relevant to the calculation of $gg\to hh$ up to one-loop in QCD. 
These results are obtained after performing all the redefinitions required to obtain physical predictions and adopting $\{G_F, m_h,m_t\}$ as input parameters.  
Specifically, we use: (i) the redefinitions of the $h$ and $G_\mu^A$ fields to make their kinetic terms canonical, given in~\cref{eq_Higgs_field_redef,eq.G_normalization}; (ii) the associated redefinition of the strong coupling constant in~\cref{eq.gs_redef}; 
(iii) the definition of the top Yukawa coupling $y_t$ in~\cref{eq_yt_redef};
(iv) the definition of the vacuum expectation value via $G_F$ in~\cref{eq_vTsqu}; (v) the definition of the Higgs mass and of the Higgs self-coupling $\lambda$ in~\cref{eq_Higgs_mass,eq_lambda_redef}.

\noindent
Using  the shorthand notation $\hat v^2 = 1/(\sqrt2 G_F)$ introduced in~\cref{eq_vhat} and omitting  for brevity the $[]^{33}$ flavour indices on fermionic operators,
the resulting effective Lagrangian in unitary gauge is
\begin{equation}
\label{eq.L8_relevant_terms}
\begin{aligned}
\mathcal{L}_{\rm SMEFT}\supset&\,
-\frac{1}{4}G_{\mu\nu}^A G^{A\mu\nu} + \frac{1}{2}\de_\mu h\de^\mu h  - \frac{m_h^2}{2}h^2 + \bar t i \slashed{\de} t + g_s (\bar t \gamma^\mu T^A t) G^A_\mu
\\
&+
\frac{\alpha_s}{4 \pi} \, G_{\mu\nu}^A G^{A\mu\nu}\left[\kappa_g \frac{h}{\hat v} + \kappa_{gg} \frac{h^2}{\hat v^2}\right]
- m_t\, \bar t t\,\left[1+\kappa_t \frac{h}{\hat v} + \kappa_{tt}\frac{h^2}{\hat v^2}\right]
-\kappa_\lambda\, \frac{m_h^2}{2\hat v} h^3
\\
& + \frac{C_{G^2H^2D^2}^{(2)}}{2\Lambda^4}\frac{\alpha_s}{4 \pi} G_{\mu\nu}^A G^{A\mu\nu} \de_\rho h\de^\rho h
+ \frac{C_{G^2H^2D^2}^{(1)}}{2\Lambda^4}\frac{\alpha_s}{4 \pi} G_{\mu\rho}^A G_\nu^{A\rho} \de^\mu h \de^\nu h
\\
& + \frac{y_t}{4\pi} \frac{b_D}{\Lambda} (\bar tt) \frac{\de_\mu h \de^\mu h}{\hat v^2}
\\
& + \left\{ \frac{1}{\Lambda^2} i (\bar t_L \gamma^\mu \partial^\nu t_L- i g_s\bar t_L \gamma^\mu T^A t_L G^{A\nu} ) \frac{\de_\mu\de_\nu h}{\hat v} \left[a_L+b_L\frac{h}{\hat v}\right] 
+ {\rm h.c.}\right\}
\\
& + \left\{ \frac{1}{\Lambda^2} i (\bar t_R \gamma^\mu \partial^\nu t_R- i g_s\bar t_R \gamma^\mu T^A t_R G^{A\nu} )\frac{\de_\mu\de_\nu h}{\hat v} \left[a_R+b_R\frac{h}{\hat v}\right] 
+ {\rm h.c.}\right\}
\\
& + \frac{C_{q^2GH^2D}^{(1)}-C_{q^2GH^2D}^{(5)}}{\Lambda^4} \hat v (\bar t_L \gamma^\mu T^A t_L) G^A_{\mu\nu} \de^\nu h \left[1+\frac{h}{\hat v}\right]
\\
&
- \frac{C_{u^2GH^2D}^{(1)}}{\Lambda^4} \hat v (\bar t_R \gamma^\mu T^A t_R) G^A_{\mu\nu} \de^\nu h \left[1+\frac{h}{\hat v}\right]
\,,
\end{aligned}
\end{equation}
which extends the traditional $\kappa$-framework with additional Lorentz structures that are genuinely induced by dimension-8 operators in the Murphy basis~\cite{Murphy:2020rsh}. 
The parameters $\kappa_i, a_i, b_i$ can be expressed as a function of the SMEFT Wilson coefficients as
\begin{align}
\label{eq:kappa_g}
\kappa_g =&\,
\frac{\hat v^2}{\Lambda^2}\, C_{HG} +\frac{\hat v^4}{\Lambda^4} \bigg[\frac{1}{2}C_{HG}\left(\Delta G_F^{(6)} + 2\Delta_h^{(6)}\right) + C_{G^2H^4}^{(1)} \bigg] \, ,
\\[2mm]
\label{eq:kappa_gg}
\kappa_{gg} =&\,  \frac{\hat v^2}{\Lambda^2}\, \frac{C_{HG}}{2}
 +\frac{\hat v^4}{\Lambda^4} \bigg[ 2 C_{HG} \Delta_h^{(6)} + \frac{3C_{G^2H^4}^{(1)}}{2} \bigg] \, ,
\end{align}
\begin{align}
\label{eq:kappa_t}
\kappa_t =&\, 1 -\frac{\hat v^2}{\Lambda^2}\bigg[ \frac{C_{tH}}{\sqrt2}\frac{\hat v}{m_t} + \frac{\Delta G_F^{(6)}}{2}-\Delta_h^{(6)}\bigg]
 - \frac{\hat v^4}{\Lambda^4}\bigg[
 \frac{C_{tH}}{\sqrt{2}}\frac{\hat v}{m_t}\left(\Delta G_F^{(6)}+\Delta_h^{(6)}\right)
 \\
 &-\frac{\Delta G_F^{(6)}\Delta_h^{(6)}}{2} + \frac{(\Delta G_F^{(6)})^2}{8} - 
\frac{3}{2}  (\Delta_h^{(6)})^2
+ \frac{C_{t^2H^5}}{\sqrt2}\frac{\hat v}{m_t}+\frac{\Delta G_F^{(8)}}{2}+\frac{C_{H^6}^{(+)}}{8}
\bigg] \, ,
\nonumber
\\[2mm]
\label{eq:kappa_tt}
\kappa_{tt} =&\, \frac{\hat v^2}{\Lambda^2}\bigg[
- \frac{3C_{tH}}{2\sqrt2}\frac{\hat v}{m_t} + \Delta_h^{(6)}\bigg]
+\frac{\hat v^4}{\Lambda^4}\bigg[
- \frac{C_{tH}}{4\sqrt2}\frac{\hat v}{m_t}\left(3\Delta G_F^{(6)}+16 \Delta_h^{(6)}\right) + 4(\Delta_h^{(6)})^2
\\
&
- \frac{5C_{t^2H^5}}{2\sqrt2}\frac{\hat v}{m_t} -\frac{ C_{H^6}^{(+)}}{4}\bigg] \, ,
\nonumber
\\[2mm]
\label{eq:kappa_lambda}
\kappa_\lambda =&\, 
1 -\frac{\hat v^2}{\Lambda^2}\bigg[
 2C_H \frac{\hat v^2}{m_h^2}+\frac{\Delta G_F^{(6)}}{2} - 3 \Delta_h^{(6)}\bigg]
 -\frac{\hat v^4}{\Lambda^4}\bigg[
 3 C_H\frac{\hat v^2}{m_h^2}\left(\Delta G_F^{(6)}+2\Delta_h^{(6)}\right)
 \\
 &-\frac{3}{2}\Delta G_F^{(6)}\Delta_h^{(6)}
 +\frac{(\Delta G_F^{(6)})^2}{8}
 -\frac{15}{2}(\Delta_h^{(6)})^2
 +\frac{\Delta G_F^{(8)}}{2}
 + \frac{5}{8}C_{H^6}^{(+)} + 4C_{H^8}\frac{\hat v^2}{m_h^2}
 \bigg]\,,
 \nonumber
\\
\label{eq:bD}
b_D  &= \frac{4\pi}{y_t} \frac{\hat v^3}{\Lambda^3} \frac{C_{quH^3D^2}^{(1)}-C_{quH^3D^2}^{(2)}+C_{quH^3D^2}^{(5)}}{2\sqrt{2}}\,,
\\    
\label{eq:bL}
a_L=b_L &= \frac{\hat v^2}{\Lambda^2}\frac{C_{q^2H^2D^3}^{(1)}+C_{q^2H^2D^3}^{(2)}-C_{q^2H^2D^3}^{(3)}-C_{q^2H^2D^3}^{(4)}}{2}\,,
\\
a_R = b_R &= \frac{\hat v^2}{\Lambda^2}
\frac{C_{u^2H^2D^3}^{(1)}+C_{u^2H^2D^3}^{(2)}}{2}\,,
\label{eq:bR}
\end{align}
where $C_{H^6}^{(+)}$ was defined in~\cref{eq_cH6plus}.

\subsection{Comparison to the HEFT Lagrangian}\label{app.L_HEFT_comparison}
Being written in the broken EW phase, the Lagrangian in~\cref{eq.L8_relevant_terms} allows for a direct comparison to the HEFT case.
For concreteness, we consider the HEFT interactions relevant to the $gg\to hh$ calculation in refs.~\cite{Brivio:2025sib,Schmid:2026phd}, which builds upon the operator bases in refs.~\cite{Sun:2022ssa,Sun:2022snw}:
\begin{equation}
\begin{aligned}
\mathcal{L}_{\rm HEFT}\supset&\,
-\frac{1}{4}G_{\mu\nu}^A G^{A\mu\nu} + \frac{1}{2}\de_\mu h\de^\mu h 
- \frac{m_h^2}{2}h^2
+ \bar t i \slashed{\de} t + g_s (\bar t \gamma^\mu T^A t) G^A_\mu 
- m_t \,\bar t  t\,\left[1+\kappa_t \frac{h}{\hat v} + \kappa_{tt}\frac{h^2}{\hat v^2}\right]
\\
&
+\frac{\alpha_s}{4 \pi} \, G_{\mu\nu}^A G^{A\mu\nu}\left[\kappa_g \frac{h}{\hat v} + \kappa_{gg} \frac{h^2}{\hat v^2}\right]
-\kappa_\lambda\, \frac{m_h^2}{2\hat v} h^3
\\
& + {\frac{g_s^2}{16\pi^2} \frac{b_g^{(1)}}{\Lambda^2} (D^\mu G^{A\nu\rho}D_\mu G^A_{\nu\rho}) \frac{h^2}{\hat v^2}
+
 \frac{g_s^2}{16\pi^2} \frac{b_g^{(2)}}{\Lambda^2} G^{A\mu\nu} G^{A\rho}_\mu \frac{h\de_\nu\de_\rho h}{\hat v^2}}
\\
& 
+
\bigg\{
\frac{y_t}{4\pi} \frac{b_D}{\Lambda} (\bar Q_L\mathbf{U} Q_R) \frac{\de_\mu h \de^\mu h}{\hat v^2}
\\
&
+\frac{b_L}{\Lambda^2} i (\bar Q_L \gamma^\mu D^\nu Q_L) \frac{h\de_\mu\de_\nu h}{\hat v^2} 
+ 
\frac{b_R}{\Lambda^2} i (\bar Q_R \gamma^\mu D^\nu Q_R) \frac{h \de_\mu\de_\nu h}{\hat v^2} 
\\
& +
\frac{a_L'}{\Lambda^2} g_s (D^\mu \bar Q_L \gamma^\nu T^A Q_L) G_{\mu\nu}^A \frac{h}{\hat v} 
+
\frac{a_R'}{\Lambda^2} g_s (D^\mu \bar Q_R \gamma^\nu T^A Q_R) G_{\mu\nu}^A \frac{h}{\hat v} 
\\
&
+\frac{y_t}{4\pi} \frac{1}{\Lambda} g_s\bar Q_L \sigma^{\mu\nu}T^A \mathbf{U}Q_R G^A_{\mu\nu}\left[d_c + a_c \frac{h}{\hat v}+ b_c \frac{h^2}{\hat v^2}\right]
+ {\rm h.c.}
\bigg\}\,,
\label{eq.LHEFT}
\end{aligned}
\end{equation}
where, for the sake of a simpler notation, we singled out the top quark in the SM-like interactions in the first line, while leaving the full quark doublets in the higher order terms.
Here $Q_L, Q_R$ represent third-generation fermions only and it is understood that the contributions from the bottom quark and from EW bosons are neglected.\footnote{As we neglect the $b$ quark, we omit for brevity additional two-fermion operators containing the custodial-violating spurion  $\mathbf{T} = \mathbf{U}\tau^3\mathbf{U}^\dag$ in the fermionic current, such as $(\bar Q_L \gamma^\mu \mathbf{T}D^\nu Q_L) h\de_\nu\de_\mu h$ and similar. Their contributions to top interactions are degenerate with those from the operators listed here, and they can be easily restored if desired. }

For a proper comparison of the Lagrangians in~\cref{eq.L8_relevant_terms,eq.LHEFT}, the following considerations are in order:
\begin{enumerate}
\item the operators shown are those relevant for the calculation of $\mathcal{O}(\Lambda^{-4})$ SMEFT corrections to $gg\to hh $ up to one QCD loop, and of HEFT corrections up to $N_{\rm HEFT}^{s,\mathcal{M}}\leq 6$, that is: two-loop diagrams with SM-like ($N_\chi=0$) operators, one-loop diagrams with one $N_\chi=2$ operator insertion, and tree-level diagrams with one $N_\chi=4$  or two $N_\chi=2$  operator insertions. The $N_\chi$ of each operator is reported in~\cref{operators_di_higgs_heft} and the full list of diagram classes in~\cref{tab_SMEFT_HEFT_orders}.

Combined with the assumption of a weakly-coupled, perturbative UV completion, this implies that the dimension-6 and dimension-8 chromomagnetic dipole operators, which are loop-generated, are neglected in the SMEFT case but retained in the HEFT one. This occurs because in both cases these operators start contributing at order $(g_s/4\pi)^4$, which is dropped in the former calculation but retained in the latter, giving $N_{\rm HEFT}^{s,\mathcal{M}}=6$.
This is the reason why the HEFT parameters $d_c,\,a_c,\,b_c$ do not have an equivalent in~\cref{eq.L8_relevant_terms}.

\item The Murphy basis (for SMEFT) and the NNLO Sun basis (for HEFT) choose different structures for the operators of classes $X^2H^2D^2$ and $\psi^2 XH^2D$.

As a consequence, the parameters $C_{G^2H^2D^2}^{(1),(2)}$ and $b_g^{(1),(2)}$ do not map onto each other one-to-one, and the same is true for $C_{q^2GH^2D}^{(1),(5)},C_{u^2GH^2D}^{(1)}$ vs $a_L', a_R'$.

The exact operator relations can be derived using integration by parts, Bianchi identities and equations of motion. 
After performing these operations, the dimension-8 SMEFT operators $\mathcal{O}_{G^2H^2D^2}^{(1),(2)}$ contribute to $\kappa_{gg}$ and $ b_{g}^{(1),(2)}$ of~\cref{eq.LHEFT}, plus other operators that do not affect $gg\to hh$ at the order considered. The operators $\mathcal{O}_{q^2 GH^2D}^{(1),(5)}$ and $\mathcal{O}_{u^2GH^2D}^{(1)}$ contribute to $a_L'$ and $a_R'$ respectively plus, again, operators that do not enter our $gg\to hh$ calculation. The latter include, in particular, the operators analogous to $a_{L,R}'$, but with \emph{two} powers of the Higgs field: although they induce $\bar tt GGh(h)$ contact vertices, when included in an on-shell $gg\to hh$ amplitude at one-loop, their contribution vanishes. The explicit contributions to the relevant HEFT parameters are
\begin{align}
 \Delta \kappa_{gg} &= \lambda \frac{\hat v^4}{\Lambda^4} C_{G^2H^2D^2}^{(2)}\,,
 \\
 \label{eq:Dbg1}
 \Delta b_{g}^{(1)} &= \frac{\hat v^2}{\Lambda^2}\left(\frac{1}{2}C_{G^2H^2D^2}^{(2)} - \frac{1}{8}C_{G^2H^2D^2}^{(1)}\right)\,,
 \\
 \label{eq:Dbg2}
 \Delta b_{g}^{(2)} &=  - \frac{1}{2}\frac{\hat v^2}{\Lambda^2}C_{G^2H^2D^2}^{(1)}\,,
\\
 \label{eq:DaL1}
 \Delta a_L' &=  \frac{1}{g_s}\frac{\hat v^2}{\Lambda^2} \left(C_{q^2GH^2D}^{(1)} - C_{q^2GH^2D}^{(5)}\right) \, ,
 \\
 \label{eq.DaR1}
  \Delta a_R' &= - \frac{1}{g_s}\frac{\hat v^2}{\Lambda^2} C_{u^2GH^2D}^{(1)} \, ,
\end{align}
where the notation $\Delta x$ indicates that, when mapping the dimension-8 SMEFT Lagrangian onto the HEFT one, the parameter $x$ defined in~\cref{eq.LHEFT} will receive a contribution $\Delta x$ from these particular dimension-8 operators that should be added on top of the contributions proportional to other SM(EFT) parameters. For instance, in the case of $\kappa_{gg}$, $\Delta \kappa_{gg}$ should be added to~\cref{eq:kappa_gg}.

\item 
In the HEFT basis of ref.~\cite{Sun:2022snw}, the couplings proportional to $a_L, a_R$ in~\cref{eq.L8_relevant_terms} are removed via integration by parts and equations of motion. They are effectively traded for a linear combination of $a_{L,R}', b_D$, plus four-quark operators and operators including EW gauge bosons, which do not enter $gg\to hh$. As a consequence of this operation:
\begin{align}
\label{eq:DaL1_q}
 \Delta a_L' &=  -2 a_L\,,
 &
 \Delta a_R' &=  -2 a_R\,,
 &
 \Delta b_D &= - 2\sqrt2 \pi \frac{\hat v}{\Lambda}(a_L+a_R) \kappa_t\,,
\end{align}
where, truncating at $\mathcal{O}(\Lambda^{-4})$, one can take $\kappa_t=1$ in the last equation.

\end{enumerate}
In all the remaining cases, it is possible to derive a direct correspondence between the SMEFT and HEFT parameters, which is given by eqs.~\eqref{eq:kappa_g}--\eqref{eq:bR}.

\section{Explicit expression of \texorpdfstring{$\Delta G_F$}{Delta GF}}\label{app_GF}
In this appendix, we derive explicit expressions for the SMEFT corrections to the Fermi constant $\Delta G_F^{(6)},\,\Delta G_F^{(8)}$ defined in eq.~\eqref{eq_Fermis_constant}, as a function of Wilson coefficients in the Warsaw and Murphy bases.
The expression for $\Delta G_F^{(6)}$ is well known, see {\it e.g.} refs.~\cite{Alonso:2013hga,Brivio:2017bnu}. The expression for $\Delta G_F^{(8)}$ has been (partially) computed in refs.~\cite{
Hays:2020scx,Dawson:2022cmu,Ellis:2023zim,Moritz:2026raw,Hourtz:2026ijm}. We repeat the calculation independently, finding agreement with previous results.

\begin{table}[t!]
\centering
\renewcommand{\arraystretch}{1.5}
\begin{adjustbox}{max width=\linewidth}
\begin{tabular}{@{}c@{\hspace{0.5cm}}c@{}}
\begin{tabular}[t]{|c|c|}
\hline
$[\mathcal{O}_{H l}^{(1)}]^{pr}$  & $(H^{\dagger} i \overleftrightarrow{D}_{\mu} H)(\bar{l}_{p} \gamma^{\mu} l_{r})$ \\
$[\mathcal{O}_{H l}^{(3)}]^{pr}$  & $(H^{\dagger} i \overleftrightarrow{D}_{\mu}^I H)(\bar{l}_{p} \sigma^I \gamma^{\mu} l_{r})$ \\
$[\mathcal{O}_{He}]^{pr}$ & $(H^{\dagger} i \overleftrightarrow{D}_{\mu} H)(\bar{e}_{p}  \gamma^{\mu} e_{r})$ \\
$[\mathcal{O}_{l l}]^{prst}$  & $(\bar{l}_{p} \gamma_{\mu} l_{r})(\bar{l}_{s} \gamma^{\mu} l_{t})$ \\
$[\mathcal{O}_{l e}]^{prst}$  & $(\bar{l}_{p} \gamma_{\mu} l_{r})(\bar{e}_{s} \gamma^{\mu} e_{t})$ \\ 
\hline
\end{tabular}
&
\begin{tabular}[t]{|c|c|}
\hline
$[\mathcal{O}_{l^2 H^4 D}^{(2)}]^{pr}$  & $i (\bar{l}_{p} \gamma^{\mu} \sigma^I l_{r}) [(H^{\dagger} \overleftrightarrow{D}_{\mu}^I H)(H^{\dagger} H)+(H^{\dagger} \overleftrightarrow{D}_{\mu} H)(H^{\dagger} \sigma^I H) ] $ \\
$[\mathcal{O}_{l^2 H^4 D}^{(4)}]^{pr}$  & $\epsilon^{IJK} (\bar{l}_{p} \gamma^{\mu} \sigma^I l_{r}) (H^{\dagger} \sigma^J H) D_{\mu}(H^{\dagger} \sigma^K H)$ \\
$[\mathcal{O}_{l^4 H^2}^{(1)}]^{prst}$  & $(\bar{l}_{p} \gamma^{\mu} l_{r}) (\bar{l}_{s} \gamma_{\mu} l_{t}) (H^{\dagger} H)$ \\
$\mathcal{O}_{H^6}^{(1)}$ &  $(H^{\dag} H)^2 (D_{\mu}H^{\dag} D^{\mu} H)$ \\ 
$\mathcal{O}_{H^6}^{(2)}$ & $(H^{\dag} H) (H^{\dag} \tau^{I} H)  (D_{\mu}H^{\dag} \tau^{I} D^{\mu} H)$ \\
\hline
\end{tabular}
\\
\end{tabular}
\end{adjustbox}
\caption{CP-conserving dimension-6 and dimension-8 operators entering the muon decay amplitude \mbox{$\mathcal{M}(\mu\to e \bar{\nu}_p \nu_r)$}. For the dimension-8 operators it is sufficient to consider left-handed leptons as they enter through interference with the SM amplitude.}
\label{tab_ops_muon_decay}
\end{table}

Fermi's constant is extracted from a measurement of the muon lifetime $\tau_\mu$, whose most precise determination is currently provided by the MuLan collaboration \cite{MuLan:2007qkz, MuLan:2010shf, MuLan:2012sih}. 
In the SM, the relation between $\tau_\mu$ and $G_F$ can be written as~\cite{Sirlin:1980nh,MuLan:2012sih,ParticleDataGroup:2026mpi}
\begin{align}
\label{eq_taumu_GF}
\frac{1}{\tau_\mu} &= \frac{G_F^2 m_\mu^5}{192\pi^3}\left[1+\frac{3}{5}\frac{m_\mu^2}{m_W^2}+\Delta q\right]
+\mathcal{O}(m_\mu^4/m_W^4) \, ,
\end{align}
where $\Delta q$ accounts for QED corrections as well as for corrections proportional to $m_e/m_\mu$. 
This relation can be obtained by expanding the full SM result to quadratic order in $m_\mu/m_W$ 
or, more conveniently, by computing the muon decay directly in the low-energy EFT (LEFT)~\cite{Jenkins:2017jig} matched to the SM. In the latter case, the leading contribution arises from the usual dimension-6 contact interaction
\begin{equation}
\mathcal{O}_{\rm LEFT}^{(6)} = - 2\sqrt 2G_F \, (\bar \nu_\mu \gamma^\mu P_L \mu)(\bar e\gamma_\mu P_L\nu_e)\,,
\end{equation}
while the subleading correction in $m_\mu^2/m_W^2$ stems from the dimension-8 operator\footnote{$\mathcal{O}_{\rm LEFT}^{(6)}$ and $\mathcal{O}_{\rm LEFT}^{(8)}$ arise from the $g_{\mu\nu}$ term in the $W$ propagator. The $(\de_\mu\de_\nu/m_W^2)$ term gives rise to a different dimension-8 LEFT operator $(2\sqrt{2}G_F/m_W^2)(\bar\nu\gamma^\mu P_L \mu)D_\mu D_\nu(\bar e\gamma^\nu P_L \nu_e)$, which can be traded for  $-2\sqrt{2}G_F(m_em_\mu/m_W^2) (\bar\nu P_R\mu)(\bar eP_L \nu_e)$ via integration by parts and equations of motion, and therefore carries an additional suppression by the electron mass. } 
\begin{equation}
\mathcal{O}_{\rm LEFT}^{(8)} = \frac{2\sqrt2 G_F}{m_W^2}  \, (\bar \nu_\mu \gamma^\mu P_L \mu)\square(\bar e\gamma_\mu P_L\nu_e)\,.
\end{equation}
In general, a calculation of $\Gamma_\mu$ in the SMEFT should account for all dimension-6 and dimension-8 SMEFT contributions to $\mathcal{O}_{\rm LEFT}^{(6)}$, $\mathcal{O}_{\rm LEFT}^{(8)}$ and potentially to other LEFT interactions inducing $(m_e/m_\mu)$ corrections.

In our calculation we choose to compute only the leading order, i.e.~we restrict ourselves to tree-level diagrams and we neglect both $(m_e/m_\mu)$ and $(m_\mu^2/m_W^2)$ corrections, which allows us to minimise the number of relevant SMEFT operators. Note that the most numerically relevant corrections  would be those linear in $m_e/m_\mu\simeq 4.8\times 10^{-3}$, as corrections in $m_\mu/m_W\simeq 1.3\times 10^{-3}$ enter at least quadratically.
We also neglect CP-violating operators by considering only real Wilson coefficients, and we assume exactly massless neutrinos with no lepton flavour mixing: $U_{\rm PMNS}=\mathbbm{1}$.
Since neither the flavour of the final state neutrinos nor the polarisation of the charged leptons is measured, several diagrams still need to be accounted for: the total squared matrix element is given by 
\renewcommand{\Re}{{\rm Re}}
\begin{align}
 |\mathcal{M}|^2&=
 |\mathcal{M}_{12}^{\rm SM}+\mathcal{M}^{(6)}_{12}|^2 +2\Re \left(\mathcal{M}^{\rm SM}_{12}\mathcal{M}^{(6^2)\dag}_{12}\right) 
 +2\Re \left(\mathcal{M}^{\rm SM}_{12}\mathcal{M}^{(8)\dag}_{12} \right)
 \nonumber\\
 &\quad
 +\sum_{\substack{p,r=1\\ pr\neq 12}}^3 |\mathcal{M}^{(6)}_{pr}|^2  + \mathcal{O}(\Lambda^{-6})
\end{align}
where $\mathcal{M}_{pr}^{\rm SM}$ is the SM amplitude for $\mu^-\to e^-\bar\nu_p\nu_r$, while $\mathcal{M}_{pr}^{(6)}, \mathcal{M}_{pr}^{(6^2)},\mathcal{M}_{pr}^{(8)}$ are respectively the amplitudes with one dimension-6 insertion, two dimension-6 insertions and one dimension-8 insertion, for the same process.
The relevant operators entering these amplitudes are listed in~\cref{tab_ops_muon_decay}. 
Their Wilson coefficients respect the following symmetry properties:
\begin{equation}
\begin{aligned}
[C_i]^{pr} &= [C_i]^{rp} && \text{for } C_i =C_{He},\, C_{Hl}^{(1),(3)}
,\, C_{l^2H^4D}^{(2),(4)}\,, \\
  [C_i]^{prst} &= [C_i]^{stpr}  =[C_i]^{rpts} = [C_i]^{tsrp} &&\text{for }C_i = C_{ll},\, C_{l^4H^2}^{(1)}\,,  
\\
  [C_{le}]^{prst} &= [C_{le}]^{rpts}  \,,
\end{aligned}
\end{equation}
where we assumed the Wilson coefficients to be real.

With the same assumptions, the individual matrix elements depend on the following linear combinations of parameters:
\begin{align}
2\Re\mathcal{M}_{12}\mathcal{M}_{12}^{(6)\dag} &\sim [C_{Hl}^{(3)}]^{11} +[C_{Hl}^{(3)}]^{22}-[C_{ll}]^{1221} \, ,
\\[2ex]
|\mathcal{M}_{12}^{(6)}|^2 +2\Re\mathcal{M}_{12}\mathcal{M}_{12}^{(6)^2\dag}&\sim ([C_{Hl}^{(3)}]^{11} +[C_{Hl}^{(3)}]^{22}-[C_{ll}]^{1221})^2+\frac{1}{4}\left([C_{le}]^{1221}\right)^2
\nonumber\\
&\quad
+\left([C_{Hl}^{(1)}]^{12}\right)^2
-\left([C_{Hl}^{(3)}]^{12}\right)^2
+2[C_{Hl}^{(3)}]^{11} [C_{Hl}^{(3)}]^{22} \, ,
\\[2ex]
|\mathcal{M}_{pr\neq 12}^{(6)}|^2 
&\sim
\frac{1}{4}\left([C_{le}]^{pr12}\right)^2+\left([C_{ll}]^{12rp}\right)^2 
\\\nonumber
&\quad
+\frac{1}{4}\delta_{pr} \left[\left([C_{He}]^{12}\right)^2+\left([C_{Hl}^{(1)+(3)}]^{12}\right)^2\right]
\\\nonumber
&\quad
+\delta_{pr}\left[\frac{1}{2}[C_{le}]^{pr12} [C_{He}]^{12} + [C_{ll}]^{12rp} [C_{Hl}^{(1)+(3)}]^{12}\right]
\\\nonumber
&\quad
+\delta_{p1}\left[\left([C_{Hl}^{(3)}]^{r2}\right)^2-2[C_{ll}]^{12r1}[C_{Hl}^{{(3)}}]^{r2}\right]
\\\nonumber
&\quad
+\delta_{r2}\left[\left([C_{Hl}^{(3)}]^{p1}\right)^2-2[C_{ll}]^{122p}[C_{Hl}^{{(3)}}]^{p1}\right]
\\\nonumber
&\quad
-\delta_{pr}
[C_{Hl}^{(1)+(3)}]^{12}\left(\delta_{p1}[C_{Hl}^{(3)}]^{r2}+\delta_{r2}[C_{Hl}^{(3)}]^{p1}\right) \, ,
\\[2ex]
2\Re\mathcal{M}_{12}\mathcal{M}_{12}^{(8)\dag} &\sim 
[C_{l^2H^4D}^{(2)+(4)}]^{11} + [C_{l^2H^4D}^{(2)+(4)}]^{22} 
-[C_{l^4H^2}^{(1)}]^{1221}-\frac{C_{H^6}^{(1)}-C_{H^6}^{(2)}}{2}\, ,
\end{align}
where $C_{Hl}^{(1)+(3)} = C_{Hl}^{(1)} + C_{Hl}^{(3)}$, $C_{l^2H^4D}^{(2)+(4)}=C_{l^2H^4D}^{(2)}+C_{l^2H^4D}^{(4)}$ and the contribution proportional to $(C_{H^6}^{(1)} - C_{H^6}^{(2)})$ in the last line is due to those dimension-8 operators shifting the $W$ mass as~\cite{Ellis:2023zim, Hays:2018zze}
\begin{align}
    m_W^2 = \frac{g^2 v_T^2}{4} \left[1 + \frac{v_T^4}{\Lambda^4} \left(\frac{C_{H^6}^{(1)}}{4} - \frac{C_{H^6}^{(2)}}{4}\right) \right] \, .
\end{align}
Introducing the Mandelstam variables
\begin{align}
    s &= (p_{\mu} - p_e)^2 \, ,
    &
    t &= (p_{\mu} - p_{\bar{\nu}})^2 \, , 
    & 
    u &= (p_{\mu} - p_{\nu})^2 = m_\mu^2-s-t \, ,
\end{align}
and neglecting the electron mass, the muon decay width can be computed as~\cite{ParticleDataGroup:2016lqr, Gonzalez-Solis:2018xnw}
\begin{align}
    \Gamma_{\mu} = \frac{1}{512 \pi^3 m_{\mu}^3} \int_0^{m_\mu^2} ds \int_{0}^{m_\mu^2-s} dt\, |\mathcal{M}|^2 \,.
\end{align}
Expanding the result to leading order in $(m_\mu^2,s,t)/m_W^2\ll1$ yields
\begin{align}
    \Gamma_{\mu} = \frac{m_{\mu}^5}{384 \pi^3 v_T^4} \left[1 + \frac{v_T^2}{\Lambda^2} \, \Gamma_{\mu}^{(6)} + \frac{v_T^4}{\Lambda^4} \, \Gamma_{\mu}^{(8)}
    +\mathcal{O}(v_T^6/\Lambda^6)\right] \, ,
\label{eq_width_mu}    
\end{align}
with
\begin{equation}
\begin{aligned}
\Gamma_{\mu}^{(6)} = 2\left([C_{\substack{H l}}^{(3)}]^{11}+ [C_{\substack{H l}}^{(3)}]^{22} -   [C_{ll}]^{1221} \right)
\end{aligned}
\end{equation}
at dimension-6 and
\begin{equation}
\begin{aligned}
\Gamma_{\mu}^{(8)}
    =
    &\,
    \frac{3}{4} \Big([C_{He}]^{12}\Big)^2  
    +\frac{7}{4} \Big([C_{H\ell}^{(1)}]^{12}\Big)^2 
    - \frac{9}{4} \Big([C_{H\ell}^{(3)}]^{12}\Big)^2 
    - \frac{1}{2} [C_{H\ell}^{(1)}]^{12} [C_{H\ell}^{(3)}]^{12}
    +4[C_{H\ell}^{(3)}]^{11} [C_{H\ell}^{(3)}]^{22}
   \\
    &
    +  [C_{\ell^2H^4D}^{(2)+(4)}]^{11} 
    +  [C_{\ell^2H^4D}^{(2)+(4)}]^{22} 
    - [C_{\ell^4H^2}^{(1)}]^{1221} 
    - \frac{C_{H^6}^{(1)}-C_{H^6}^{(2)}}{2}
  \\ &
    +\sum_p\bigg[
    \frac{1}{2} [C_{He}]^{12} [C_{\ell e}]^{pp12}
     + \, [C_{H\ell}^{(1)+(3)}]^{12}  [C_{\ell\ell}]^{12pp}
    + \Big( [C_{H\ell}^{(3)}]^{1p} \Big)^2
    + \Big( [C_{H\ell}^{(3)}]^{2p} \Big)^2
     \\
     &\qquad\quad
    - 2 [C_{H\ell}^{(3)}]^{1p} [C_{\ell\ell}]^{21p2}  
    - 2 [C_{H\ell}^{(3)}]^{2p} [C_{\ell\ell}]^{12p1}  
    \bigg]
    \\&
    + \sum_{p, r} \bigg[
    \frac{1}{4}\Big( [C_{\ell e}]^{pr12} \Big)^2
    +
    \Big([C_{\ell\ell}]^{12pr}\Big)^2
    \bigg]
    \label{eq_decay_width_shifts}
\end{aligned}
\end{equation}
at dimension-8.  To extract $G_F$ in SMEFT, we can compare eq.~\eqref{eq_width_mu} to the leading order of eq.~\eqref{eq_taumu_GF}:
\begin{align}
    \Gamma_{\mu} = \frac{G_F^2 m_{\mu}^5}{192 \pi^3} \, .
\end{align}
Writing  Fermi's constant as 
\begin{align}
    G_F = \frac{1}{\sqrt{2} v_T^2} \left[1 + \frac{v_T^2}{\Lambda^2} \, \Delta G_F^{(6)} + \frac{v_T^4}{\Lambda^4} \, \Delta G_F^{(8)} + \mathcal{O}(\Lambda^{-6}) \right] \, .
\end{align}
and solving order by order in $\Lambda$ gives
\begin{align}
    \Delta G_F^{(6)} &= \frac{\Gamma_{\mu}^{(6)}}{2} \, , 
    &\Delta G_F^{(8)} &= \frac{\Gamma_{\mu}^{(8)}}{2}  - \frac{\left(\Gamma_{\mu}^{(6)}\right)^2}{8}\, .
\end{align}

\newpage
\section{Phenomenology of light-quark operators} \label{app_LQ}
\begin{figure}[t] \centering
{\includegraphics[width=\textwidth]{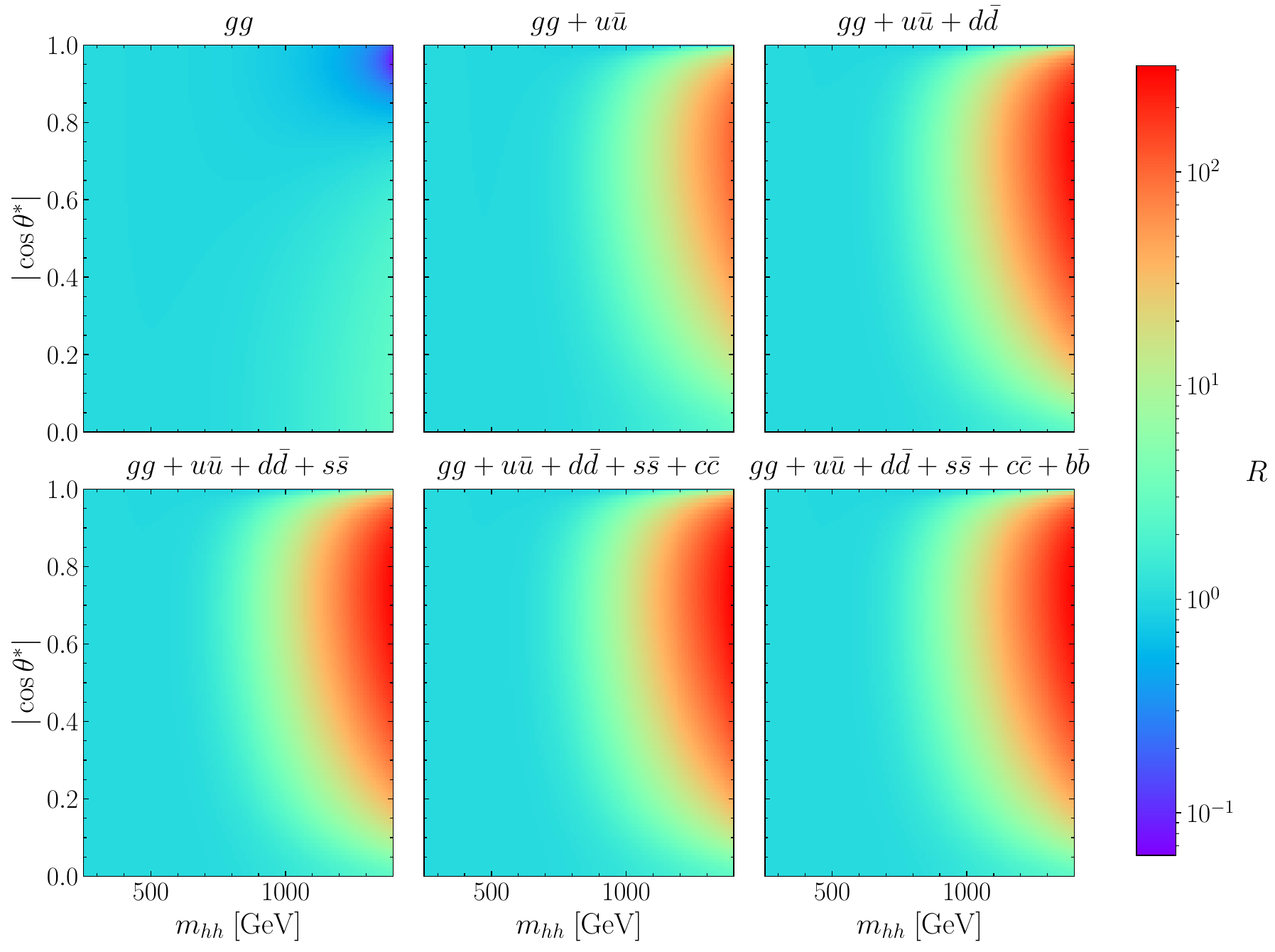}}
\caption{Comparison of double-differential distributions for different flavours of the operators $[\mathcal{O}_{u^2H^2D^3}^{(1)}]^{pp}$ and $[\mathcal{O}_{d^2H^2D^3}^{(1)}]^{pp}$ normalised to the SM. We display the contribution to gluon fusion with and without adding the light-quark fusion channels.}
\label{fig_LQ_ddiff}
\end{figure}

In~\cref{sec_light_quarks} we argued that dimension-8 light-quark two-fermion contributions arise in two different di-Higgs production channels, namely $gg\to hh$ and $q\bar{q} \to hh$, where the latter resolves correlations between left-handed and right-handed quarks, but also between the different flavours due to the PDFs. The main difference between the two processes is the SMEFT and loop order at which the Feynman diagrams arise. Schematically, the relevant amplitude products scale as
\begin{equation}
\begin{aligned}
    \mathrm{Re}\left\{\mathcal{M}_{\rm LQ}(gg \to hh) \mathcal{M}_{\rm SM}^{\ast}(gg \to hh) \right\} &\sim \left(\frac{\alpha_s}{4 \pi}\right)^2 \left( \frac{C_i \, E^4}{\Lambda^4}\right) \times \{y_t^2, y_t \lambda\} \, , \\[6pt]
    |\mathcal{M}_{\rm LQ}(q \bar{q} \to hh)|^2 &\sim \left(\frac{C_i \, E^4}{\Lambda^4}\right)^2 \, ,
\end{aligned}
\label{scaling_LQ}
\end{equation}
where $\mathcal{M}_{\rm LQ}$ are the respective light-quark amplitudes and $E$ denotes a typical energy or mass scale of the process. Therefore, particularly for the high-energy tail of the invariant mass distributions, we expect a large relative importance of $q\bar{q} \to hh$ compared to $gg\to hh$. To investigate this point further, we consider
\begin{equation}
\begin{aligned}
    [\mathcal{O}_{u^2H^2D^3}^{(1)}]^{pr} &= i (\bar{u}_p \gamma^{\mu} D^{\nu} u_r) (D_{(\mu}D_{\nu)}H^{\dag} H) \, , \\
    [\mathcal{O}_{d^2H^2D^3}^{(1)}]^{pr} &= i (\bar{d}_p \gamma^{\mu} D^{\nu} d_r) (D_{(\mu}D_{\nu)}H^{\dag} H) \, .
\end{aligned}
\end{equation}
For $p=r$, these contribute to $gg \to hh$ as well as $u_{R, p} \bar{u}_{R,p} \to hh$ and $d_{R, p} \bar{d}_{R,p} \to hh$, respectively. In figure~\ref{fig_LQ_ddiff}, we display the double-differential distributions for the coefficients
\begin{align}
    [C_{u^2H^2D^3 }^{(1)}]^{pp} = -1 \, , \qquad [C_{d^2H^2D^3}^{(1)}]^{pp} = -1\, ,
\end{align}
for both gluon fusion and the combination with light-quark fusion, where we successively add the different light-quark flavours. As already seen from eq.~\eqref{scaling_LQ}, the process $q\bar{q} \to hh$ dominates the high-energy tail, also leading to significant distortions in the scattering angle. This effect, due to the behaviour of the PDFs, is the strongest for $u\bar{u}$ and $d\bar{d}$, while for $s\bar{s}$, $c\bar{c}$, and $b\bar{b}$ it is barely relevant.

\bibliographystyle{JHEP}
\bibliography{references.bib}
\end{document}